\documentclass[onecolumn,amsmath,amssymb,nofootinbib,12pt]{article}
 
 \ifx\pdfoutput\not\undefined
 \pdfoutput=1
\fi
\usepackage{jheppub}
\usepackage{ifpdf}

\usepackage{mdframed}
\usepackage{comment}
\usepackage{graphicx,subcaption}
\graphicspath{ {figures/} }
\usepackage{epsfig}
\usepackage{pdfpages}
\usepackage{bbm}
\usepackage{graphicx,epstopdf}
\usepackage[numbers,sort&compress]{natbib}
\usepackage[makeroom]{cancel}
\usepackage{hyperref}
\usepackage{array}
\usepackage[export]{adjustbox}
\usepackage{amsthm}
\usepackage{mathrsfs}
\usepackage{tensor}
\usepackage[normalem]{ulem}
\usepackage{booktabs}
\usepackage{todonotes}
\usepackage{indentfirst}

\theoremstyle{definition}

\usepackage[utf8]{inputenc}

\usepackage{tocloft}
\usepackage{bbold}
\usepackage{tikz}
\usepackage{tikz-cd}
\usepackage[utf8]{inputenc}
\usepackage[compat=1.1.0]{tikz-feynman}
\tikzfeynmanset{warn luatex=false}
\usetikzlibrary{backgrounds}
\usetikzlibrary{matrix, positioning}
\usetikzlibrary{patterns}
\usetikzlibrary{arrows.meta}
\usetikzlibrary{shapes,snakes}
\tikzstyle{bag} = [align=center]
\usetikzlibrary{decorations.pathmorphing}
\usepackage{hyperref}
\usepackage{subcaption}

\newcommand{\ip}{\lrcorner\,}
\newcommand{\PV}{{\mathrm{PV}}}
\renewcommand{\d}{\mathrm{d}}

\DeclareMathOperator{\Tr}{\textrm{Tr}}

 \newcommand{\badat}{\begin{alignedat}}
 \newcommand{\eadat}{\end{alignedat}}
 
\def\ee{\end{equation}}

\usepackage{xcolor}

\newcommand{\pink}[1]{\textcolor{\pink}{#1}}

\definecolor{dblue}{rgb}{0.2,0.50,0.80}

\def\N{\mathcal{N}}

\definecolor{vert}{rgb}{0.1367 0.543 0.1367}

\title{Integrable deformations of ${\cal N}=4$ sYM in twistor space and chiral holography
 }

\author[a]{Eduardo Casali,}
\author[a]{Rafael Grossi,}
\author[b]{and Eggon Viana}

\affiliation[a]{Departamento de Física Matemática, Universidade de São Paulo\\ Rua do Matão 1371, São Paulo, 05508-090, SP Brazil}

\affiliation[b]{ICTP South American Institute for Fundamental Research\\
Instituto de Física Teórica, UNESP-Universidade Estadual Paulista\\
R. Dr. Bento T. Ferraz 271, Bl. II, São Paulo 01140-070, SP, Brazil}

\emailAdd{ecasali@usp.br}
\emailAdd{rgrossi@usp.br}
\emailAdd{eggon.viana@gmail.com}

\date{\today}

\abstract{We study deformations of self-dual supersymmetric Yang-Mills in the context of the recently proposed chiral holography. These deformations are obtained by turning on a bulk bivector field leading to new open-closed interactions which deform the brane action. A subset of these deformations correspond to the self-dual sector of known integrable deformations of the full $\mathcal{N} = 4$ sYM. We explicit compute the deformation up to second order in the deformation parameter, finding that gauge invariance requires them to obey a Yang-Baxter equation.  We also find their weak-weak holographic duals in chiral holography by solving the BCOV equations in the presence of flux and the background bivector. We find that in the bulk the Yang-Baxter equations appear as an equation of motion for the background bivector.}
\begin{document}

\maketitle

\section{Introduction}\label{sec:Intro}

Holography, the idea that quantum gravity on a spacetime can be described by a quantum field theory living on its boundary \cite{hooft2009dimensionalreductionquantumgravity, Susskind_1995}, brought a deep impact on our understanding of theoretical physics. The AdS/CFT correspondence was the first concrete realization of holography, and one of the most remarkable examples states that type IIB superstring theory on $AdS_5\times S^5$ is equivalent to ${\cal N}=4$ supersymmetric Yang-Mills theory in 4 dimensions, with a gauge group $SU(N)$ \cite{Maldacena:1997re, Gubser:1998bc, Witten:1998qj}. Just after its formulation, new examples appears by deforming both sides of the AdS/CFT duality.

More recent research on holography involves open-closed dualities of topological string theories. The idea of \textit{twisted holography} provides an important example for topological holography \cite{Costello, Costello_2021}, and capture a BPS protected subsector of physical holography, and are obtained by twisting the usual AdS/CFT. On the other hand, a simpler version of topological holography describing non-BPS states was recently proposed in \cite{ChiralHolography} on the \textit{Chiral Holography} framework.

In this context, once established a holographic duality between two theories, a common way to generate new holographic duals is by deforming it in a controlled way, i.e., deforming both sides so that the duality is still preserved. Usually, integrability is a powerful property in this context. At large $N$ and finite t'Hooft coupling, the AdS$_5$/CFT$_4$ correspondence is believed to be integrable \cite{Beisert:2010jr}. The evidences for this can be seem in the two opposite regimes of the duality. At weak coupling, the one-loop dilation operator of ${\cal N}=4$ sYM acting on single trace operators can be viewed as the Hamiltonian of an integrable spin chain \cite{Minahan:2002ve, Beisert:2003tq}, and spectrum of the anomalous dimension can be obtained from Bethe ansatz techniques. At strong coupling, the classical superstring sigma model on the supercoset $\frac{PSU(2,2|4)}{SO(4,1)\times SO(5)}$ admits a Lax connection, whose flatness is equivalent to the equations of motion \cite{Bena:2003wd, Metsaev:1998it, Vallilo:2003nx}. Integrability thus makes it possible to compute quantities for arbitrary t'Hooft coupling, interpolating between the perturbative gauge theory at weak coupling and classical string theory at strong coupling. This motivates the study of deformations that preserve integrability.

Integrable deformations of AdS/CFT have as a classical example the Leigh-Strassler deformation of the ${\cal N}=4$ sYM theory \cite{Leigh}, whose dual is given by the Maldacena-Lunin string background \cite{Lunin}. This deformation breaks three of the four supersymmetries. A generalization, with no supersymmetries remaining, is given by the $\gamma_i$ deformation \cite{Frolov:2005dj, Fokken}. From the perspective of the string background, it corresponds to deformations of the  $5$-sphere. Another important class of deformations includes the one that turns ${\cal N}=4$ sYM into a noncommutative gauge theory \cite{Hashimoto:1999ut, Maldacena:1999mh}, which is conjectured to be dual to deformations of the AdS$_5$ part of the string background. It turns out that these deformations can be unified as examples of a generic construction called Yang-Baxter deformations \cite{Hoare:2021dix, vanTongeren:2015uha, Matsumoto:2014ubv}. Yang-Baxter deformations are characterized by the presence of an antisymmetric $R$-matrix acting on the global symmetry algebra of the theory. The specific choice of the $R$-matrix generates the different deformations mentioned.

In this work we will study a class of deformations of holographic duals in the framework of chiral holography \cite{ChiralHolography}. In this class we can identify a self-dual sector of the integrable deformations mentioned above. These will be integrable at any value of $N$, with the trade-off that these theories have no t'Hooft coupling. Nevertheless, it is known how to go beyond the self-dual sector perturbatively by adding what is known as the MHV vertex \cite{Boels2007} in the gauge theory side, of D9-branes in the gravitational dual side \cite{ChiralHolography}. Even with the introduction of branes, the dual background is still amendable to computations, as was recently done for giant graviton expansions in \cite{Budzik:2026vqe}. We expect that the addition of the t'Hooft coupling will be much easier in this context, but in this work we will focus on first describing the holographic duals without it.

\medskip

We perform our computations in the framework of chiral holography \cite{ChiralHolography}. This is a B-model topological string with target space
\begin{equation}
X=\text{Tot }({\cal O}(-1)^{\oplus 4}\to\mathbb{PT})
\end{equation}
the total space obtained by fibering four copies of ${\cal O}(-1)$ over the twistor space $\mathbb{PT}$. Placing $N$ D5-brane along $\mathbb{PT}$ gives the holomorphic Chern-Simons (hCS) \cite{Witten:2003nn} description of self-dual Yang-Mills on twistor space coming from the effective theory of open strings on the brane. Backreacting the brane turns on a background polyvector field $\xi$ which deforms the bulk spacetime. This deformed geometry is the holographic dual to self-dual $\N=4$ super Yang-Mills.

The main idea of this work is to further turn on a bulk field corresponding to a background bivector with closed string vertex operator
\begin{equation}\label{eq:intro:gamma}
\gamma = V^{\mu\nu}(\phi)\theta_\mu\theta_\nu.
\end{equation}
In the presence of the brane it is natural to decompose it into three pieces
\begin{equation}
\gamma = V^{ab}(\phi)\,\theta_a\theta_b + V^{aI}(\phi)\,\theta_a\theta_I + V^{IJ}(\phi)\,\theta_I\theta_J,
\end{equation}
the first term involving only directions tangent to the brane, the last term only directions normal to it, and the middle term mixes the two. The presence of this background induces deformations of the effective theory on the brane which can be computed from open-closed amplitudes, schematically
\begin{equation}
\left\langle\int\gamma^{(0)}\cdots \int\gamma^{(0)}\ A A A\right\rangle,
\end{equation}
where $A$ is the open string vertex operator.

At first order we show that the deformation of the hCS theory is
\begin{equation}
\delta S_{\tiny{hCS}} = \int\Omega^{3|4}\wedge\Tr\Big( V^{\bf A\bf B}\partial_{\bf A}{\cal A}\wedge \partial_{\bf B}{\cal A}\wedge {\cal A} \Big),
\end{equation}
here written in a superspace notation. In the context of the topological string this is analogous to the derivation of Kontsevich's $\star$-product \cite{Kontsevich:1997vb} by Pestun \cite{Pestun:2006rj}, but here extended to superspace. We compute the deformations up to second order using open-closed topological string amplitudes, finding that gauge invariance requires that $V$ satisfy the Yang-Baxter equation
\begin{equation}\label{eq:intro:YangBaxter}
J^{\bf ABC}=V^{\bf AD}\partial_{\bf D}V^{\bf BC}+V^{\bf BD}\partial_{\bf D}V^{\bf CA}+V^{\bf CD}\partial_{\bf D}V^{\bf AB} = 0.
\end{equation}
We then further specify the deformation, studying the three different classes separately and their reduction to spacetime. We connect particular choices of deformations to known integrable deformations of $\N=4$ sYM, showing that they have a unified origin in chiral holography.

We then go on to study their holographic duals by solving the bulk equations in the presence of the flux $\xi$ and the background bivector $\gamma$. We make a detailed analysis of the symmetries of the three classes of deformed backgrounds, explicit writing the explicit generators for many particular cases. Here the Yang-Baxter equation appears as a simple equation of motion for the background bivector 
\begin{equation}
[\gamma,\gamma]=0.
\end{equation}
We comment on the relation to conjectured backgrounds duals of the deformed gauge theories.

\medskip
\paragraph{Outline. }

The structure of the paper is organized as follows: In section \ref{sec:Review} we briefly review the important concepts of Chiral Holography relevant for this work. In section \ref{sec:Open-Closed}, we use the $B$-model on $X$ to compute the deformations from open-closed amplitudes. Section \ref{sec:TwistorAction} studies the deformed actions in twistor space and their dimensional reduction to spacetime. In section \ref{sec:holographic_duals} we propose holographic duals to these deformations in the framework of chiral holography. We close with some considerations about going beyond the self-dual sector and studying RG flows in section \ref{sec:discussion}.

\section{Review of twistor strings}\label{sec:Review}

In this section, we will review the concepts in twistor theory used in the rest of this work, starting with the super-twistor space \cite{Adamo:2017qyl} and the supersymmetric gauge theory on super-twistor space described by a holomorphic Chern-Simons (hCS) action \cite{Witten:1992fb, Witten:2003nn, Boels2007}. We then review the corresponding gravitational dual, which is described by BCOV theory \cite{Bershadsky:1993cx}
defined on a $7$-fold bulk spacetime \cite{ChiralHolography}.

\medskip
\subsection{Open string: holomorphic Chern-Simons}\label{ssec:hCS}

We first consider the open string sector, described by gauge fields on twistor space. The review of the supersymmetric gauge theories on twistor space follows \cite{Boels2007}, and the review about twistor geometry follows \cite{Adamo:2017qyl}.

\paragraph{Twistor geometry. }

Consider the complex projective 3-space $\mathbb{CP}^3$, with homogeneous coordinates $Z^A=(\mu^{\dot\alpha},\lambda_\alpha)$, with $\alpha=0,1$ and $\dot\alpha=\dot 0,\dot 1$. Twistor space is defined by removing the twistor line $\mathbb{CP}^1_\infty$, corresponding to the point at infinity, from the projective 3-space $\mathbb{CP}^3$:
\begin{equation}
\mathbb{PT} = \mathbb{CP}^3 - \mathbb{CP}^1.
\end{equation}
Topologically, the twistor space can be seem as a sphere over the Euclidean flat spacetime, i.e., $\mathbb{PT}\cong\mathbb{R}^4\times \mathbb{CP}^1$. The connection with 4d space-time is realized through the incident relation:
\begin{equation}
\mu^{\dot\alpha} = x^{\alpha\dot\alpha}\lambda_\alpha,
\end{equation}
together with an involution on $\mathbb{PT}$, which in Euclidean signature is defined as:
\begin{equation}
\lambda_\alpha\mapsto \hat\lambda_\alpha = (-\bar\lambda_1,\bar\lambda_0),\ \ \ \ \ \ \mu^{\dot\alpha}\mapsto \hat\mu^{\dot\alpha} = (-\bar\mu^{\dot 1},\bar\mu^{\dot 0}).
\end{equation}
In these coordinates the line at infinity that is removed is $\lambda_\alpha=0$.

Supertwistor can be similarly described starting from the projective superspace $\mathbb{CP}^{3|4}$, with homogeneous coordinates $(Z^A|\eta^I)$, where $\eta^I$ are the added fermionic directions. Supertwistor space is then obtained by removing the subset $\mathbb{CP}^{1|4}$:
\begin{equation}
\mathbf{PT} = \mathbb{CP}^{3|4} - \mathbb{CP}^{1|4},
\end{equation}
corresponding to a superline at infinity.

A useful basis of the anti-holomorphic tangent and cotangent bundles of $\mathbb{PT}$ are given in terms of the homogeneous coordinates,
\begin{equation}\label{basis}
\begin{aligned}
\bar\partial_0 &= \langle\lambda\hat\lambda\rangle\lambda^\alpha\frac{\partial}{\partial\hat\lambda^\alpha}, &\quad \bar\partial_{\dot\alpha} = \lambda^\alpha\frac{\partial}{\partial x^{\dot\alpha\alpha}},\\
\bar e^0 &= \frac{\langle\hat\lambda d\hat\lambda\rangle}{\langle\lambda\hat\lambda\rangle^2}, &\quad \bar e^{\dot\alpha} = \frac{\hat\lambda_\alpha \mathrm{d}x^{\dot\alpha\alpha}}{\langle\lambda\hat\lambda\rangle},
\end{aligned}
\end{equation}
where $\bar\partial=\bar e^0\bar\partial_0 + \bar e^{\dot\alpha}\bar\partial_{\dot\alpha}$ defines a complex structure on $\mathbb{CP}^3$. One can similarly define the basis $(\partial_0,\partial_{\dot\alpha})$ and $(e^0,e^{\dot\alpha})$ for the holomorphic bundles, which in a basis homogeneous in $\hat \lambda^\alpha$ are
\begin{equation}\label{eq:basisHol}
    \begin{aligned}
        &\partial_0 = \frac{1}{\langle\lambda\hat\lambda\rangle}\hat\lambda^\alpha\frac{\partial}{\partial\lambda^\alpha},&\quad\partial_{\dot\alpha} &= \frac{1}{\langle\lambda\hat\lambda\rangle}\hat\lambda^\alpha\frac{\partial}{\partial x^{\dot\alpha\alpha}},\\
& e^0 = \langle\lambda d\lambda\rangle, & e^{\dot\alpha} &= \lambda_\alpha \mathrm{d}x^{\dot\alpha\alpha}.
    \end{aligned}
\end{equation}

Although $\mathbb{PT}$ is not Calabi-Yau since its canonical bundle is twisted by $\mathcal{O}(4)$, the space ${\bf PT}$ is a \textit{super} Calabi-Yau manifold, with globally defined holomorphic top form
\begin{equation}
\begin{aligned}
&\hspace{4cm} \Omega^{3|4} =  D^3Z\,\d^4\eta,\\
&D^3Z=\epsilon_{ABCD}Z^A\d Z^B\d Z^C\d Z^D,\ \ \ d^4\eta = \epsilon_{IJKL}\d\eta^I\d\eta^J\d\eta^K\d\eta^L.
\end{aligned}
\end{equation}

\medskip

\paragraph{Self-dual Super Yang-Mills.}

In the topological B-model, in order for the worldsheet boundary conditions to preserve the B-twist in the absence of background fields \cite{Bershadsky:1995qy,Ooguri:1996ck}, two classes of fermions must vanish on the boundary: those corresponding to holomorphic tangent vectors along the brane, and those corresponding to $(0,1)$-forms in the directions transverse to it. No such constraint is placed on the fermions associated with holomorphic normal directions or with $(0,1)$-forms tangent to the brane. In the context of chiral holography, take $N$ D5-branes wrapping the zero section of $X$, which has real dimension six. The boundary conditions then remove $\varepsilon_A$ while leaving $\eta^I$ free. As a result, the open string fields supported on the branes is are $(0,*)$-forms on $\mathbb{PT}^3$, ${\cal A} = \d\bar Z^A {\cal A}_A$, and its expansion in powers of $\eta^I$ reads\footnote{we use the shorthand notation $\eta^3_I \equiv \frac{1}{3!}\epsilon_{IJKL}\,\eta^J\eta^K\eta^L$ and $\eta^4 \equiv \frac{1}{4!}\epsilon_{IJKL}\,\eta^I\eta^J\eta^K\eta^L$.}
\begin{equation}\label{eq:open-superfield}
{\cal A}(Z,\bar{Z},\eta) = a(Z,\bar{Z}) + \tilde{\psi}_I(Z,\bar{Z})\eta^I + \frac12\,\varphi_{IJ}(Z,\bar{Z})\eta^I\eta^J + \psi^I(Z,\bar{Z})\eta^3_I + b(Z,\bar{Z})\,\eta^4.
\end{equation}
The physical fields are taken to be the (0,1)-form components, the other degrees contain the rest of the BV-multiplet. The dynamics of this field is governed by the open string field theory on the D5-branes, which is, at least perturbatively, given by holomorphic Chern-Simons theory \cite{Witten:2003nn, Witten:1992fb}:
\begin{equation}\label{eq:hCS}
S_{\text{hCS}} = \int_{\mathbf{PT}} \Omega^{3|4}\Tr\left(\frac{1}{2}{\cal A}\bar\partial{\cal A} + \frac{1}{3}{\cal A}^3\right).
\end{equation}
which is invariant under the gauge transformations
\begin{equation}\label{deltacalA}
\delta_\epsilon {\cal A} = \bar\partial\epsilon + [\epsilon,{\cal A}],
\end{equation}
for $\epsilon$ an element of the gauge algebra.

In order to obtain the self-dual ${\cal N}=4$ sYM theory, we must partially gauge-fix the field ${\cal A}$ to remove the extra symmetry beyond the spacetime gauge group. We first expand ${\cal A}$ in the basis (\ref{basis}) as
\begin{equation}
{\cal A} = \bar e^0{\cal A}_0 + \bar e^{\dot\alpha}{\cal A}_{\dot\alpha},
\end{equation}
and impose the gauge condition
\begin{equation}\label{eq:Woodhouse}
\bar\partial^*|_{X}{\cal A}_0 = 0,
\end{equation}
where $\bar\partial^*|_X$ is the adjoint of the complex structure $\bar\partial$ restricted along a twistor line $X\cong\mathbb{CP}^1$. This is known as the \textit{Woodhouse gauge condition} \cite{Woodhouse}, and it holds for each component in the $\eta$-expansion \eqref{eq:open-superfield} separately.
Since the fields are $(0,1)$-forms on $X$, they are automatically $\bar\partial$-closed. The gauge condition \eqref{eq:Woodhouse} then implies that the component fields are harmonic along the fibres. This particularly fixes the components of ${\cal A}_0$. The gauge fixed components reads:
\begin{align}\label{eq:gaugefixedN=4}
\begin{split}
a = a_{\dot\alpha}(x,\lambda,\hat\lambda)\bar e^{\dot\alpha},&\ \ \ \ \tilde\psi_I = \tilde\psi_{I\dot\alpha}(x,\lambda,\hat\lambda)\bar e^{\dot\alpha},\\
\varphi_{IJ} = \Phi_{IJ}(x)\bar e^0+\phi_{IJ\dot\alpha}(x,\lambda,\hat\lambda)\bar e^{\dot\alpha},&\ \ \ \ \psi^I = 2\frac{\Psi^{I\alpha}(x)\hat\lambda_\alpha}{\langle\lambda\hat\lambda\rangle}\bar e^0 + \psi^I_{\dot\alpha}(x,\lambda,\hat\lambda)\bar e^{\dot\alpha},\\
b = 3\frac{B_{\alpha\beta}(x)\hat\lambda^\alpha\hat\lambda^\beta}{\langle\lambda\hat\lambda\rangle^2}\bar e^0 & +b_{\dot\alpha}(x,\lambda,\hat\lambda)\bar e^{\dot\alpha}.
\end{split}
\end{align}
Plugging the gauge fixed fields into the action \eqref{eq:hCS}, we obtain:
\begin{align}
\begin{split}
S_{\tiny \mbox{hCS}_6}[{\cal A}] = \int \frac{\Omega\wedge\bar\Omega}{\langle\lambda\hat\lambda\rangle^4}\ \Tr\Bigg[ &3\frac{B_{\alpha\beta}\hat\lambda^\alpha\hat\lambda^\beta}{\langle\lambda\hat\lambda\rangle^2}\left(\bar\partial_{\dot\gamma}a^{\dot\gamma} + \frac{1}{2}[a_{\dot\gamma},a^{\dot\gamma}]\right) + 2\frac{\Psi^{I\alpha}\lambda_\alpha}{\langle\lambda\hat\lambda\rangle}\left( \bar\partial_{\dot\gamma}\tilde\psi^{\dot\gamma}_I + [a_{\dot\gamma},\tilde\psi^{\dot\gamma}_I] \right) \\
&+\frac{1}{4}\epsilon^{IJKL}\Phi_{IJ}\left(\bar\partial_{\dot\gamma}\phi_{KL}^{\dot\gamma} + [a_{\dot\gamma},\phi_{KL}^{\dot\gamma}] \right) + \frac{1}{2}\epsilon^{IJKL}\Phi_{ij}\tilde\psi_K^{\dot\gamma}\tilde\psi_{\dot\gamma L}\\
& + \Big(b^{\dot\alpha}\bar\partial_0a_{\dot\alpha} +\psi^{I\dot\alpha}\bar\partial_0\tilde\psi_{I\dot\alpha} + \frac{1}{2}\epsilon^{IJKL}\phi^{\dot\alpha}_{IJ}\bar\partial_0\phi_{KL\dot\alpha} \Big)\Bigg].
\end{split}
\end{align}
The fields $b_{\dot\alpha}$ and $\psi^{I\dot\alpha}$ appear only linearly, and therefore, they play the role of Lagrange multipliers. Integrating them out enforces $\bar\partial_0a_{\dot\alpha} = \bar\partial_0\tilde\psi_{I\dot\alpha} =0$ and therefore, $a_{\dot\alpha}$ and $\tilde\chi_{i\dot\alpha}$ must be holomorphic in $\lambda$. Since they have homogeneous weights $+1$ and $0$ respectively, we find
\begin{equation}
a_{\dot\alpha}(x,\lambda,\hat\lambda) = \lambda^\alpha A_{\alpha\dot\alpha}(x),\ \ \ \ \tilde\chi_{I\dot\alpha}(x,\lambda,\hat\lambda) = \bar\Psi_{I\dot\alpha}(x)
\end{equation}
Similarly, because $\phi^{\dot\alpha}_{IJ}$ appears only quadratically it may be eliminated using its equation of motion:
\begin{equation}
\bar\partial_0 \phi_{IJ\dot\alpha} = \lambda^\alpha\big( \partial_{\alpha\dot\alpha}\Phi_{IJ} + [a_{\alpha\dot\alpha},\Phi_{IJ}] \big) = 0,
\end{equation}
which is solved by:
\begin{equation}
\phi_{IJ\dot\alpha} = \frac{\hat\lambda^\alpha}{\langle\lambda\hat\lambda\rangle}D_{\alpha\dot\alpha}\Phi_{IJ}(x),
\end{equation}
where $D_{\alpha\dot\alpha}=\partial_{\alpha\dot\alpha}+A_{\alpha\dot\alpha}$ is the spacetime covariant derivative w.r.t. the self-dual component of the gauge field $A_{\alpha\dot\alpha}$. Inserting the solutions for the fields $A_{\dot\alpha},\tilde\chi_{I\dot\alpha}$ and $\phi_{IJ\dot\alpha}$ in the action results in
\begin{align}\label{SObarO}
\begin{split}
S_{\tiny \mbox{hCS}}[{\cal A}] = &\int \frac{\Omega\wedge\bar\Omega}{\langle\lambda\hat\lambda\rangle^4}\Tr\Bigg[ 3B_{\alpha\beta}F_{\gamma\delta}\frac{\lambda^\alpha\lambda^\beta\hat\lambda^\gamma\hat\lambda^\delta}{\langle\lambda\hat\lambda\rangle^2} + 2 \Psi_{I\alpha}D_{\beta\dot\beta}\bar\Psi^{I\dot\beta}\frac{\hat\lambda^\alpha\lambda^\beta}{\langle\lambda\hat\lambda\rangle}\\
&\hspace{2cm} + \frac{1}{2}\epsilon^{IJKL}\Phi_{IJ}D_{\alpha\dot\alpha}D^{\dot\alpha}{}_\beta\Phi_{KL}\frac{\hat\lambda^\alpha\lambda^\beta}{\langle\lambda\hat\lambda\rangle} + \frac{1}{2}\epsilon^{IJKL}\Phi_{IJ}\bar\Psi_K^{\dot\gamma}\bar\Psi_{\dot\gamma L}\Bigg],
\end{split}
\end{align}
where $F_{\alpha\beta}$ is the self-dual component of the field strength, with $A_{\alpha\dot\alpha}$ as the component of the gauge field:
\begin{equation}
F_{\alpha\beta} = (\partial_{\alpha\dot\alpha}A_{\beta\dot\beta} + [A_{\alpha\dot\alpha},A_{\beta\dot\beta}])\epsilon^{\dot\alpha\dot\beta}.
\end{equation}
In the expression above, the dependence on the fibre coordinates $\lambda$ and $\hat\lambda$ is explicit. Hence, integrating over the fibre leads to the four dimensional action 
\begin{align}\label{eq:ASD-SYMAction}
S_{\tiny \mbox{hCS}}[{\cal A}] = \int \mathrm{d}^4x\ \Tr\Bigg[ B_{\alpha\beta}F^{\alpha\beta} + \Psi^{I\alpha}D_{\alpha\dot\alpha}\bar\Psi_I^{\dot\alpha} - \frac{1}{4}D_{\alpha\dot\alpha}\Phi_{IJ}D^{\alpha\dot\alpha}\Phi^{IJ} + \bar\Psi_I^{\dot\alpha}[\Phi^{IJ},\bar\Psi_{\dot\alpha J}]\Bigg],
\end{align}
which describes the self-dual sector of the $\mathcal{N}=4$ sYM \cite{Chalmers:1996rq, Witten:2003nn, Boels2007}.

\medskip
\subsection{Closed string: BCOV gravity}

A gravity dual to the holomorphic Chern-Simons described above was proposed in \cite{ChiralHolography}. This dual theory is given by the BCOV \cite{Bershadsky:1993cx} on a $7$-fold $X$ in the presence of a background field sourced by a stack of brane wrapping $\mathbb{PT}$. The formulation of the BCOV theory in Calabi-Yau manifolds of any dimension was presented in \cite{Costello:2012cy}. We first review this formulation and then specify it to the case of our interest.

\paragraph{BCOV theory. } Consider a Calabi-Yau manifold $X$ of dimension $d$. The fields of the BCOV theory are poly-vector fields:
\begin{equation}
\Psi\in\bigoplus_{p,q}PV^{q,p}(X)\ \ \ \ \PV^{q,p}(X)\equiv \Omega^{0,p}(X,\wedge^qTX),
\end{equation}
where $TX$ denotes the holomorphic tangent bundle of $X$. $\PV(X)$ is a differential graded algebra with differential operator:
\begin{equation}
\bar\partial:\PV^{q,p}(X)\to \PV^{q,p+1}(X).
\end{equation}
Consider $\Omega$ the holomorphic volume form on $X$. Contracting fields with $\Omega$ gives the following isomorphism:
\begin{equation}
\begin{aligned}
&\PV^{q,p}(X) \cong \Omega^{d-q,p}(X)\\
&\hspace{1.3cm}\Psi \mapsto \Psi\ip\Omega
\end{aligned}
\end{equation}
Considering $\partial$ the standard holomorphic exterior derivative on $\Omega^{*,*}(X)$, we use the isomorphism above to define the divergence operator
\begin{equation}\label{eq:DivOperator}
\partial_\Omega: \PV^{q,p}(X)\to\PV^{q-1,p}(X),
\end{equation}
by the formula
\begin{equation}
\partial_\Omega\Psi\ip\Omega = \partial(\Psi\ip\Omega).
\end{equation}
The spectrum of the BCOV theory is given by the divergence-free poly-vector fields:
\begin{equation}\label{eq:DivFree}
\partial_\Omega\Psi = 0.
\end{equation}
There is also a uniquely defined bilinear map:
\begin{equation}
[\ -\ ,\ -\ ]:\PV^{p,q}(X)\otimes\PV^{r,s}(X) \to \PV^{p+r-1,q+s}(X),
\end{equation}
which we call Schouten bracket, and can be defined as the failure of the divergence operator to satisfy the Leibniz rule:
\begin{equation}
[\Psi,\Psi'] \equiv \partial_\Omega (\Psi \wedge \Psi') - \partial_\Omega\Psi \wedge \Psi' - (-1)^{\small{\text{deg}}\Psi} \Psi \wedge \partial_\Omega\Psi'.
\end{equation}

The string field theory action for BCOV theory can be written as
\begin{equation}\label{eq:BCOV}
S_{BCOV} = \int_X\Omega\wedge\left(\frac{1}{2}\partial^{-1}_\Omega \Psi\bar\partial\Psi + \frac{1}{3!}\Psi^3\right)\ip\Omega,
\end{equation}
The equations of motion are found to be
\begin{equation}
\bar\partial\Psi + \frac{1}{2}[\Psi,\Psi]=0.
\end{equation}

\medskip

\paragraph{Bulk Space.} We now turn to the specific space of \cite{ChiralHolography}, where the topological B-model was studied on a Calabi-Yau 7-fold $X$, the total space of the ${\cal O}(-1)^{\oplus 4}\to\mathbb{PT}$ fibration. They introduce a stack of $N$ D5-branes wrapping the zero section of $X$, which corresponds to the twistor space $\mathbb{PT}$, where the open string field lives. The closed strings then lives on the bulk space $\tilde X = X-\mathbb{PT}$ obtained after backreacting the branes in the geometry.

Homogeneous coordinates for $X$ are given by $(Z^A,W_I)$\footnote{We use the notation where latin letters in the start of the alphabet, i.e., $A$, $B$, $C$, $\cdots$, represent bosonic coordinate indices while letters from the middle of the alphabet, i.e., $I$, $J$, $K$, $\cdots$, represent fermionic coordinate indices.}, where $W_I$ are the complex coordinates on the ${\cal O}(-1)^{\oplus 4}$ fibers, and $Z^A$ are the usual homogeneous coordinates for the twistor space $\mathbb{PT}$. Being homogeneous coordinates, they are defined up to the equivalence relation:
\begin{equation}
(Z^A,W_I)\sim (tZ^A,t^{-1}W_I),\quad t\in\mathbb{C}^\times.
\end{equation}
The space $X$ is Calabi-Yau with a weightless top-form
\begin{equation}
\begin{aligned}
&\hspace{4.3cm}\Omega =  D^3Z\,\d^4W,\\
&D^3Z=\epsilon_{ABCD}Z^A\d Z^B\d Z^C\d Z^D,\ \ \ d^4W = \epsilon_{IJKL}\d W^I\d W^J\d W^K\d W^L.
\end{aligned}
\end{equation}
To describe the spectrum of the topological string it is convenient to introduce fermionic coordinates $(\varepsilon_A,\eta^I)$\footnote{These can be thought of as coordinates on the tangent bundle describing the vectors $\frac{\partial}{\partial Z^A}$ and $\frac{\partial}{\partial W_I}$ with product given by the wedge product.}, paired up with the bosonic coordinates $(Z^A,W_I)$ defining
\begin{equation}
{\cal Z}^{\bf A} = (Z^A|\eta^I),\ \ {\cal W}_{\bf A} = (\varepsilon_A|W_I). 
\end{equation}
The divergence operator \eqref{eq:DivOperator} is then given by
\begin{equation}
\partial_\Omega =  \frac{\partial}{\partial\varepsilon_A}\frac{\partial}{\partial Z^A} + \frac{\partial}{\partial\eta^I}\frac{\partial}{\partial W_I}.
\end{equation}
The divergence-free constraint is hard to impose in a local manner, so one often resorts to nilpotence to replace the condition that $\Psi\in\ker\partial_\Omega$ by the assumption that $\Psi\in\text{im}\,\partial_\Omega$. That is, at least locally on $X$, there exists a potential ${\bf\Gamma}$ satisfying
\begin{equation}
\Psi = \partial_\Omega{\bf\Gamma}.
\end{equation}

If we write $\Psi$ as a sum of polyvectors of increasing degree,
\begin{equation}
\Psi = \alpha + \beta + \gamma + \xi + \tilde\gamma + \tilde\beta + \tilde\alpha
\end{equation}
where $\alpha\in \PV^{0,*}$, $\beta\in\PV^{1,*}$, $\gamma\in\PV^{2,*}$, $\xi\in\PV^{3,*}$, $\tilde\gamma\in\PV^{4,*}$, $\tilde\beta\in\PV^{5,*}$ and $\tilde\alpha\in\PV^{6,*}$, we find the decoupled equations of motion for each component of $\Psi$

\begin{align}
&\bar\partial\alpha + [\beta,\alpha] = 0\label{eq:alpha},\\
&\bar\partial\beta + [\alpha,\gamma] + \frac{1}{2}\,[\beta,\beta] = 0,\label{eq:beta}\\
&\bar\partial\gamma + [\alpha,\xi] + [\beta,\gamma] = 0\,,\label{eq:gamma}\\
&\bar\partial\xi + [\alpha,\tilde{\gamma}] + [\beta,\xi] + \frac{1}{2}\,[\gamma,\gamma] = 0\,,\label{eq:xi}\\
&\bar\partial\tilde{\gamma} + [\alpha,\tilde{\beta}] + [\beta,\tilde{\gamma}] + [\gamma,\xi] = 0\,,\label{eq:tildegamma}\\
&\bar\partial\tilde{\beta} + [\alpha,\tilde{\alpha}] + [\beta,\tilde{\beta}] + [\gamma,\tilde{\gamma}] + \frac{1}{2}\,[\xi,\xi] = 0\,,\label{eq:tildebeta}\\
&\bar\partial\tilde{\alpha} + [\beta,\tilde{\alpha}] + [\gamma,\tilde{\beta}] + [\xi,\tilde{\gamma}] = 0\,.\label{eq:tildealpha}
\end{align}
The presence of a stack of $N$ D5 branes wrapping $\mathbb{PT}\subset X$ will produce a backreaction. The deformation to the BCOV action \ref{eq:BCOV} is given by a source term involving the field $\xi\in PV^{3,\star}(X)$. This can be seen from the tadpole diagram generated by the $N$ D5-branes wrapping $\mathbb{PT}$ which generated the term,
\begin{equation}
N\int_{\mathbb{PT}}\partial^{-1}(\xi\ip\Omega)
\end{equation}
in the effective action.

The field $\xi$ will be a background field that modifies the dynamics of the closed string fields. This background field will be holomorphic outside the brane, and will have a delta function on the location of the brane:
\begin{equation}
\bar\partial\xi\ip\Omega = N\bar\delta^4(W)\d^4W.
\end{equation}
To write an expression for the solution $\xi$ in coordinates, we pick an affine patch $\{A\cdot Z\equiv A_AZ^A\neq 0\}$ of twistor space, where $A_A$ is a reference dual twistor. On this patch, we have
\begin{equation}
\xi = \xi_N \equiv \frac{N}{A\cdot Z}\frac{D^3\bar W}{\|W\|^8}\,\epsilon^{ABCD}A_A\varepsilon_B\varepsilon_C\varepsilon_D.
\end{equation}
The backreacted space is taken to be $\tilde X = X -\mathbb{PT}$ with $\xi$ turned on as a background field. The BCOV action in this background is simply
\begin{equation}\label{eq:BCOV2}
S = \int_{\tilde X}\Omega\wedge\left(\frac{1}{2}\partial^{-1}_\Omega \Psi\bar\partial_N\Psi + \frac{1}{3!}\Psi^3\right)\ip\Omega,
\end{equation}
where we write the kinetic term in terms of the deformed Dolbeault operator
\begin{equation}
\bar\partial_N \equiv  \bar\partial + [\xi_N,-].
\end{equation}

\medskip
\subsection{Super conformal algebra}\label{ssec:algebra}

We will make exhaustive use of the superconformal symmetry algebra $\mathfrak{psl}(4|4,\mathbb{C})$ throughout this paper as it is the symmetry group of the holomorphic Chern-Simons \eqref{eq:hCS} and of its dual closed string background on $\tilde{X}$. The deformations we will study will be built out of this algebra so we quickly review its appearance in the the open and closed string sectors. 

One of the nice feature of twistor space is that $\mathfrak{psl}(4|4,\mathbb{C})$ acts linearly on $\mathbf{PT}$. We can then write the elements of the algebra in terms of its matrix representation, which acts in block-form:
\begin{equation}\label{conformalmatrix}
\begin{tikzpicture}[scale=1.0, transform shape, /tikzfeynman/warn luatex=false]
  \definecolor{myred}{RGB}{192, 0, 0}
  \definecolor{mygreen}{RGB}{56, 118, 29}
  \definecolor{myblue}{RGB}{74, 134, 232}

  \tikzset{
    box/.style={
      draw, 
      rounded corners=6pt, 
      thick, 
      minimum width=1.2cm, 
      minimum height=1.2cm,
      text height=2ex, 
      text depth=1ex
    },
    rbox/.style={box, draw=myred},
    gbox/.style={box, draw=mygreen},
    bbox/.style={box, draw=myblue}
  }

  \matrix (m) [
    matrix of math nodes,
    left delimiter=(,
    right delimiter=),
    column sep=15pt,
    row sep=15pt,
    nodes={font=\Large, anchor=center}
  ] {
    |[rbox]| G^A_{\ B} & |[gbox]| G^I_{\ B} \\
    |[gbox]| G^A_{\ J} & |[bbox]| G^I_{\ J} \\
  };

  \node[left=15pt of m-1-1, myred, font=\large] {\textit{conformal}};
  \node[left=15pt of m-2-1, mygreen, font=\large] {\emph{super}};
  
  \node[right=15pt of m-1-2, mygreen, font=\large] {\emph{super}};
  \node[right=15pt of m-2-2, myblue, font=\large] {\emph{R-symmetry}};

\end{tikzpicture}
\end{equation}
The block matrices represents:
\begin{itemize}
\item Conformal generators with generic element written as
\begin{equation}
G^A{}_B = Z^A\frac{\partial}{\partial Z^B} - \frac{1}{4}\delta^A_BZ^C\frac{\partial}{\partial Z^C},
\end{equation}
encoding space-time translations, rotations, special conformal transformations, and dilation. Respectively:
\begin{align}
\begin{split}
&P_{\alpha\dot\alpha} = \lambda_\alpha\frac{\partial}{\partial\mu^{\dot\alpha}},\ \ \ J_{\alpha\beta} = \lambda_{(\alpha}\frac{\partial}{\partial\lambda^{\beta)}},\ \ \ \bar J_{\dot\alpha\dot\beta} = \mu_{(\dot\alpha}\frac{\partial}{\partial\mu^{\dot\beta)}}\\
&K^{\alpha\dot\alpha} = \mu^{\dot\alpha}\frac{\partial}{\partial \lambda_{\alpha}},\ \ \ D = \frac{1}{2}\left( \lambda_\alpha\frac{\partial}{\partial\lambda_\alpha} - \mu^{\dot\alpha}\frac{\partial}{\partial\mu^{\dot\alpha}} \right),
\end{split}
\end{align}

\item R-charge generators
\begin{equation}
G^I{}_J = \eta^I \frac{\partial}{\partial \eta^J} - \frac{1}{4}\delta^I_J\eta^K \frac{\partial}{\partial \eta^K}
\end{equation}

\item fermionic (susy) generators, written as
\begin{equation}
G^I{}_B = \eta^I\frac{\partial}{\partial Z^B},\ \ \ G^A{}_J = Z^A\frac{\partial}{\partial \eta^J},
\end{equation}
which encodes the supersymmetry $Q$ and the superconformal $S$ supercharges:
\begin{equation}
Q^{I\alpha} = \lambda_\alpha\frac{\partial}{\partial\eta^I},\ \ \ \tilde{Q}^I_{\dot\alpha} = \eta^I\frac{\partial}{\partial\mu^{\dot\alpha}},\ \ \ S^{\dot\alpha}_I = \mu^{\dot\alpha}\frac{\partial}{\partial\eta^I},\ \ \ S^{I\alpha}=\eta^I\frac{\partial}{\partial\lambda_\alpha}.
\end{equation}

\end{itemize}

\medskip
\subsubsection{Symmetry currents on the bulk}

In terms of the bulk space $X$, generators of $\mathfrak{psl}(4|4,\mathbb{C})$ at the brane are written by identifying $\varepsilon_A\leftrightarrow\frac{\partial}{\partial Z^A}$ and $\eta^I\leftrightarrow\frac{\partial}{\partial W_I}$. The presence of the backreaction field $\xi_N$ deforms the geometry but preserves the $\mathfrak{psl}(4|4,\mathbb{C})$ algebra by deforming the generators:
\begin{equation}\label{eq:GenCorrected}
\begin{aligned}
&G^I{}_J = W_J\eta^I - \frac{1}{4}\delta^I_J W_K\eta^K +\frac{N}{2}\frac{\epsilon_{JKLM}\bar W^I\bar W^K\bar e^L \bar e^M}{||W||^4}\frac{\epsilon^{ABCD}A_A\varepsilon_B\varepsilon_C\varepsilon_D}{A\cdot Z},\\
&G^A{}_B =  Z^A\varepsilon_B - \frac{1}{4}\delta^A_B Z^C\varepsilon_C + \frac{N}{2}\frac{\epsilon_{IJKL}\bar W^I\bar e^J\bar e^K \eta^L}{||W||^2}\frac{\epsilon^{ACDE}A_BA_C\varepsilon_D\varepsilon_E}{(A\cdot Z)^2},\\
&G^I{}_A = \eta^I\varepsilon_A +  \frac{N}{2}\frac{\epsilon_{JKLM}\bar W^I\bar W^J\bar e^K\bar e^L \eta^M}{||W||^4}\frac{\epsilon^{BCDE}A_AA_B\varepsilon_C\varepsilon_D\varepsilon_E}{(A\cdot Z)^2},\\
&G^A{}_I = Z^AW_I -\frac{N}{2}\frac{\epsilon_{IJKL}\bar W^J\bar e^K\bar e^L}{||W||^2}\frac{\epsilon^{ABCD}A_B\varepsilon_C\varepsilon_D}{A\cdot Z},
\end{aligned}
\end{equation}
and we have introduced a basis of projective $(0,1)$-forms on the fibers of $\mathcal{O}(-1)^{\oplus 4}$,
\begin{equation}
\bar{e}^I := \partial^I\bar{\partial}\log||W||^2 = \bar{\partial}\biggl(\frac{\bar{W}^I}{||W||^2}\biggr) = \frac{d\bar{W}^I}{||W||^2} - \frac{\bar{W}^IW_Jd\bar{W}^J}{||W||^4}.
\end{equation}
Appendix \ref{app:symm} shows that their algebra closes up to pure gauge terms.

\section{Deformations from open-closed B-model}\label{sec:Open-Closed}

The study of deformations in the context of Chiral Holography can be understood as deforming the action of the B-model defined on the target space $X$ and analyzing the resulting effects on both its closed and open string sectors, described by the BCOV theory and holomorphic Chern-Simons (hCS) theory respectively. In the string theory any deformation comes from operators in the closed string spectrum, whose integrated form can be added to the action providing perturbative deformations of it. In the context of the B-model, the deformations we will study are closely related to a deformation studied by \cite{Pestun:2006rj} in the context of generalized complex structures. In the target space this has the effect of introducing a background field for BCOV, altering its kinetic term but keeping its cubic form. Its effect on the open-string sector can be computed through open-closed topological amplitudes \cite{Hofman:2000ce, Hofman:2002cw}. The closed string deformations we will consider will produce deformed hCS theories, whose deformations can be encoded by noncommutative star products, some of which have already appeared in the literature \cite{Adamo,Meier, Viana:2024jxy, Kulaxizi}.

\medskip
\subsection{B-model and closed string vertex operators}

In order to compute the necessary open-closed amplitudes, we'll start with a quick review of the topological B-model on the target space $X$, defined in terms of its worldsheet fields. We will explain how the ghost number two closed string vertex operators deforms the hCS by explicitly computing correlation functions involving one closed string operator and open string states. For this, it is convenient to work in local coordinates. Considering the global coordinates system $(Z^A,W_I)$ for the space $X$, we can choose a patch where $Z^0\ne0$ and define local coordinates:
\begin{equation}\label{eq:LocalCoordinates}
    \begin{aligned}
        z^a &\equiv  \frac{Z^A}{Z^0},&\quad a &=1,2,3;\\
        w^I &\equiv  Z^0 W^I,&\quad I&=1,\cdots,4.
\end{aligned}
\end{equation}
It is also convenient to introduce the notation $\phi^\mu \equiv (z^a,w^I)$ for the local coordinates and their conjugate $\bar{\phi}^{\bar{\mu}} \equiv (\phi^\mu)^*$.

\medskip

The topological B-model is given by a twisted $\mathcal{N}=(2,2)$ supersymmetric $D=2$ CFT \cite{Witten:1991zz, Hori:2003ic}. The fields of this topological sigma-model are the bosonic coordinate fields $\phi^\mu,\bar \phi^{\bar\mu}$, two sets of twisted fermions $\theta_\mu = (\theta_a,\theta_I)$ and $\chi^{\bar \mu} = (\chi^{\bar a},\chi^{\bar I})$, which are worldsheet scalars, and a set of twisted fermions $\rho^\mu=(\rho^a,\rho^I)$ which are 1-forms on the worldsheet. The action is given by \cite{Hofman:2000ce,Hofman:2002cw,Witten:1991zz,Witten:2003nn}:
\begin{equation}
S = t \int_\Sigma\left( g_{\mu\bar\mu}\d \phi^\mu\wedge*\d\bar \phi^{\bar\mu} - g_{\mu\bar\mu}\rho^\mu\wedge*D\chi^{\bar\mu}\right) + \frac{1}{\kappa}\int_\Sigma\left( \rho^\mu\wedge D\theta_\mu - \frac{1}{2}R^\rho_{\mu\bar\mu\nu}\rho^\mu\wedge\rho^\nu\chi^{\bar\mu}\theta_\rho \right),
\end{equation}
where $R^\rho_{\mu\bar\mu\nu}$ is the curvature of the target space manifold, here taken to be $X$, and $D$ is the covariant derivative. This action has a BRST symmetry\footnote{We use a shorthand notation since the BRST operator acts by (anti-)commutation. For example, $Q\bar{\phi}^{\bar{\mu}} \equiv [Q,\bar{\phi}^{\bar{\mu}}]$.} given by
\begin{equation}\label{eq:BRST}
Q\bar \phi^{\bar\mu} = \chi^{\bar\mu},\quad Q\rho^\mu = \d \phi^\mu,\quad Q\phi^\mu = Q\chi^{\bar\mu} = Q\theta_\mu = 0.
\end{equation}
These BRST transformations are generated by the zero modes of the supercurrents $G^+$ and $\bar G^+$ of the mother ${\cal N}=(2,2)$ theory, $Q=G_0^+ + \bar G_0^+$. This BRST symmetry allows us the action to be written as the sum of a topological term and a BRST exact term:
\begin{equation}
\begin{aligned}
S &= \frac{1}{\kappa}\int_\Sigma\rho^\mu\wedge\d\theta_\mu + Q\int_\Sigma\left(tg_{\mu\bar\mu}\rho^\mu\wedge*\d\bar \phi^{\bar\mu} - \frac{1}{2\kappa}\Gamma^\rho_{\mu\nu}\rho^\mu\wedge\rho^\nu\theta_\rho\right)\\
&= \frac{1}{\kappa}\int_\Sigma\rho^\mu\wedge\d\theta_\mu + t\int_\Sigma\left(g_{\mu\bar\mu}\d\phi^\mu\wedge*\d\bar \phi^{\bar\mu} - g_{\mu\bar\mu}\rho^\mu\wedge*D\chi^{\bar\mu}\right) -
Q\int_\Sigma\left(\frac{1}{2\kappa}\Gamma^\rho_{\mu\nu}\rho^\mu\wedge\rho^\nu\theta_\rho\right).
\end{aligned}
\end{equation}

From the first line, we notice that the theory is independent of the coupling constant $t$, as its dependence is BRST-exact. This will be very useful in computing the correlation functions, as we are free to take the limit $t\to\infty$. {The OPEs of the fundamental fields can be read off from the quadratic part of the B-model action above. For the bosonic fields $\phi^\mu,\bar \phi^{\bar\mu}$, we have:
\begin{equation}\label{eq:OPEbosonic}
\begin{aligned}
\phi^\mu(\sigma_1) \bar \phi^{\bar\mu}(\sigma_2) \sim -\frac{1}{4\pi t}g^{\mu\bar\mu}\ln|\sigma_1-\sigma_2|^2.
\end{aligned}
\end{equation}
For the fermionic fields $\rho^\mu,\chi^{\bar\mu},\theta_\mu$, we must write the decomposition $\rho^\mu = \rho^\mu_\sigma \d\sigma + \rho^\mu_{\bar\sigma}\d\overline{\sigma}$, and therefore the non-vanishing OPEs are:
\begin{equation}\label{eq:OPEfermionic}
\begin{aligned}
&\rho_{\sigma}^\mu(\sigma_1)\theta_\nu(\sigma_2) \sim \frac{i\kappa}{4\pi}\frac{\delta^\mu_\nu}{\sigma_1-\sigma_2},\ \ \ \ \ \ \ \ \ \rho_{\bar\sigma}^\mu(\sigma_1)\theta_\nu(\sigma_2) \sim -\frac{i\kappa}{4\pi}\frac{\delta^\mu_\nu}{\overline{\sigma}_1-\overline{\sigma}_2},\\
&\rho_{\sigma}^\mu(\sigma_1)\chi^{\bar\mu}(\sigma_2) \sim  -\frac{1}{4\pi t}\frac{g^{\mu\bar\mu}}{\sigma_1-\sigma_2},\ \ \ \ \ \rho_{\bar{\sigma}}^\mu(\sigma_1)\chi^{\bar\mu}(\sigma_2) \sim \frac{1}{4\pi t}\frac{g^{\mu\bar\mu}}{\overline{\sigma}_1-\overline{\sigma}_2},
\end{aligned}
\end{equation}}

From the twisted $\mathcal{N}=(2,2)$ superconformal algebra the energy-momentum tensor of the theory is BRST-exact, $T=\{G^+,G^-\}=\{Q,b\} $ and $ \bar T=\{\bar G^+,\bar G^-\}=\{Q,\bar b\}$, where $\{G^+,G^-\}(w)\equiv\oint_{w}\frac{dz}{2\pi i}\,G^+(z)\,G^-(w)$, so that only
the zero mode $G^+_0$ enters. The spin-two supercharges $G^-$ and $\bar G^-$ acts as an effective $b$-ghost, $b\equiv G^-$ and $\bar b\equiv\bar G^-$, so that the correlators of the topological sigma-model can be integrated over the moduli space of Riemann surfaces, promoting it to a topological string \cite{Bershadsky:1993cx}. It has the following action on the worldsheet fields:
\begin{equation}\label{eq:bghost}
\begin{aligned}
b\phi^\mu &= \rho^\mu, &\quad b\theta_\mu &= \kappa t g_{\mu\bar{\mu}}* d\bar{\phi}^{\bar{\mu}} - \Gamma^{\sigma}_{\mu\nu}\rho^\nu\theta_\sigma,\\
b\bar{\phi}^{\bar{\mu}} &= 0, &\quad b\rho^\mu &= -\frac{1}{2}\Gamma^\mu_{\nu\sigma}\rho^\nu\rho^\sigma,\\
b\chi^{\bar{\mu}} &= d\bar{\phi}^{\bar{\mu}},
\end{aligned}
\end{equation}
where the action of the 1-form field $b = b(z)dz + \bar b(\bar z)d\bar z$ is given in terms of the $(-1)$-mode of the component field as:
\begin{equation}
b\phi \equiv b_{-1}\varphi~dz + \bar b_{-1}\varphi~d\bar z,
\end{equation}
where:
\begin{equation}
b_{-1}\varphi(w,\bar w) \equiv \oint_w \frac{dz}{2\pi i}\,b(z)\varphi(w,\bar w),\ \ \ \bar b_{-1}\varphi(w,\bar w) \equiv \oint_w \frac{d\bar z}{2\pi i}\,\bar b(\bar z)\varphi(w,\bar w).
\end{equation}

\paragraph{Closed string vertex operator. } Dolbeault cohomology classes of the target space $X$ can be mapped to closed string vertex operators in the B-model \cite{Witten:1991zz, Witten:2003nn}. Let $T^{1,0}X$ be the holomorphic tangent bundle of $X$, and take $V$ to be a $(0,p)$-form on $X$ with values in $\wedge^q T^{1,0}X$:
\begin{equation}
V = d\bar \phi^{\bar\mu_1}\wedge\cdots\wedge d\bar \phi^{\bar\mu_p}V_{\bar\mu_1\cdots\bar\mu_p}{}^{\nu_1\cdots\nu_q}\frac{\partial}{\partial \phi^{\nu_1}}\wedge\cdots\wedge \frac{\partial}{\partial \phi^{\nu_q}}.
\end{equation}
If $V$ is $\bar\partial$-closed, then its class $[V]\in\ker\bar\partial/\operatorname{Im}\bar\partial$ defines an element of $H^p_{\bar\partial}(X,\wedge^q T^{1,0}X)$. For every element $V$, we associate a vertex operator ${\cal O}_V$ through the map:
\begin{equation}\label{eq:MapCohomology}
V \;\longmapsto\; \mathcal{O}_V = V_{\bar\mu_1\cdots\bar\mu_p}{}^{\nu_1\cdots\nu_q}\, \chi^{\bar\mu_1}\cdots\chi^{\bar\mu_p}\,\theta_{\nu_1}\cdots\theta_{\nu_q},
\end{equation}
which is defined by the replacements $d\bar \phi^{\bar\mu}\to\chi^{\bar\mu}$ and $\frac{\partial}{\partial \phi^{\nu}}\to\theta_{\nu}$. Under this map the BRST operator \eqref{eq:BRST} acts as $\bar\partial$, so $\mathcal{O}_V$ are the representatives of the BRST cohomology of the $B$-model. The ghost number of the operator is defined to be $n=p+q$.

The deformations we will study are given by ghost number $n=2$ vertex operators with $(p,q)=(2,0)$. These parametrize a set of deformations of the generalized complex structure of $X$ \cite{Pestun:2006rj}. Geometrically these are holomorphic global sections of $\wedge^2TX$, and can be easily written using the homogeneous coordinates on $X$ of $\mathbb{PT}$. We will consider the following global holomorphic sections:
\begin{equation}\label{eq:GlobalSection}
Z^{A}Z^{B} \frac{\partial}{\partial Z^{C}}\wedge\frac{\partial}{\partial Z^{D}},\ \ \ Z^{A}W^{I} \frac{\partial}{\partial Z^{B}}\wedge\frac{\partial}{\partial W^{J}},\ \ \ W^IW^J\frac{\partial}{\partial W^{K}}\wedge\frac{\partial}{\partial W^{L}}.
\end{equation}
These represent elements of the Dolbeault cohomology group $H^0_{\bar\partial}(X,\wedge^2T^{1,0}X)$ in terms of coordinates on $\mathbb{C}^8$. The catch is that bivectors of the form $V\wedge E$ are elements proportional to the Euler vector field $E=Z^A\frac{\partial}{\partial Z^A} - W^I\frac{\partial}{\partial W^I}$. Although they are not zero on $\mathbb{C}^8$, these elements correspond to zero on $X$. See appendix \ref{app:local} for details.

Going to local coordinates (see appendix \ref{app:local}) and then applying the map \eqref{eq:MapCohomology}, we get a ghost number 2 vertex operator:
\begin{equation}
\gamma^{(2)} = V^{\mu\nu}(\phi)\theta_\mu\theta_\nu,
\end{equation}
where we employed the notation $\mu \equiv (a,I)$. In the presence of the brane, we can conveniently split the vertex operator in three parts:
\begin{equation}\label{eq:operators}
\begin{aligned}
&\gamma^{(2)} = t_c\gamma_c^{(2)} + t_m\gamma_m^{(2)} + t_r\gamma_r^{(2)},\\
\end{aligned}
\end{equation}
where we separate the expression into three different terms, each with similar structures:
\begin{equation}
    \begin{split}
        \gamma^{(2)}_c&=V^{ab}(z)\theta_a\theta_b,\\ \gamma^{(2)}_m&=V^{aI}(z,w)\theta_a\theta_I + V^{Ia}(z,w)\theta_I\theta_a,\\  \gamma^{(2)}_r&=V^{IJ}(w)\theta_I\theta_J,
    \end{split}
\end{equation}
with $t_c, t_m, t_r$ three different arbitrary constants, parametrizing the three different terms, with $\gamma_c$ involving only directions tangent to the brane, $\gamma_r$ with only directions normal to it, and $\gamma_m$ mixing the two. The functions $V^{ab}(z)$, $V^{aI}(z,w)$, and $V^{IJ}(w)$ are given by the following polynomials of $z^a$ and $w^I$:
\begin{align}
\begin{split}
V^{ab}(z) &= V^{ab} + V_c{}^{ab}z^c + V_{cd}{}^{ab}z^cz^d + V_c{}^{b}z^cz^a + V_{cd}{}^{a}z^c z^d z^b,\\
V^{aI}(z,w) &= -V^{Ia}(z,w) = V_J{}^{Ia}w^J + V_{Jb}{}^{Ia}w^Jz^b + V_{Jb}{}^{I}w^Jz^bz^a,\\
V^{IJ}(w) &= V_{KL}{}^{IJ}w^kw^L.
\end{split}
\end{align}

We can use the $b$-ghost \eqref{eq:bghost} to help on computing the integrated operators via descend equations. The application of one $b$-ghost on $\gamma^{(2)}$ gives us a ghost number 1 operator satisfying the first descend equation:
\begin{align}
\begin{split}
&\gamma^{(1)}=\partial_\rho V^{\mu\nu}\rho^\rho\theta_\mu\theta_\nu + 2\kappa t V^{\mu\nu}g_{\mu\bar \mu}*d\bar \phi^{\bar \mu}\theta_\nu - 2V^{\mu\nu}\Gamma^\lambda_{\mu\rho}\rho^\rho\theta_\lambda\theta_\nu.
\end{split}
\end{align}
Another application of the $b$-ghost gives us the ghost number zero operator:
\begin{equation}
\begin{aligned}\label{eq:integrated}
\gamma^{(0)}&=\ \frac{1}{2}\partial_\rho\partial_\sigma V^{\mu\nu}\rho^\rho\rho^\sigma\theta_\mu\theta_\nu - \frac{1}{4}\partial_\rho V^{\mu\nu}\Gamma^{\rho}_{\sigma\lambda}\rho^\sigma\rho^\lambda\theta_\mu\theta_\nu + \kappa t\partial_\rho V^{\mu\nu}g_{\mu\bar\mu}\rho^\rho *d\bar\phi^{\bar\mu}\theta_\nu \\
 &- \partial_\rho V^{\mu\nu}\Gamma^\sigma_{\mu\lambda}\rho^\rho\rho^{\lambda}\theta_\sigma\theta_\nu + \kappa t \partial_\rho V^{\mu\nu}g_{\nu\bar\nu}\rho^\rho*d\bar\phi^{\bar\nu}\theta_\mu + (\kappa t)^2V^{\mu\nu}g_{\mu\bar\mu}g_{\nu\bar\nu} *d\bar\phi^{\bar\mu}*d\bar\phi^{\bar\nu}\\
&-\kappa t V^{\mu\nu}g_{\mu\bar\mu}\Gamma^\sigma_{\nu\lambda}*d\bar\phi^{\bar\mu}\rho^\lambda\theta_\sigma + \kappa t V^{\mu\nu}\Gamma^\rho_{\sigma\mu}g_{\rho\bar\rho}\rho^\sigma*d\bar\phi^{\bar\rho}\theta_\nu - \partial_\sigma (V^{\mu\nu}\Gamma^\lambda_{\mu\rho})\rho^\sigma\rho^\rho\theta_\lambda\theta_\nu\\
&+\frac{1}{2}V^{\mu\nu}\Gamma^\lambda_{\mu\rho}\Gamma^{\rho}_{\sigma\delta}\rho^\sigma\rho^\theta\theta_\lambda\theta_\nu - 2\kappa tV^{\mu\nu}\Gamma^\lambda_{\mu\rho}\rho^\rho g_{\lambda\bar\lambda}*d\bar\phi^{\bar\lambda}\theta_\nu + 2V^{\mu\nu}\Gamma^\lambda_{\mu\rho}\Gamma^{\delta}_{\lambda\sigma}\rho^\rho\rho^\sigma\theta_\delta\theta_\nu.
\end{aligned}
\end{equation}
In order to obtain the individual deformations, we set
\begin{equation}
\gamma^{(i)}_c = \gamma^{(i)}\Big|_{t_m=t_r=0},\quad \gamma^{(i)}_m = \gamma^{(i)}\Big|_{t_c=t_r=0},\quad \gamma^{(i)}_r = \gamma^{(i)}\Big|_{t_c=t_m=0}
\end{equation}
for $i=0,1,2$.

\paragraph{Open string vertex. } As we reviewed in section \ref{sec:Review}, the open string sector of the B-model is given by a hCS theory. The open string is described by unintegrated vertex operators at the boundary $\mathbb{PT}$, given by
\begin{equation}
A^{(1)} = \chi^{\bar a}{\cal A}_{\bar a}(z,\bar z, \theta_I).
\end{equation}
The corresponding integrated vertex is
\begin{equation}
\begin{aligned}
A^{(0)} &= d\bar z^{\bar a}{\cal A}_{\bar a}(z,\bar z, \theta_I) + \chi^{\bar a}\rho^a\partial_{a}{\cal A}_{\bar a}(z,\bar z, \theta_I) + \kappa t~\chi^{\bar a}\partial^I{\cal A}_{\bar a}(z,\bar z, \theta_I) * d\bar w_I~.
\end{aligned}
\end{equation}
The field ${\cal A}_{\bar a}$ is the coefficients of the 1-form gauge field described by the hCS theory \eqref{eq:hCS}. It expands in terms of the fermionic variables $\theta$ as:
\begin{equation}
\begin{split}
    {\cal A}_{\bar a}(z,\bar z, \theta) &= a_{\bar a}{}(z,\bar z) + \psi_{\bar a}^I(z,\bar z)\theta_I + \phi_{\bar a}^{IJ}(z,\bar z)\theta_I\theta_J\\ &+ \bar\psi_{\bar aI}(z,\bar z)\epsilon^{IJKL}\theta_J\theta_K\theta_L + b_{\bar a}(z,\bar z)\epsilon^{IJKL}\theta_I\theta_J\theta_K\theta_L.
\end{split}
\end{equation}

\medskip

\noindent
Next, we will consider correlation functions of open and closed string vertex operators.

\medskip
\subsection{Deformations as open-closed amplitudes}

With the relevant open and closed string vertex operators in hand we proceed to compute their correlation functions. These give open-closed amplitudes that tells us how the presence of a closed string background deforms the low-energy effective field theory on the brane \cite{Hofman:2000ce, Hofman:2002cw}. Concretely, we compute disk four-point functions with three open string vertex operators living on the D5-Brane wrapping $\mathbb{PT}$ and one closed string vertex operator corresponding to the closed string background we turn on. The result is a deformation of the cubic vertex of the holomorphic Chern--Simons action \eqref{eq:hCS}.

{To compute these amplitudes, we first write the propagators of the worldsheet fields on the disk, which depend on the boundary conditions imposed by the brane. We represent the disk by the upper half-plane
\begin{equation}
\mathbb{H} = \left\{ u\in\mathbb{C}\ |\ {\rm Im}\,u>0 \right\},
\end{equation}
the open string vertex operators are inserted at the boundary $\partial\mathbb{H}=\mathbb{R}\cup\{\infty\}$, where the boundary conditions are imposed. The closed string vertex operators are inserted in the bulk $\mathbb{H}$. The conformal Killing group is $PSL(2,\mathbb{R})$, which allow us to fix three real positions. On the upper half-plane $\mathbb H$, the D5-brane wrapping $\mathbb{PT}$ imposes Neumann boundary conditions for the bosonic fields along the brane $z^a$ and $\bar z^{\bar a}$. By BRST symmetry, $\chi^{\bar a} = Q\bar z^{\bar a}$ obeys the same condition, while the fermion $\theta_a$ obeys a Dirichlet condition:
\begin{equation}
\begin{aligned}
&\partial_yz^a=\partial_y\bar z^{\bar a} = \partial_y \chi^{\bar a} =0\\
&\theta_a\big|_{\partial\mathbb H}=0.
\end{aligned}
\end{equation}
On the other hand, Dirichlet boundary conditions are imposed to bosonic fields transverse to the boundary $w, \bar w$, as well for the fermionic field $\chi^{\bar I}$, and Newmann boundary conditions for the fermion $\theta_I$:
\begin{equation}
\begin{aligned}
&w^I\big|_{\partial\mathbb H}=\bar w^{\bar I}\big|_{\partial\mathbb H}=\chi^{\bar I}\big|_{\partial\mathbb H}=0,\\
&\partial_y\theta_I\big|_{\mathbb R}=0.
\end{aligned}
\end{equation}
The correlators of the bosonic fields, respecting the corresponding boundary conditions above are:
\begin{align}
\big\langle \bar z^{\bar b}(u)\,z^a(v)\big\rangle&=-\frac{1}{4\pi t}\,g^{a\bar b}\Big(\ln|v-u|^2+\ln|v-\bar u|^2\Big),\\
\big\langle \bar w^{\bar J}(u)\,w^I(v)\big\rangle&=-\frac{1}{4\pi t}\,g^{I\bar J}\Big(\ln|v-u|^2-\ln|v-\bar u|^2\Big),
\end{align}
Denoting $\psi_a=\,g_{a\bar a}*d\bar z^{\bar a}$ and $\psi_I=\,g_{I\bar I}*d\bar w^{\bar I}$, the amplitude computations involves contractions between $z^a$ with $\psi_a$, and $w^I$ with $\psi_I$. The correlators involving these fields are:
\begin{align}
\big\langle\psi_a(u)\,z^c(v)\big\rangle&=-\frac{1}{4\pi t}\,\delta_a^c\;*\Big(\frac{du}{u-v}+\frac{d\bar u}{\bar u-\bar v}+\frac{du}{u-\bar v}+\frac{d\bar u}{\bar u-v}\Big),\\
\big\langle\psi_I(u)\,w^J(v)\big\rangle&=-\frac{1}{4\pi t}\,\delta_I^J\;*\Big(\frac{du}{u-v}+\frac{d\bar u}{\bar u-\bar v}-\frac{du}{u-\bar v}-\frac{d\bar u}{\bar u-v}\Big).
\end{align}
Similarly, the correlators between the fermionic fields $\rho$ and $\theta$ are:
\begin{align}
\big\langle\rho^b_{\sigma}(\sigma_1)\,\theta_a(\sigma_2)\big\rangle&=\frac{i\kappa}{4\pi}\,\delta^b_a\left(\frac{1}{\sigma_1-\sigma_2}-\frac{1}{\sigma_1-\bar\sigma_2}\right),\\
\big\langle\rho^b_{\bar\sigma}(\sigma_1)\,\theta_a(\sigma_2)\big\rangle&=-\frac{i\kappa}{4\pi}\,\delta^b_a\left(\frac{1}{\bar\sigma_1-\bar\sigma_2}-\frac{1}{\bar\sigma_1-\sigma_2}\right),
\end{align}
and
\begin{align}
\big\langle\rho^J_{\sigma}(\sigma_1)\,\theta_I(\sigma_2)\big\rangle&=\frac{i\kappa}{4\pi}\,\delta^J_I\left(\frac{1}{\sigma_1-\sigma_2}+\frac{1}{\sigma_1-\bar\sigma_2}\right),\\
\big\langle\rho^J_{\bar\sigma}(\sigma_1)\,\theta_I(\sigma_2)\big\rangle&=-\frac{i\kappa}{4\pi}\,\delta^J_I\left(\frac{1}{\bar\sigma_1-\bar\sigma_2}+\frac{1}{\bar\sigma_1-\sigma_2}\right).
\end{align}}

The zero-mode measure on the disk is saturated at total ghost number $7$, with  three $\chi^{\bar a}$ and four $\theta_I$. The correlators are given by:
\begin{equation}
\label{eq:zero-mode-measure}
\big\langle \chi^{\bar a}\,\chi^{\bar b}\,\chi^{\bar c} \big\rangle = \epsilon^{\bar a\bar b\bar c}~,
\qquad
\big\langle \theta_I\,\theta_J\,\theta_K\,\theta_L \big\rangle = \epsilon_{IJKL}\,,
\end{equation}
which produce $\int_{\mathbf{PT}}\Omega^{3|4}\,\mathrm{Tr}(\cdots)$.

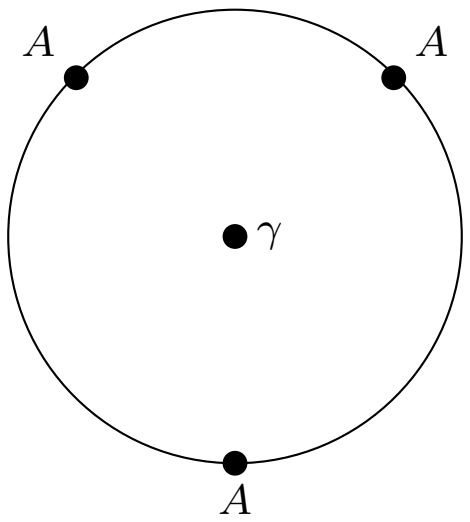
\begin{figure}
\vspace{.5cm}
\begin{center}
\begin{tikzpicture}
  \begin{feynman}
    \def\radius{1.5}
    \draw (0,0) circle (\radius);
    \vertex[label=right : {\scriptsize $\gamma$} ] (c) at (0,0);
    \vertex[label=above: {\scriptsize $A\hspace{.5cm}$ } ] (i1) at (-1.05, 1.05);
    \vertex[label=below: {\scriptsize $A$} ] (o1) at (0,-1.5);
    \vertex[label=above: {\scriptsize $\hspace{.5cm}A$} ] (i2) at (1.05, 1.05);
    \vertex[dot] (t1) at (c) {};
    \vertex[dot] (t2) at (i1) {};
    \vertex[dot] (t3) at (i2) {};
    \vertex[dot] (t4) at (o1) {};
  \end{feynman}
\end{tikzpicture}
\end{center}
\vspace{0.3cm}
\caption{Diagram contributing for the open-closed amplitude. The total ghost number carried by the unintegrated insertions must equal 7.}
\label{fig:witten_diagrams}
\end{figure}

In computing the correlators there is a choice in which vertex operators are fixed or integrated, see figure \ref{fig:witten_diagrams}. The end result should be independent of this choice, since different assignments of integrated or fixed vertex operators are related by BRST-exact terms. We verify this by explicit computations below.

\paragraph{Correlator with $\gamma_c$. } We will first study how the vertex operators given by $\gamma_c$ deform the open string theory. We can use different combinations of integrated and fixed vertex operators as long as the vacuum ghost number anomaly is saturated.

For the first correlator:
\begin{equation}
\begin{aligned}
&\left\langle \gamma_c^{(2)}(u) A^{(1)}(0)\int d\sigma_1 A^{(0)}(\sigma_1)\int d\sigma_2 A^{(0)}(\sigma_2)\right\rangle\\
=&\int d\sigma_1 d\sigma_2\bigg\langle\hspace{-.2cm}\left(V^{ab}(z)\theta_{a}\theta_{b}\right)(u) \left(\chi^{\bar a}{\cal A}_{\bar a}\right)(0)\left(\chi^{\bar a_1}\rho^{a_1}\partial_{a_1} {\cal A}_{\bar a_1}\right)(\sigma_1)\left(\chi^{\bar a_2}\rho^{a_2}\partial_{a_2} {\cal A}_{\bar a_2}\right)(\sigma_2)\hspace{-.1cm}\bigg\rangle.
\end{aligned}
\end{equation}
The field $\theta_a$ has no zero-modes, and therefore these are the fields that will contribute to the contractions. $\theta_a(u)$ will contract with $\rho^a(\sigma_i)$, giving a propagator of the form $\frac{\kappa}{u-\sigma_i}$. The fields $\rho$ and $\d\bar z$ also have no zero-modes, but the other contractions involving them will come with a factor of $1/t$, which vanishes for $t\to\infty$. The result of the contractions on the correlator above then gives:
\begin{equation}
\begin{aligned}
=&\ I(u)\bigg\langle V^{ab}(z)\left(\chi^{\bar a_1}\partial_{a} {\cal A}_{\bar a_1}\right)\left(\chi^{\bar a_2}\partial_{b} {\cal A}_{\bar a_2}\right)\left(\chi^{\bar a}{\cal A}_{\bar a}\right)\bigg\rangle,\\
\end{aligned}
\end{equation}
where $I(u)$ is the integral resulting from the correlators involving $\theta$ with $\rho$:
\begin{equation}
I=2\left(-\frac{i\kappa}{2\pi}\right)^2\int d\sigma_1 d\sigma_2\left(\frac{1}{\sigma_1-u}-\frac{1}{\sigma_1-\bar u}\right)\left(\frac{1}{\sigma_2-u}-\frac{1}{\sigma_2-\bar u}\right).
\end{equation}
Taking into account that the integral is ordered by $\sigma_1<\sigma$, the result is independent of $u$ and equals to $\frac{1}{2}(2\pi i)^2$:
\begin{equation}
\begin{aligned}
=&\; 2\left(-\frac{i\kappa}{2\pi}\right)^2 \frac{1}{2}\,(2\pi i)^2\bigg\langle V^{ab}\left(\chi^{\bar a_1}\partial_{a} {\cal A}_{\bar a_1}\right)\left(\chi^{\bar a_2}\partial_{b} {\cal A}_{\bar a_2}\right)\left(\chi^{\bar a}{\cal A}_{\bar a}\right)\bigg\rangle\\
=&\; \kappa^2 \int_{\mathbf{PT}}\Omega^{3|4}\wedge\,\mathrm{Tr}\big(V^{ab}\,\partial_a{\cal A}\wedge\partial_b{\cal A}\wedge{\cal A}\big)
\end{aligned}
\end{equation}

\medskip
\noindent

For the correlator involving $\gamma_c^{(1)}$, we fix the two unintegrated open-string vertex operators at $0$ and $1$. This leaves a residual Möbius symmetry, whose orbits are the arcs in $\mathbb{H}$ joining $0$ and $1$. We fix it by restricting the closed-string vertex to the curve $C=\{u=\frac{1}{2}+iy,\ y>0\}$, which crosses each orbit exactly once. The integrated open string is then defined inside the $[0,1]$ interval. The correlator is then:
\begin{equation}
\begin{aligned}
&\left\langle \oint du\ \gamma_c^{(1)}(u)A^{(1)}(0) \int d\sigma_1 A^{(0)}(\sigma_1) A^{(1)}(1)\right\rangle\\
=\ &\oint du\int d\sigma_1\bigg\langle \Big(2\kappa t V^{ab}(z)\theta_ag_{b\bar b}*d\bar z^{\bar b}\Big)(u)\Big(\chi^{\bar c}{\cal A}_{\bar c}\Big)(0) \Big(\chi^{\bar a_1}\rho^{a_1}\partial_{a_1} {\cal A}_{\bar a_1}\Big)(\sigma_1) \Big(\chi^{\bar d}{\cal A}_{\bar d}\Big)(1)\bigg\rangle.
\end{aligned}
\end{equation}
The term $\kappa t\,g_{b\bar b}*d\bar z^{\bar b}$ will contract with the $z$ inside ${\cal A}(0)$ and ${\cal A}(1)$ on the boundary, giving the propagator $-\frac{1}{2\pi t}*\big(\frac{du}{u-x}+\frac{d\bar u}{\bar u-x}\big)$ and putting $\partial_b$ on ${\cal A}(0)$ and ${\cal A}(1)$. The field $\theta_a$ contracts with $\rho^{a_1}(\sigma_1)$, which gives $-\frac{i\kappa}{2\pi}\big(\frac{1}{\sigma_1-u}-\frac{1}{\sigma_1-\bar u}\big)d\sigma_1$ and puts $\partial_a$ on ${\cal A}(\sigma_1)$:
\begin{equation}
\begin{aligned}
=\ &I(0)\bigg\langle  V^{ab}(z) \Big(\chi^{\bar c}\partial_b{\cal A}_{\bar c}\Big) \Big(\chi^{\bar a_1}\partial_{a} {\cal A}_{\bar a_1}\Big) \Big(\chi^{\bar d}{\cal A}_{\bar d}\Big)\bigg\rangle\\
+\ &I(1)\bigg\langle  V^{ab}(z) \Big(\chi^{\bar c}{\cal A}_{\bar c}\Big) \Big(\chi^{\bar a_1}\partial_{a} {\cal A}_{\bar a_1}\Big) \Big(\chi^{\bar d}\partial_b{\cal A}_{\bar d}\Big)\bigg\rangle,
\end{aligned}
\end{equation}
where $I(0)$ is the integral resulting from the contractions described above:
\begin{equation}
I(x) = 2\kappa\left(-\frac{1}{2\pi}\right)\int_C *\Big(\frac{du}{u-1}+\frac{d\bar u}{\bar u-1}\Big) \left(-\frac{i\kappa}{2\pi}\right)\int_{0}^{1} d\sigma_1 \Big(\frac{1}{\sigma_1-u}-\frac{1}{\sigma_1-\bar u}\Big),
\end{equation}
which are evaluated to $I(0) = i\pi^2$, and $I(1) = -i\pi^2$. The correlator then reads:
\begin{equation}
\begin{aligned}
=\ &\frac{i\kappa^2}{2\pi^2}\Big(i\pi^2\,\big\langle V^{ab}\,\partial_b{\cal A}\,\partial_a{\cal A}\,{\cal A}\big\rangle-i\pi^2\,\big\langle V^{ab}\,{\cal A}\,\partial_a{\cal A}\,\partial_b{\cal A}\big\rangle\Big)\\
=&\; \kappa^2 \int_{\mathbf{PT}}\Omega^{3|4}\wedge\,\mathrm{Tr}\big(V^{ab}\,\partial_a{\cal A}\wedge\partial_b{\cal A}\wedge{\cal A}\big)
\end{aligned}
\end{equation}

Finally, for the correlator involving the full integrated vertex $\gamma_c^{(0)}$, we fix all the three vertex operators at the boundary. The only non-vanishing contribution to the correlator involving the full integrated vertex $\gamma_c^{(0)}$ is given by
\begin{equation}
\begin{aligned}
& \left\langle \int_{\mathbb{H}} \gamma_c^{(0)}(u) A^{(1)}(0)A^{(1)}(1)A^{(1)}(\infty) \right\rangle\\
=\ &\left\langle \int_{\mathbb{H}}((\kappa t)^2V^{ab}g_{a\bar a}g_{b\bar b}*d\bar z^{\bar a}*d\bar z^{\bar b})(u) A_0A_1A_\infty \right\rangle\\
=\ &2\,\kappa^2\,V^{ab}\frac{1}{4\pi^2}\int_{\mathbb{H}}\Big(\frac{du}{u}+\frac{d\bar u}{\bar u}\Big)\wedge\Big(\frac{du}{u-1}+\frac{d\bar u}{\bar u-1}\Big)\;
\big\langle \,\partial_a A_0\;\,\partial_b A_1\;\,A_\infty\big\rangle\\[4pt]
=\ &2\kappa^2\,V^{ab}\frac{1}{4\pi^2}\int_{\mathbb{H}}\frac{u-\bar u}{|u|^2|u-1|^2}\,du\wedge d\bar u\;
\big\langle \,\partial_a A_0\;\,\partial_b A_1\;\,A_\infty\big\rangle\\[4pt]
=\ & \kappa^2 \big\langle V^{ab} \,\partial_a A_0\;\,\partial_b A_1\;\,A_\infty\big\rangle = \kappa^2 \int_{\mathbf{PT}}\Omega^{3|4}\wedge\,\mathrm{Tr}\big(V^{ab}\,\partial_a{\cal A}\wedge\partial_b{\cal A}\wedge{\cal A}\big),
\end{aligned}
\end{equation}
In the third line we contract the two $*d\bar z$’s with the fields $\phi$ inside $A_0$ and $A_1$, where $A_x$ denotes $A^{(1)}(x) = \chi^{\bar a}{\cal A}_{\bar a}(x)$. Each contraction puts a derivative $\partial_a$ on the corresponding field, and the factors of $t$ cancel against the $(\kappa t)^2$ of the vertex. The factor of $2$ counts the two ways of assigning the two $*d\bar z$’s to $A_0$ and $A_1$; these are equal by the antisymmetry of both $V^{ab}$ and the wedge product. Contractions with $A_\infty$ do not contribute, since the corresponding correlator decays as $1/s$ when $s\to\infty$.

The result is then independent of the choice of ghost number for the vertex operators, and gives a deformation of the hCS:
\begin{equation}\label{eq:correlatorconf}
\begin{split}
\left\langle\gamma_c^{(2)}{A}^{(1)}\int {A}^{(0)} \int {A}^{(0)} \right\rangle &= \left\langle\int\gamma_c^{(1)}{A}^{(1)}{A}^{(1)} \int {A}^{(0)} \right\rangle = \left\langle \int \gamma_c^{(0)}{A}^{(1)} {A}^{(1)} {A}^{(1)} \right\rangle\\
=&\; \kappa^2 \int_{\mathbf{PT}}\Omega^{3|4}\wedge\,\mathrm{Tr}\big(V^{ab}\,\partial_a{\cal A}\wedge\partial_b{\cal A}\wedge{\cal A}\big)
\end{split}
\end{equation}

\paragraph{Correlator with $\gamma_m$.} Analogously, we we will compute the 4-point correlator using the bivector $\gamma_m$. Again, we will use different combinations of integrated and fixed vertex operators to compute the correlators.

For the correlator with one closed string vertice at fixed position we have the following non-zero contributions at the $t\to\infty$ limit:
\begin{equation}
\begin{aligned}
&\left\langle \gamma_m^{(2)}(u) A^{(1)}(0)\int d\sigma_1 A^{(0)}(\sigma_1)\int d\sigma_2 A^{(0)}(\sigma_2)\right\rangle\\
=&\int d\sigma_1 d\sigma_2\bigg\langle\hspace{-.2cm}\left(V^{aI}(z,w)\theta_{a}\theta_{I}\right)(u) \left(\chi^{\bar a}{\cal A}_{\bar a}\right)(0)\left(\chi^{\bar a_1}\rho^{a_1}\partial_{a_1} {\cal A}_{\bar a_1}\right)(\sigma_1)\left( \kappa t\ \chi^{\bar a_2}\partial^I{\cal A}_{\bar a_2} * d\bar w_I \right)(\sigma_2)\hspace{-.1cm}\bigg\rangle.
\end{aligned}
\end{equation}
The surviving term is given by contracting $\theta_a$ with $\rho^{a_1}$, and $w$ in $V^{aI}$ with $* d\bar w$, and the result gives:
\begin{equation}\label{eq:correlatormixedPartial}
=\kappa^2 \int_{\mathbb{PT}}\Omega^{3|4}\wedge \Tr\left(\partial_JV^{aI}\partial_a{\cal A}\wedge\theta_I\partial^J{\cal A}\wedge{\cal A}\right).
\end{equation}

For the correlator involving 3 vertice operators at fixed positions, the only non-vanishing contribution to the correlator is given by:
\begin{equation}
\begin{aligned}
&\left\langle \int d^2u\ \gamma_m^{(0)}(u) A^{(1)}(0)A^{(1)}(1) A^{(1)}(\infty)\right\rangle\\
=&\int d^2u\bigg\langle \Big( \kappa t \partial_JV^{aI}(z)\theta_Ig_{a\bar a}*d\bar z^{\bar a}\rho^J\Big)(u) \Big(\chi^{\bar c}{\cal A}_{\bar c}\Big)\Big(\chi^{\bar d}{\cal A}_{\bar d}\Big)\Big(\chi^{\bar e}{\cal A}_{\bar e}\Big)\bigg\rangle.
\end{aligned}
\end{equation}
Again, the surviving term is given by contracting $d\bar z^{\bar a}$ with $z_a$ and $\rho^J$ with $\theta_J$. The result is again equation \eqref{eq:correlatormixedPartial}.

\medskip
The correlator with two closed string vertex fixed can be computed similarly, sharing features from the first and the second ones: the relevant terms in $\gamma^{(1)}_m$ for the correlator are $\kappa t V^{aI}g_{a\bar a}\theta_Id\bar z^{\bar a}$ and $\partial_JV^{aI}\rho^J\theta_a\theta_J$. In the first term, $w$ and $d\bar z^{\bar a}$ contracts with $* d\bar w$ and $z^a$ of the open string vertices, while in the second term, $\rho^I$ and $\theta_a$ contracts with $\theta_I$ and $\rho^a$ of the open string vertices. The result is again equation \eqref{eq:correlatormixedPartial}.

 Again, the correlator is independent of the ghost number we use:
\begin{equation}\label{eq:ThreeCorrelatorsMixed}
\left\langle\gamma_m^{(2)}{\cal A}^{(1)}\int {\cal A}^{(0)} \int {\cal A}^{(0)} \right\rangle = \left\langle\int\gamma_m^{(1)}{\cal A}^{(1)}{\cal A}^{(1)} \int {\cal A}^{(0)} \right\rangle = \left\langle \int \gamma_m^{(0)}{\cal A}^{(1)} {\cal A}^{(1)} {\cal A}^{(1)} \right\rangle\nonumber
\end{equation}
\begin{equation}\label{eq:correlatormixed}
=\kappa^2 \int_{\mathbb{PT}}\Omega^{3|4}\wedge \Tr\left(\partial_JV^{aI}\partial_a{\cal A}\wedge\theta_I\partial^J{\cal A}\wedge{\cal A}\right).
\end{equation}
Notice that $\partial_JV^{aI}$ does not depends on the variable $w$, but still on $z$.

\paragraph{Correlator with $\gamma_r$. } The final case involves the correlator with $\gamma_r$, and again the correlators are the same:
\begin{equation}
\left\langle\gamma_R^{(2)}{\cal A}^{(1)}\int {\cal A}^{(0)} \int {\cal A}^{(0)} \right\rangle = \left\langle\int\gamma_R^{(1)}{\cal A}^{(1)}{\cal A}^{(1)} \int {\cal A}^{(0)} \right\rangle = \left\langle \int \gamma_c^{(0)}{\cal A}^{(1)} {\cal A}^{(1)} {\cal A}^{(1)} \right\rangle\nonumber
\end{equation}
\begin{equation}\label{eq:correlatorRcharge}
=\kappa^2 \int_{\mathbb{PT}}\Omega^{3|4}\wedge\Tr\left(\partial_K\partial_LV^{IJ}\ \theta_I\partial^K{\cal A}\wedge\theta_J\partial^L{\cal A}\wedge{\cal A}\right),
\end{equation}
where $\partial_K\partial_KV^{IJ}$ is a constant tensor. The computation is very similar to the others, and therefore we will omit it here.

\medskip
\subsubsection{Higher order deformation}\label{ssec:HigherOrders}

We can obtain the higher order deformation of the cubic vertex by deforming the worldsheet action:
\begin{equation}
S(t) = S_0 - \int_\Sigma\gamma^{(0)},
\end{equation}
where $S_0$ is the undeformed action for the $B$-model. Notice that the vertex operator $\gamma^{(0)}$ contains coupling constants $t=(t_c, t_m, t_r)$, and therefore, the correlation functions acquire a coupling dependence. The 3-point function in the deformed model can be expressed as a correlator in the undeformed model, which gives us deformations at all orders:
\begin{equation}\label{eq:AllOrdersDef}
\left\langle A(0) A(1) A(\infty)\right\rangle(t) = \left\langle\exp\left(\int \gamma^{(0)}\right)A(0) A(1) A(\infty)\right\rangle.
\end{equation}
The deformation at order $k$ then reads:
\begin{equation}
{\cal M}_k \equiv \frac{1}{k!}\left\langle\int \gamma^{(0)}(\sigma_1) \cdots \int \gamma^{(0)}(\sigma_k)A(0) A(1) A(\infty)
\right\rangle.
\end{equation}

This computation gives each deformation order of the action, fixing the relative prefactors for each deformed term. The first order was computed in the last section. The second order is more involved, as we see now. For the vertex $\gamma_c$, we have the following terms contributing for the correlator:
\begin{equation}\label{eq:SecondOrderCorrelator}
\begin{aligned}
{\cal M}_2&=\ \frac{1}{2}  \left\langle \int_{\mathbb{H}} \gamma_c^{(0)}(u) \int_{\mathbb{H}} \gamma_c^{(0)}(w) A_0A_1A_\infty \right\rangle\\
&=\ \frac{1}{2}\left\langle \int_{\mathbb{H}}((\kappa t)^2~V^{ab}g_{a\bar a}g_{b\bar b}*d\bar\phi^{\bar a}*d\bar\phi^{\bar b})(u)\int_{\mathbb{H}} ((\kappa t)^2~V^{cd}g_{c\bar c}g_{d\bar d}*d\bar\phi^{\bar c}*d\bar\phi^{\bar d})(w) A_0A_1A_\infty \right\rangle\\
&+\  \frac{1}{2}\,
\Big\langle\int_{\mathbb{H}}(2\kappa t~\partial_kV^{ab}\rho^k g_{a\bar a}*d\bar\phi^{\bar a}\theta_b)(u)\int_{\mathbb{H}} (2\kappa t~\partial_lV^{cd}\rho^l g_{c\bar c}*d\bar\phi^{\bar c}\theta_d)(w)\,A_0A_1A_\infty\Big\rangle.
\end{aligned}
\end{equation}
The correlator splits into three terms,
\begin{equation}
{\cal M}_2={\cal M}_2^{(1)}+{\cal M}_2^{(2)}+{\cal M}_2^{(3)},
\end{equation}
according to the number of contractions between the two closed string vertices. In ${\cal M}_2^{(1)}$ there is none, and all fields of both $\gamma^{(0)}$ are contracted with the fields at the boundary. In ${\cal M}_2^{(2)}$ and ${\cal M}_2^{(3)}$ there are, respectively, one and two contractions between the closed string vertices. Writing $\psi_a=g_{a\bar a}*d\bar z^{\bar a}$, the two terms of $\gamma^{(0)}$ contributing to the correlator \eqref{eq:SecondOrderCorrelator} are:
\begin{equation}
{\cal O}(u)=\big(V^{ab}\psi_a\psi_b\big)(u),\qquad
{\cal P}(u)=\big(\partial_kV^{ab}\rho^k\psi_a\theta_b\big)(u).
\end{equation}
The correlator ${\cal M}_2^{(1)}$ gives:

\begin{equation}
\begin{aligned}
{\cal M}_2^{(1)}=\ & \frac{1}{2}\,(\kappa t)^4
\Big\langle\int_{\mathbb{H}}{\cal O}(u)\int_{\mathbb{H}} {\cal O}(w)\,A_0A_1A_\infty\Big\rangle\Big|_{u\to\{A_0,A_{1}\},\;w\to\{A_0,A_1\}}\\[4pt]
=\ & 2\cdot\frac{1}{2}(\kappa t)^4J\; \left\langle \int_{\mathbb{H}}{\cal O}(u)V^{cd}\,\partial_cA_0\,\partial_dA_1\,A_\infty \right\rangle\Big|_{u\to\{A_0,A_{1}\}}\\
=\ & 2\cdot2\cdot\frac{1}{2}(\kappa t)^4J^2\; \left\langle V^{ab}V^{cd}\,\partial_a\partial_cA_0\,\partial_b\partial_dA_1\,A_\infty \right\rangle,
\end{aligned}
\end{equation}
where each factor of $2$ counts the two ways of contracting the two $\psi$'s of a vertex with $A_0$ and $A_1$. Each factor of $J$ comes from contracting both $\psi$'s in ${\cal O}(w)$ with $z$ inside $A_0$ and $A_1$, and integrating over the position $w\in\mathbb{H}$:
\begin{equation}
J=\frac{1}{4\pi^2t^2}\int_{\mathbb{H}}\frac{w-\bar w}{|w|^2|w-1|^2}\,dw\wedge d\bar w = \frac{1}{2t^2}.
\end{equation}
Finally, integration over the zero modes gives the integral over the twistor space:
\begin{equation}
\begin{aligned}
{\cal M}_2^{(1)} = \frac{1}{2} \kappa^4\int_{\mathbf{PT}}\Omega^{3|4}\wedge\,V^{ab}V^{cd}\,\Tr\Big(\partial_a\partial_c{\cal A}\wedge\partial_b\partial_d{\cal A}\wedge{\cal A}\Big).
\end{aligned}
\end{equation}
The correlator ${\cal M}_2^{(2)}$ gives:
\begin{equation}
\begin{aligned}
{\cal M}_2^{(2)} =\ & 2\cdot\frac{1}{2}\,(\kappa t)^4
\Big\langle\int_{\mathbb{H}}{\cal O}(u)\int_{\mathbb{H}} {\cal O}(w)\,A_0A_1A_\infty\Big\rangle\Big|_{u\to\{V(w),A_{0,1}\},\;w\to\{A_0,A_1\}}\\[4pt]
=\ & 2\cdot 2\cdot\frac{1}{2}\kappa^4t^2\frac{1}{4\pi^2}\int_{\mathbb{H}}\frac{w-\bar w}{|w|^2|w-1|^2}\,dw\wedge d\bar w\; \left\langle \int_{\mathbb{H}}{\cal O}(u)V^{cd}(w)\,\partial_cA_0\,\partial_dA_1\,A_\infty \right\rangle\Big|_{u\to\{V(w),A_{0,1}\}}\\[4pt]
=\ & 2\cdot 2\cdot 2\cdot\frac{1}{2}\,\kappa^4\frac{1}{4\pi^2}\int_{\mathbb H}\frac{w-\bar w}{|w|^2|w-1|^2}\,dw\wedge d\bar w\; \Big( F(w,0) \Big\langle V^{ab}\partial_aV^{cd}\,\partial_b\partial_cA_0\,\partial_dA_1\,A_\infty \Big\rangle\\[4pt]
\ & \hspace{5cm}+ F(w,1) \Big\langle V^{ab}\partial_aV^{cd}\,\partial_cA_0\,\partial_b\partial_dA_1\,A_\infty \Big\rangle\Big).\\[4pt]
\end{aligned}
\end{equation}
The factor of $2$ in the first line comes from the symmetry $u\leftrightarrow w$ of which vertex contracts with the other, while the additional factors of $2$ in the next lines count the two ways of contracting the two $\psi$'s of each vertex. The function $F(w,x)$, for $x=0,1$, comes from contracting the two $\psi$'s in ${\cal O}(u)$, one with $z$ inside $V^{cd}(w)$ and the other with $z$ inside $A_x$, and integrating over $u\in\mathbb H$:
\begin{equation}
\begin{aligned}
F(w,x) &\equiv \frac{1}{4\pi^2}\int_{\mathbb H}{\frac{1}{2}\Big(\frac{du}{u-w}+\frac{d\bar u}{\bar u-\bar w}+\frac{du}{u-\bar w}+\frac{d\bar u}{\bar u-w}\Big)}\wedge{\Big(\frac{du}{u-x}+\frac{d\bar u}{\bar u-x}\Big)}\\
&= \frac{1}{4\pi^2}\int_{\mathbb H}\frac{1}{2}\Big[{\Big(\frac{1}{u-w}+\frac{1}{u-\bar w}\Big)}\frac{1}{\bar u-x}- {\Big(\frac{1}{\bar u-\bar w}+\frac{1}{\bar u-w}\Big)}\frac{1}{u-x}\Big]du\wedge d\bar u.\\
\end{aligned}
\end{equation}
One can check that:
\begin{equation}
\int_{\mathbb H}\frac{w-\bar w}{|w|^2|w-1|^2}\,dw\wedge d\bar w~ F(w,0) = -\frac{\pi^2}{3},\quad \int_{\mathbb H}\frac{w-\bar w}{|w|^2|w-1|^2}\,dw\wedge d\bar w~ F(w,1) = \frac{\pi^2}{3}.
\end{equation}
Therefore:
\begin{equation}
\begin{aligned}
{\cal M}_2^{(2)} =\ &\frac{\kappa^4}{3}\Bigg(\Big\langle V^{ab}\partial_bV^{cd}\,\partial_a\partial_cA_0\,\partial_dA_1\,A_\infty \Big\rangle -  \Big\langle V^{ab}\partial_bV^{cd}\,\partial_cA_0\,\partial_a\partial_dA_1\,A_\infty \Big\rangle\Bigg)\\
=\ & \frac{1}{3}\kappa^4\int_{\mathbf{PT}}\Omega^{3|4}\wedge\,V^{ab}\partial_bV^{cd}\,\Tr\Big(\partial_a\partial_c{\cal A}\wedge\partial_d{\cal A}\wedge{\cal A}\, - \,\partial_c{\cal A}\wedge\partial_a\partial_d{\cal A}\wedge{\cal A}\Big)
\end{aligned}
\end{equation}

The correlator ${\cal M}_2^{(3)}$ involves both ${\cal O}(u)$ and ${\cal P}(u)$ and is given by:
\begin{equation}
\begin{aligned}
{\cal M}_2^{(3)} =\ & \frac{1}{2}\,(\kappa t)^4
\Big\langle\int_{\mathbb{H}}{\cal O}(u)\int_{\mathbb{H}} {\cal O}(w)\,A_0A_1A_\infty\Big\rangle\Big|_{u\to\{V(w),A_{x}\},\;w\to\{V(u),A_y\}}\\[4pt]
&+\frac{1}{2}\,(2\kappa t)^2
\Big\langle\int_{\mathbb{H}}{\cal P}(u)\int_{\mathbb{H}} {\cal P}(w)\,A_0A_1A_\infty\Big\rangle\Big|_{u\to\{V(w),A_{x}\},\;w\to\{V(u),A_y\}}\\[4pt]
=\ & 2\cdot2\cdot\frac{1}{2}\,\kappa^4\sum_{x\neq y}I(x,y)\,\Big\langle \partial_cV^{ab}\,\partial_aV^{cd}\;\partial_bA_x\;\partial_dA_y\;A_\infty\Big\rangle ,
\end{aligned}
\end{equation}
In the ${\cal O}{\cal O}$ term, one $\psi$ of each vertex contracts with $z$ inside the other $V$, and the other $\psi$ contracts with $A_x$ or $A_y$. The choice of which $\psi$ contracts in each vertex gives two factors of $2$. In the ${\cal P}{\cal P}$ term, $\rho$ and $\theta$ are contracted between the two vertices, while $\psi$ contracts with the boundary. The result is:
\begin{equation}
{\cal M}_2^{(3)} = 2\cdot2\cdot\frac{1}{2}\,\kappa^4\sum_{x\neq y}I(x,y)\,\Big\langle \partial_cV^{ab}\,\partial_aV^{cd}\;\partial_bA_x\;\partial_dA_y\;A_\infty\Big\rangle,
\end{equation}
where $I(x,y)$ is the integral resulting from the contractions:
\begin{equation}
\begin{aligned}
I(x,y)=\frac{1}{64\pi^4}\int_{\mathbb H\times\mathbb H}\Big[\,&B(u,w)\wedge E_x(u)\wedge B(w,u)\wedge E_y(w)\\
&-D(w,u)\wedge E_x(u)\wedge D(u,w)\wedge E_y(w)\Big],
\end{aligned}
\end{equation}
\begin{equation}
\begin{aligned}
E_x(u)&=\frac{du}{u-x}+\frac{d\bar u}{\bar u-x},\\
B(u,w)&=\frac{du}{u-w}+\frac{d\bar u}{\bar u-\bar w}+\frac{du}{u-\bar w}+\frac{d\bar u}{\bar u-w},\\
D(u,w)&=\frac{du}{u-w}-\frac{du}{u-\bar w}-\frac{d\bar u}{\bar u-\bar w}+\frac{d\bar u}{\bar u-w}.
\end{aligned}
\end{equation}
One can check that $I(0,0)=I(1,1)=0$ and $I(0,1)=I(1,0)=-\frac{1}{24}$. Therefore:
\begin{equation}
{\cal M}_2^{(3)} = -\frac{1}{6}\,\kappa^4\int_{\mathbf{PT}}\Omega^{3|4}\wedge\,\partial_cV^{ab}\,\partial_aV^{cd}\,\Tr\Big(\partial_b{\cal A}\wedge\partial_d{\cal A}\wedge{\cal A}\Big).
\end{equation}
In summary, the result of the second order expansion for the deformation with $\gamma_c$ is:
\begin{equation}
\begin{aligned}
{\cal M}_2 = &\, \frac{1}{2} \kappa^4\int_{\mathbf{PT}}\Omega^{3|4}\wedge\,V^{ab}V^{cd}\,\Tr\Big(\partial_a\partial_c{\cal A}\wedge\partial_b\partial_d{\cal A}\wedge{\cal A}\Big) \\
&+\frac{1}{3}\kappa^4\int_{\mathbf{PT}}\Omega^{3|4}\wedge\,V^{ab}\partial_bV^{cd}\,\Tr\Big(\partial_a\partial_c{\cal A}\wedge\partial_d{\cal A}\wedge{\cal A}- \,\partial_c{\cal A}\wedge\partial_a\partial_d{\cal A}\wedge{\cal A}\Big)\\
&- \frac{1}{6}\,\kappa^4\int_{\mathbf{PT}}\Omega^{3|4}\wedge\,\partial_cV^{ab}\,\partial_aV^{cd}\,\Tr\Big(\partial_b{\cal A}\wedge\partial_d{\cal A}\wedge{\cal A}\Big).
\end{aligned}
\end{equation}

\section{Deformation of the twistor action}\label{sec:TwistorAction}

In this section we show how the deformations induced by the closed string background computed in the previous section can be understood by introducing a non-commutative star product in twistor space analogous to \cite{Hofman:2002cw, Witten:1985cc, Connes:1994yd}. We will also discuss the conditions imposed on the deformation parameters by requiring gauge-invariance, and compute the dimensional reduction to $D=4$, relating them to a chiral sector of known deformations of $\N=4$ super Yang-Mills.

We first rewrite the closed string bivectors describe in the previous sector as differential operators on the coordinates $Z^A$ and $\eta^I$ of in $\mathbb{CP}^{3|4}$:
\begin{equation}\label{eq:BivectorGauge}
\begin{aligned}
&V^{AB}\frac{\partial}{\partial Z^A}\wedge\frac{\partial}{\partial Z^B},\ \ \ V^{AI}\frac{\partial}{\partial Z^A}\wedge\frac{\partial}{\partial \eta^I},\ \ \ V^{IJ}\frac{\partial}{\partial \eta^I}\wedge\frac{\partial}{\partial \eta^J},
\end{aligned}
\end{equation}
where the functions $V$ are now quadratic polynomials of the bosonic coordinates $Z$ and the fermionic coordinate $\eta$:
\begin{equation}
\begin{aligned}
&V^{IJ} =  V^{IJ}{}_{KL}\eta^K\eta^L,\\
&V^{IA} = V^{IA}{}_{JB}\eta^JZ^B,\\
&V^{AB} = V^{AB}{}_{CD}Z^CZ^D.
\end{aligned}
\end{equation}
These are the vectors that explicitly appear in the deformation of the Chern-Simons action, as computed in the last section in equations \eqref{eq:correlatorconf}, \eqref{eq:correlatormixed}, and \eqref{eq:correlatorRcharge}, when translated to global coordinates, using the relation \eqref{eq:LocalCoordinates}. {In these coordinates, the divergence free condition \eqref{eq:DivFree} implies the following constraints to $V$:
\begin{equation}
\partial_AV^{AB}=\partial_AV^{IA}=\partial_IV^{IA}=\partial_IV^{IJ}=0.
\end{equation}
}

The complete deformation involves all orders in $V$ and are implemented by deformation of the $B$-model, as explained in section \ref{ssec:HigherOrders}. We write the deformed hCS theory as:
\begin{equation}
S_{\tiny\mbox{def hCS}} = S_{\tiny\mbox{hCS}} + \Delta S_{\tiny\mbox{hCS}},
\end{equation}
where the term $\Delta S_{\tiny\mbox{hCS}}$ can be of the three forms considered in the last section. The first order in the deformation parameters are:
\begin{equation}
\begin{aligned}
&\Delta^{(1)}_c S_{\tiny\mbox{hCS}} =  \frac{1}{3}\int \Omega^{3|4}\Tr\Big(V^{AB}\partial_A{\cal A}\wedge\partial_B{\cal A}\wedge{\cal A}\Big)\\
&\Delta^{(1)}_m S_{\tiny\mbox{hCS}} = \frac{1}{3}\int \Omega^{3|4}\,\Tr\left({\cal A}\overleftarrow{\partial_I}\wedge V^{IA}\,\partial_A{\cal A}\wedge{\cal A}\right),\\
&\Delta^{(1)}_r S_{\tiny\mbox{hCS}} = \frac{1}{3}\int \Omega^{3|4}\,\Tr\left({\cal A}\overleftarrow{\partial_I}\wedge V^{IJ}\,\overrightarrow{\partial_J}{\cal A}\wedge{\cal A}\right),
\end{aligned}
\end{equation}
where ${\cal A}\overleftarrow{\partial_I}$ denotes the right derivative with respect to $\eta^I$ and $\overrightarrow{\partial_J}$ the left derivative. This was necessary in order to take the fermionic parity of the superfield ${\cal A}$ into account, such that no Grassmann parity of ${\cal A}$ needs to be specified.

Each of these theories have deformed gauge gauge transformations:
\begin{equation}
\begin{aligned}
&\delta_{c} {\cal A} = \bar\partial\epsilon + [A,\epsilon] + V^{AB}\{\partial_A {\cal A},\partial_B \epsilon\} + {\cal O}(V^2),\\
&\delta_m{\cal A} = \bar\partial\epsilon+[{\cal A},\epsilon]
+{\cal A}\overleftarrow{\partial_I}V^{IA}\partial_A\epsilon
-\epsilon\overleftarrow{\partial_I}V^{IA}\partial_A{\cal A} + {\cal O}(V^2),\\
&\delta_r{\cal A} = \bar\partial\epsilon+[{\cal A},\epsilon]
+{\cal A}\overleftarrow{\partial_I}\;V^{IJ}\,\overrightarrow{\partial_J}\epsilon
-\epsilon\overleftarrow{\partial_I}\;V^{IJ}\,\overrightarrow{\partial_J}{\cal A}+ {\cal O}(V^2),
\end{aligned}
\end{equation}
for the gauge parameter $\epsilon(Z,\eta)$. All of these expressions are truncated at first order on the deformation parameter. Gauge invariance at this order imposes the constraints on deformation bivector:
\begin{equation}
\partial_AV^{AB}=\partial_AV^{IA}=\partial_IV^{IA}=\partial_IV^{IJ}=0.
\end{equation}
These end up being trivially satisfied since they translate into the following traceless conditions
\begin{equation}
V^{AB}{}_{CB} = V^{IA}{}_{IB} = V^{IA}{}_{JA} = V^{IJ}{}_{IL} = 0.
\end{equation}
which are automatic on twistor space.

\medskip
The gauge symmetry of the deformation at second order reveals an important property of the deformations we are studying, which will also appear in the closed string side in section \ref{sec:holographic_duals}: the Yang-Baxter equation. The second order of deformation of the action is:
\begin{equation}
\begin{aligned}
&\Delta^{(2)}_c S_{\rm hCS} = \,\frac{1}{6}\int \Omega^{3|4}\,
V^{AB}V^{CD}\,\Tr\Big(\partial_A\partial_C{\cal A}\wedge\partial_B\partial_D{\cal A}\wedge{\cal A}\Big)\\
&\ \ \ \ \ +\frac{1}{9}\,\int \Omega^{3|4}\,
V^{AB}\partial_BV^{CD}\,\Tr\Big(\partial_A\partial_C{\cal A}\wedge\partial_D{\cal A}\wedge{\cal A} - \partial_C{\cal A}\wedge\partial_A\partial_D{\cal A}\wedge{\cal A}\Big)\\
&\ \ \ \ \ -\frac{1}{18}\,\int\Omega^{3|4}\,\partial_CV^{AB}\,\partial_AV^{CD}\,\Tr\Big(\partial_B{\cal A}\wedge\partial_D{\cal A}\wedge{\cal A}\Big).
\end{aligned}
\label{eq:Delta2c}
\end{equation}
At this order, the action is invariant under
\begin{equation}
\begin{aligned}
\delta_c{\cal A} = \bar\partial\epsilon+[{\cal A},\epsilon]
&+V^{AB}\big\{\partial_A{\cal A},\partial_B\epsilon\big\}
+\frac{1}{2}\,V^{AB}V^{CD}\big[\partial_A\partial_C{\cal A},\partial_B\partial_D\epsilon\big]\\
&+\frac{1}{3}\,V^{AB}\partial_BV^{CD}\Big(\big[\partial_A\partial_C{\cal A},\partial_D\epsilon\big]
-\big[\partial_C{\cal A},\partial_A\partial_D\epsilon\big]\Big)\\
&-\frac{1}{6}\,\partial_DV^{AB}\,\partial_BV^{CD}\,\big[\partial_A{\cal A},\partial_C\epsilon\big]+ {\cal O}(V^3).
\end{aligned}
\end{equation}
The gauge variation of the action at second order reduces to:
\begin{equation}
\begin{aligned}
\delta_c S\Big|_{{\cal O}(V^2)}=&-\frac{2}{3}\int\Omega^{3|4}\,
J^{ABC}\,\Tr\Big(\epsilon\;\partial_A{\cal A}\wedge\partial_B{\cal A}\wedge\partial_C{\cal A}\Big),
\end{aligned}
\end{equation}
where $J_c^{ABC} = V^{AD}\partial_DV^{BC}+V^{BD}\partial_DV^{CA}+V^{CD}\partial_DV^{AB}$.
We then see that, at second order, gauge invariance requires:
\begin{equation}
J^{ABC}=V^{AD}\partial_DV^{BC}+V^{BD}\partial_DV^{CA}+V^{CD}\partial_DV^{AB} = 0,
\end{equation}
which can be referred to as Jacobi identity \cite{Kontsevich:1997vb}, or Yang-Baxter equation when in the context of integrability. It can be written in terms of the constant matrices $V^{AB}{}_{CD}$ as:
\begin{equation}\label{eq:CYBEConformal}
\begin{aligned}
&\ V^{AC}{}_{BG}V^{GE}{}_{DF} - V^{AG}{}_{BD}V^{CE}{}_{GF}\\
+&\ V^{CE}{}_{DG}V^{GA}{}_{FB} - V^{CG}{}_{DF}V^{EA}{}_{GB}\\
+&\ V^{EA}{}_{FG}V^{GC}{}_{BD} - V^{EG}{}_{FB}V^{AC}{}_{GD} = 0.
\end{aligned}
\end{equation}

We will not repeat the analysis to the other deformations, but gauge invariance implies similar constraints for $V^{IJ}$ and $V^{IA}$. For the first case we have the constraint
\begin{equation}
J^{IJK}=V^{IL}\partial_LV^{JK}+V^{JL}\partial_LV^{KI}+V^{KL}\partial_LV^{IJ}=0,
\end{equation}
which in terms of the constant matrices $V^{IJ}{}_{KL}$ reads:
\begin{equation}\label{eq:CYBERcharge}
\begin{aligned}
&\ V^{IK}{}_{JP}V^{PM}{}_{LN} - V^{IP}{}_{JL}V^{KM}{}_{PN}\\
+&\ V^{KM}{}_{LP}V^{PI}{}_{NJ} - V^{KP}{}_{LN}V^{MI}{}_{PJ}\\
+&\ V^{MI}{}_{NP}V^{PK}{}_{JL} - V^{MP}{}_{NJ}V^{IK}{}_{PL} = 0.
\end{aligned}
\end{equation}

Finally, the for the deformation with $V^{IA}$, we have:
\begin{equation}
    \begin{split}
        J^{IAB}&=V^{JA}\partial_JV^{IB}-V^{JB}\partial_JV^{IA}=0,\\
        J^{IJA}&=V^{IB}\partial_BV^{JA}+V^{JB}\partial_BV^{IA}=0,
    \end{split}
\end{equation}
which in terms of $V^{IA}{}_{JB}$ implies that
\begin{equation}\label{eq:CYBEMixed}
\begin{aligned}
&V^{AI}{}_{CJ}V^{CK}{}_{BL} - V^{CI}{}_{BJ}V^{AK}{}_{CL} = 0,\\
&V^{AI}{}_{BK}V^{CK}{}_{DJ} - V^{AK}{}_{BJ}V^{CI}{}_{DK} = 0.\\
\end{aligned}
\end{equation}

The higher order deformations can be computed by the correlator \eqref{eq:AllOrdersDef}, which in principle should reproduce Kontsevich’s formula for deformation quantization, using non-commutative star products \cite{Kontsevich:1997vb}], which was extended to supermanifolds in \cite{CATTANEO2007521}. The Chern-Simons action gets deformed to:
\begin{equation}
S_{\tiny\mbox{hCS}} = \int \Omega^{3|4}\Tr\left(\frac{1}{2}{\cal A}\star\bar\partial{\cal A} + \frac{1}{3}{\cal A}\star{\cal A}\star{\cal A}\right),
\end{equation}
with gauge transformations
\begin{equation}
\delta_\epsilon A = \bar\partial\epsilon + [A\stackrel{\star}{,}\epsilon] =\bar\partial\epsilon + A\star\epsilon - \epsilon\star A,
\end{equation}
where the star product is defined at all orders in the deformation parameters, and at first order in $V$ reads:
\begin{equation}\label{eq:star}
\begin{aligned}
&F\star_c G = FG + V^{AB}\partial_AF~\partial_BG + {\cal O}(V^2),\\
&F\star_m G = FG + (F\overleftarrow{\partial_I})V^{IA}\partial_AG
-\partial_A{\cal F}\;V^{IA}(\overrightarrow{\partial_I}G)+ {\cal O}(V^2),\\
&F\star_r G = FG +(F\overleftarrow{\partial_I})V^{IJ}(\overrightarrow{\partial_J}G)+ {\cal O}(V^2),
\end{aligned}
\end{equation}
for two functions $F$ and $G$ that depends on $Z^A$ and $\eta^I$.

\medskip
\medskip

These bivectors can be written as a product of two charges of the superconformal algebra, described in section \ref{ssec:algebra}:
\begin{equation}\label{eq:BivectorsTwoChargesGauge}
\begin{aligned}
V^{AC}{}_{BD}G^B{}_A\wedge G^D{}_C,\ \ \ V^{AI}{}_{BJ}G^B{}_A\wedge G^J{}_I,\ \ \ V^{IK}{}_{JL}G^J{}_I\wedge G^L{}_K,
\end{aligned}
\end{equation}
corresponding to three different types of deformations. Respectively, \eqref{eq:BivectorsTwoChargesGauge} the product of two conformal charges, {one conformal charge and one R-charge}, and {two R-charges}. These bivector fields encodes some of the integrable deformations studied in the literature in the context of ${\cal N}=4$ sYM gauge theory and superstring in $AdS_5\times S^5$\footnote{In these contexts these deformations corresponds to large $N$ integrability, while the deformations of the self-dual sector we consider are integrable for any value of $N$ at the cost of working on the self-dual sector.}. The Leigh-Strassler $\beta$-deformation of \cite{Leigh} and its generalization to $\gamma_i$-deformation \cite{Fokken} of gauge theory is defined by a particular case of the bivector with two R-charges. The string duals to these deformations, when they exist, are known as Maldacena-Lunin-Frolov backgrounds \cite{Lunin,Frolov:2005dj} and corresponds deformations of the sphere in the $AdS_5\times S^5$ space, which can be implemented via TsT transformations \cite{Alday_2006, Frolov:2005dj}. The cases where the bivector have two conformal generators is related to non-commutative gauge theories \cite{Hashimoto:1999ut,Maldacena:1999mh,Matsumoto:2014gwa,Meier:2023kzt,Meier:2023lku}. It is conjectured to be dual to the superstring when the $AdS_5$ part of the  $AdS_5\times S^5$ background is deformed \cite{vanTongeren:2015uha,Hoare:2016hwh}. Finally, the bivector with the mixed charges -- $R$ and conformal charges -- are related to the Dipole deformations, studied in the gauge theory side in
\cite{Bergman:2001rw,Imeroni:2008cr,Matsumoto:2015uja,Matsumoto:2015uja, Guica:2017mtd, Dasgupta:2001zu, Bergman:2000cw}, and corresponds to deformation on both the sphere and $AdS$ part os the superstring background \cite{vanTongeren:2015soa}. In the rest of this section we will study how the self-dual subsector of these are realized by particular choices of the bivector deformation in twistor space above studied above.

\medskip
\subsection{Deformation with two $R$-charges}

The first example we will study is the deformation by two Cartan generators of the $SU(4)$ R-symmetry algebra. The bivector is specified by:
\begin{equation}\label{eq:Solutiongammai}
V^{12}{}_{12} = \gamma_3,\ \ \ V^{13}{}_{13} = -\gamma_2,\ \ \ V^{23}{}_{23} = \gamma_1,
\end{equation}
with the other components being zero, and $\gamma_1, \gamma_2, \gamma_3$ are three independent constants. The bivector then reads:
\begin{equation}
\begin{aligned}
V &= \frac{1}{4}\Big( 2\gamma_3  + \gamma_2 + \gamma_1 \Big) \eta^1\eta^2\frac{\partial}{\partial\eta^1}\wedge\frac{\partial}{\partial\eta^2} - \frac{1}{4}\Big( 2\gamma_2 + \gamma_3 + \gamma_1 \Big) \eta^1\eta^3\frac{\partial}{\partial\eta^1}\wedge\frac{\partial}{\partial\eta^3}\\
&+ \frac{1}{4}\Big( 2\gamma_1 + \gamma_3 + \gamma_2 \Big) \eta^2\eta^3\frac{\partial}{\partial\eta^2}\wedge\frac{\partial}{\partial\eta^3} + \frac{1}{4}\Big( \gamma_2-\gamma_3\Big)\eta^1\eta^4\frac{\partial}{\partial\eta^1}\wedge\frac{\partial}{\partial\eta^4}\\ &+ \frac{1}{4}\Big( \gamma_3 - \gamma_1 \Big)\eta^2\eta^4\frac{\partial}{\partial\eta^2}\wedge\frac{\partial}{\partial\eta^4}
+ \frac{1}{4}\Big(\gamma_1-\gamma_2\Big)\eta^3\eta^4\frac{\partial}{\partial\eta^3}\wedge\frac{\partial}{\partial\eta^4}.
\end{aligned}
\end{equation}
This deformation corresponds to the one presented in \cite{Fokken}. It breaks all supersymmetries, and preserves the conformal symmetries. This deformation can be implemented in the hCS action using the $\star$-product \eqref{eq:star}, which reproduces the result in \cite{Adamo}.

\paragraph{Supersymmetric case. } The case where all the deformation parameters are equal to $\gamma_i=\beta$, yields a special theory where with a ${\cal N}=1$ supersymmetry \cite{Leigh}. The deformation is given by
\begin{equation}
\begin{aligned}
V = &\ \beta~\eta^1\eta^2\frac{\partial}{\partial\eta^1}\wedge\frac{\partial}{\partial\eta^2} - \beta~\eta^1\eta^3 \frac{\partial}{\partial\eta^1}\wedge\frac{\partial}{\partial\eta^3} + \beta~\eta^2\eta^3 \frac{\partial}{\partial\eta^2}\wedge\frac{\partial}{\partial\eta^3}.
\end{aligned}
\end{equation}
The ${\cal N}=1$ superconformal symmetry is given by the generators of $\frak{su}(2,2|1)$ where the bosonic part is the conformal algebra generators together with a $U(1)$ R-charge:
\begin{align}
\begin{split}
&\textbf{Conformal: }\ \ G^A{}_B = Z^A\frac{\partial}{\partial Z^B} - \frac{1}{4}\delta^A{}_B Z^C\frac{\partial}{\partial Z^C}\\
&\textbf{R-charge: }\ \ R = \eta^4\frac{\partial}{\partial\eta^4} - \frac{1}{4}\eta^I \frac{\partial}{\partial\eta^I}\\
&\textbf{Super-symmetry: }\ \ Q_{\alpha} = \lambda_\alpha \frac{\partial}{\partial \eta^4},\ \ \ Q_{\dot\alpha} = \eta^4\frac{\partial}{\partial \mu^{\dot\alpha}}\\
&\textbf{Super-conformal: }\ \ S_{\alpha} = \eta^4\frac{\partial}{\partial \lambda_\alpha},\ \ \ S^{\dot\alpha} = \mu^{\dot\alpha}\frac{\partial}{\partial\eta^4}
\end{split}
\end{align}
There is an additional $U(1)\times U(1)$ global symmetry apart from the $U(1)_R$, preserving the ${\cal N}=1$ superconformal symmetry. It is generated by:
\begin{equation}
\begin{aligned}
&H_1 = \eta^1\frac{\partial}{\partial\eta^1} - \eta^2\frac{\partial}{\partial\eta^2},\ \ \ \ \ H_2 = \eta^2\frac{\partial}{\partial\eta^2} - \eta^3\frac{\partial}{\partial\eta^3}.
\end{aligned}
\end{equation}

\paragraph{Reduction to space-time.} The deformed 6d hCS action reads
\begin{equation}\label{eq:NC6DCS}
S_{\tiny \mbox{hCS}} = \int \Omega\wedge \Tr\left(\frac{1}{2}{\cal A}\wedge\bar\partial{\cal A} + \frac{1}{3}{\cal A}\wedge{\cal A}\wedge{\cal A} +  \frac{1}{3} \eta^K\eta^LV^{IJ}{}_{KL}\partial_I{\cal A}\wedge \partial_J{\cal A}\wedge {\cal A} \right),
\end{equation}
for $V^{IJ}{}_{KL}$ given by \eqref{eq:Solutiongammai}. We can reduce the action to 4d by going to the Woodhouse gauge and then integrating over the $\mathbb{CP}^1$ fibre, as it is done for the undeformed case (see section \ref{ssec:hCS}). In \cite{Adamo}, this deformation was studied at all orders in the deformation parameter $\gamma_i$, and the reduction to space-time gives a non-supersymmetric Self-Dual Yang-Mill action. At the first order we reproduce their result, with:
\begin{align}\label{eq:FirstOrderCorrection}
\Delta^{(1)}S_{\tiny{\mbox{hCS}}} = \frac{1}{3}\int \mathrm{d}^4x\ \Tr\Bigg[ & \frac{1}{4}(\gamma_1+\gamma_2+2\gamma_3)\,\bar\Psi_1^{\dot\alpha}\big\{\Phi^{12},\bar\Psi_{\dot\alpha 2}\big\}
- \frac{1}{4}(\gamma_1+2\gamma_2+\gamma_3)\,\bar\Psi_1^{\dot\alpha}\big\{\Phi^{13},\bar\Psi_{\dot\alpha 3}\big\} \nonumber\\
& + \frac{1}{4}(2\gamma_1+\gamma_2+\gamma_3)\,\bar\Psi_2^{\dot\alpha}\big\{\Phi^{23},\bar\Psi_{\dot\alpha 3}\big\}
+ \frac{1}{4}(\gamma_2-\gamma_3)\,\bar\Psi_1^{\dot\alpha}\big\{\Phi^{14},\bar\Psi_{\dot\alpha 4}\big\} \nonumber\\
& + \frac{1}{4}(\gamma_3-\gamma_1)\,\bar\Psi_2^{\dot\alpha}\big\{\Phi^{24},\bar\Psi_{\dot\alpha 4}\big\}
+ \frac{1}{4}(\gamma_1-\gamma_2)\,\bar\Psi_3^{\dot\alpha}\big\{\Phi^{34},\bar\Psi_{\dot\alpha 4}\big\}\Bigg].
\end{align}

\medskip
\subsection{Deformation with two conformal charges}

The second case we will study is an example of the deformation with two conformal charges, known as the Groenewold-Moyal Deformation \cite{Hashimoto:1999ut}. This deformation is generated by a product of two momenta, $p_i\wedge p_j$, which translates in twistor space to:
\begin{equation}\label{eq:BivectorKahler}
V = V^{\alpha\beta\dot\alpha\dot\beta}\lambda_\alpha\lambda_\beta \frac{\partial}{\partial\mu^{\dot\alpha}}\wedge\frac{\partial}{\partial\mu^{\dot\beta}},
\end{equation}
where $V^{\alpha\beta\dot\alpha\dot\beta}$ is an arbitrary matrix.

\paragraph{Residual ${\cal N}=4$ nonconformal symmetry. }

Since the bivector doesn't touch the fermionic directions but breaks the conformal symmetry, this theory enjoys an ${\cal N}=4$ nonconformal supersymmetry:
\begin{equation}
\begin{aligned}
&P_{\alpha\dot\alpha} = \lambda_\alpha\frac{\partial}{\partial\mu^{\dot\alpha}},\ \ \ Q_{i\alpha} = \sqrt{2}~\lambda_\alpha\frac{\partial}{\partial \eta^i},\ \ \ Q^i_{\dot\alpha} = \sqrt{2}~\eta^i\frac{\partial}{\partial\mu^{\dot\alpha}},
\end{aligned}
\end{equation}
such that $\{Q_{i\alpha},Q^j_{\dot\alpha}\} = 2 \delta^j_iP_{\alpha\dot\alpha}$.

\paragraph{Reduction to space-time. }

The deformed 6d hCS is given by:
\begin{equation}\label{eq:NC6DCS}
S_{\tiny \mbox{hCS}} = \int \Omega\wedge \Tr\left(\frac{1}{2}{\cal A}\wedge\bar\partial{\cal A} + \frac{1}{3}{\cal A}\wedge{\cal A}\wedge{\cal A} +  \frac{1}{3}\lambda_\alpha\lambda_\beta V^{\alpha\beta\dot\alpha\dot\beta}\partial_{\dot\alpha}{\cal A}\wedge \partial_{\dot\beta}{\cal A}\wedge {\cal A} \right)
\end{equation}

In order to reduce it to an action in 4 dimensions, we must partially gauge-fix the field ${\cal A}$ to remove the extra symmetry beyond the spacetime gauge group. We first expand ${\cal A}$ in the basis (\ref{basis}) as
\begin{equation}
{\cal A} = \bar e^0{\cal A}_0 + \bar e^{\dot\alpha}{\cal A}_{\dot\alpha},
\end{equation}
and impose the Woodhouse gauge condition \cite{Boels2007, Woodhouse}:
\begin{equation}\label{eq:WoodhouseGauge}
\bar\partial^*|_X{\cal A}_0 = 0.
\end{equation}

Here, $\bar\partial^*|_X$ is the adjoint with respect to the Fubini-Study metric of the $\bar\partial$ operator restricted along a twistor line $X\cong\mathbb{CP}^1$. Since the fields are $(0,1)$-forms on $X$, they are automatically $\bar\partial$-closed. The gauge condition (\ref{eq:WoodhouseGauge}) then implies that the component fields are harmonic along the fibres. This fixes the form of the components $a_0, \tilde\chi_{i,0}, \phi_{ij,0}, \chi^i_0$ and $b_0$, so that we can write
\begin{align}\label{eq:gaugefixedN=4}
\begin{split}
a = a_{\dot\alpha}(x,\lambda,\hat\lambda)\bar e^{\dot\alpha},&\ \ \ \ \tilde\chi_I = \tilde\chi_{I\dot\alpha}(x,\lambda,\hat\lambda)\bar e^{\dot\alpha},\\
\phi_{IJ} = \Phi_{IJ}(x)\bar e^0+\phi_{IJ\dot\alpha}(x,\lambda,\hat\lambda)\bar e^{\dot\alpha},&\ \ \ \ \chi^I = 2\frac{\Psi^{I\alpha}(x)\hat\lambda_\alpha}{\langle\lambda\hat\lambda\rangle}\bar e^0 + \chi^I_{\dot\alpha}(x,\lambda,\hat\lambda)\bar e^{\dot\alpha},\\
b = 3\frac{B_{\alpha\beta}(x)\hat\lambda^\alpha\hat\lambda^\beta}{\langle\lambda\hat\lambda\rangle^2}\bar e^0 & +b_{\dot\alpha}(x,\lambda,\hat\lambda)\bar e^{\dot\alpha}.
\end{split}
\end{align}
Plugging the gauge fixed fields into the action (\ref{eq:NC6DCS}), we obtain:
\begin{align}
\begin{split}
S'_{\tiny \mbox{hCS}} = \int \frac{\Omega\wedge\bar\Omega}{\langle\lambda\hat\lambda\rangle^4}\ \Tr\Bigg[ &3\frac{B_{\alpha\beta}\hat\lambda^\alpha\hat\lambda^\beta}{\langle\lambda\hat\lambda\rangle^2}\left(\bar\partial_{\dot\gamma}a^{\dot\gamma} + \frac{1}{2}[a_{\dot\gamma},a^{\dot\gamma}]\right) + 2\frac{\Psi^{I\alpha}\hat\lambda_\alpha}{\langle\lambda\hat\lambda\rangle}\left( \bar\partial_{\dot\gamma}\tilde\chi^{\dot\gamma}_I + [a_{\dot\gamma},\tilde\chi^{\dot\gamma}_I] \right) \\
&+\frac{1}{4}\epsilon^{IJKL}\Phi_{IJ}\left(\bar\partial_{\dot\gamma}\phi_{KL}^{\dot\gamma} + [a_{\dot\gamma},\phi_{KL}^{\dot\gamma}] \right) + \frac{1}{2}\epsilon^{IJKL}\Phi_{IJ}\tilde\chi_K^{\dot\gamma}\tilde\chi_{\dot\gamma L}\\
&\hspace{-3cm} + \lambda_\rho\lambda_\theta V^{\rho\theta\dot\rho\dot\theta}\Bigg(\frac{B_{\alpha\beta}\hat\lambda^\alpha\hat\lambda^\beta}{\langle\lambda\hat\lambda\rangle^2}\partial_{\dot\rho}a_{\dot\gamma}\partial_{\dot\theta}a_{\dot\delta} + \frac{\Psi^{i\alpha}\hat\lambda_\alpha}{\langle\lambda\hat\lambda\rangle} \partial_{\dot\rho}a_{\dot\gamma}\partial_{\dot\theta}\tilde\chi_{\dot\delta I} \\
&+\epsilon^{IJKL}\Phi_{IJ}\left(\partial_{\dot\rho}a_{\dot\gamma}\partial_{\dot\theta}\phi_{KL \dot\delta} + \partial_{\dot\rho}\tilde\chi_{K \dot\gamma}\partial_{\dot\theta}\tilde\chi_{L \dot\delta}\right)\Bigg)\epsilon^{\dot\gamma\dot\delta}\\
& + \Big(b^{\dot\alpha}\bar\partial_0a_{\dot\alpha} +\chi^{I\dot\alpha}\bar\partial_0\tilde\chi_{I\dot\alpha} + \frac{1}{2}\epsilon^{IJKL}\phi^{\dot\alpha}_{IJ}\bar\partial_0\phi_{KL\dot\alpha} \Big)\Bigg].
\end{split}
\end{align}

The fields $b_{\dot\alpha}$ and $\chi^{I\dot\alpha}$ appear only linearly, and therefore, they play the role of Lagrange multipliers. Integrating them out enforces $\bar\partial_0a_{\dot\alpha} = \bar\partial_0\tilde\chi_{i\dot\alpha} =0$ and therefore, $a_{\dot\alpha}$ and $\tilde\chi_{I\dot\alpha}$ must be holomorphic in $\lambda$. Since they have homogeneous weights $+1$ and $0$ respectively, we find
\begin{equation}
a_{\dot\alpha}(x,\lambda,\hat\lambda) = \lambda^\alpha A_{\alpha\dot\alpha}(x),\ \ \ \ \tilde\chi_{I\dot\alpha}(x,\lambda,\hat\lambda) = \bar\Psi_{I\dot\alpha}(x)
\end{equation}
Similarly, because $\phi^{\dot\alpha}_{IJ}$ appears only quadratically it may be eliminated using its equation of motion:
\begin{equation}
\bar\partial_0 \phi_{IJ\dot\alpha} = \lambda^\alpha\left( \frac{\partial\Phi_{IJ}}{\partial x^{\alpha\dot\alpha}} + [A_{\alpha\dot\alpha},\Phi_{IJ}] + \lambda_\rho\lambda_\theta V^{\rho\theta\dot\rho\dot\theta}\partial_{\dot\rho}A_{\alpha\dot\alpha}\partial_{\dot\theta}\Phi_{IJ} \right),
\end{equation}
which is solved by
\begin{equation}
\phi_{IJ\dot\alpha} = \frac{\hat\lambda^\alpha}{\langle\lambda\hat\lambda\rangle}\nabla_{\alpha\dot\alpha}\Phi_{IJ}(x),\qquad \nabla_{\alpha\dot\alpha} = D_{\alpha\dot\alpha} + V^{\rho\theta\dot\rho\dot\theta}\partial_{\dot\rho}A_{\alpha\dot\alpha}\partial_{\dot\theta}
\end{equation}
where $D_{\alpha\dot\alpha}=\partial_{\alpha\dot\alpha}+A_{\alpha\dot\alpha}$ is the spacetime covariant derivative w.r.t. the gauge field $A_{\alpha\dot\alpha}$. We see that the deformed covariant derivative $\nabla_{\alpha\dot\alpha}$ due to the presence of the bivector vector $V$ appears naturally. Inserting the solutions for the fields $a_{\dot\alpha},\tilde\chi_{I\dot\alpha}$ and $\phi_{IJ\dot\alpha}$ allows us to integrate over the $\mathbb{CP}^1$ fibre. The undeformed part ($V=0$) gives the usual self-dual sector of the $\mathcal{N}=4$ sYM \eqref{eq:ASD-SYMAction}. The deformation of the BF part is given as:
\begin{equation}
\begin{aligned}
&\int d^4x\int \frac{\omega\wedge\bar\omega}{\langle\lambda\hat\lambda\rangle^2} \lambda_\rho\lambda_\theta V^{\rho\theta\dot\rho\dot\theta}\frac{B_{\alpha\beta}\hat\lambda^\alpha\hat\lambda^\beta}{\langle\lambda\hat\lambda\rangle^2}\left(\frac{\hat\lambda^\sigma\lambda^\gamma}{\langle\lambda\hat\lambda\rangle}\partial_{\sigma\dot\rho}A_{\gamma\dot\gamma}\right)\left(\frac{\hat\lambda^\zeta\lambda^\delta}{\langle\lambda\hat\lambda\rangle}\partial_{\zeta\dot\theta}A_{\delta\dot\delta}\right)\epsilon^{\dot\gamma\dot\delta}\\
=&\int d^4x \int  \frac{\omega\wedge\bar\omega}{\langle\lambda\hat\lambda\rangle^2} \frac{\lambda^\rho\lambda^\theta\lambda^\gamma\lambda^\delta\hat\lambda^\alpha\hat\lambda^\beta\hat\lambda^\sigma\hat\lambda^\zeta}{\langle\lambda\hat\lambda\rangle^4}B_{\alpha\beta}V_{\rho\theta}{}^{\dot\rho\dot\theta}\big(\partial_{\sigma\dot\rho}A_{\gamma\dot\gamma}\big)\big(\partial_{\zeta\dot\theta}A_{\delta\dot\delta}\big)\epsilon^{\dot\gamma\dot\delta}
\end{aligned}
\end{equation}
The result after integration is simply a contraction of the indices after symmetrization:
\begin{equation}
\begin{aligned}
\int d^4x~  B^{\alpha\beta}V^{\rho\theta\dot\rho\dot\theta}\big(\partial_{\rho\dot\rho}A_{\alpha\dot\alpha}\big)\big(\partial_{\theta\dot\theta}A_{\beta\dot\beta}\big)\epsilon^{\dot\alpha\dot\beta}.
\end{aligned}
\end{equation}
We recognize this, at first order, as a theory given in terms of a star-product:
\begin{equation}
S=\int d^4x~ \Tr\left( B^{\alpha\beta}\star F_{\alpha\beta} \right),
\end{equation}
where $F_{\alpha\beta}$ is the deformed ASD field strength, with the bivector $V^{\alpha\beta\dot\alpha\dot\beta}\partial_{\alpha\dot\alpha}\wedge\partial_{\beta\dot\beta}$:
\begin{equation}
F_{\alpha\beta} = \left(\partial_{\alpha\dot\alpha}A_{\beta\dot\beta} + [A_{\alpha\dot\beta},A_{\beta\dot\beta}] +  V^{\gamma\delta\dot\gamma\dot\delta}\partial_{\gamma\dot\gamma}A_{\alpha\dot\alpha}\partial_{\delta\dot\delta}
A_{\beta\dot\beta}\right)\epsilon^{\dot\alpha\dot\beta} + {\cal O}(V^2).
\end{equation}
This 4 dimensional theory agrees at first order with the non-commutative gauge theory studied in \cite{Szabo:2001kg} for full Yang-Mills \footnote{There, the deformed YM theory is given by:
\begin{equation}
S = \int d^4x~ \Tr(F_{\mu\nu}\star F^{\mu\nu}),
\end{equation}
where
\begin{equation}
F_{\mu\nu} = \partial_{\mu}A_\nu - \partial_{\nu}A_\mu - [A_\mu,A_\nu] + \theta^{\rho\sigma}\partial_\rho A_\mu\partial_\sigma A_\nu + {\cal O}(\theta^2).
\end{equation}
}.

We can similarly compute the deformation of the other parts of the action to obtain a non-commutative version of the ASD action:
\begin{align}\label{eq:ASD-SYMAction}
S_{\tiny \mbox{hCS}}[{\cal A}] = \int \mathrm{d}^4x\ \Tr\Bigg[ B_{\alpha\beta}\star F^{\alpha\beta} + \Psi^{I\alpha}\star D_{\alpha\dot\alpha}\bar\Psi_I^{\dot\alpha} - \frac{1}{4}D_{\alpha\dot\alpha}\Phi_{IJ}\star D^{\alpha\dot\alpha}\Phi^{IJ} + \bar\Psi_I^{\dot\alpha}\star\Phi^{IJ}\star\bar\Psi_{\dot\alpha J}\Bigg],
\end{align}
where the covariant derivative is defined as:
\begin{equation}
D_{\alpha\dot\alpha}X = \partial_{\alpha\dot\alpha}X + [A_{\alpha\dot\alpha},X] + V^{\gamma\delta\dot\gamma\dot\delta}\partial_{\gamma\dot\gamma}A_{\alpha\dot\alpha}\partial_{\delta\dot\delta}X + {\cal O}(V^2).
\end{equation}
and the product of two fields is:
\begin{equation}
X_1\star X_2 = X_1X_2 + V^{\gamma\delta\dot\gamma\dot\delta}\partial_{\gamma\dot\gamma}X_1\partial_{\delta\dot\delta}X_2 + {\cal O}(V^2).
\end{equation}
The action \eqref{eq:ASD-SYMAction} is the self-dual sector of the non-commutative ${\cal N}=4$ sYM theory studied in \cite{Connes:1994yd, Zanon:2000gy, Santambrogio:2000rs, Meier:2023lku}

\medskip
\subsection{Dipole deformation}

The theory studied in \cite{Bergman:2001rw,Imeroni:2008cr,Matsumoto:2015uja,vanTongeren:2015soa} is known as dipole deformation. For this deformation, we specify the tensor $V$ to be generated by a product of a spacial component of the momenta, and a linear combination of the 3 Cartan generators of $SU(4)$. In this case, the bivector is given by:
\begin{equation}\label{eq:DipoleGauge}
\begin{aligned}
V &= \alpha^1V^{\alpha\dot\alpha} \lambda_\alpha\eta^1\frac{\partial}{\partial\eta^1}\wedge\frac{\partial}{\partial\mu^{\dot\alpha}} +  \alpha^2V^{\alpha\dot\alpha} \lambda_\alpha\eta^2\frac{\partial}{\partial\eta^2}\wedge\frac{\partial}{\partial\mu^{\dot\alpha}}\\ &+  \alpha^3V^{\alpha\dot\alpha} \lambda_\alpha\eta^3\frac{\partial}{\partial\eta^3}\wedge\frac{\partial}{\partial\mu^{\dot\alpha}}
-(\alpha^1+\alpha^2+\alpha^3)V^{\alpha\dot\alpha} \lambda_\alpha\eta^4 \frac{\partial}{\partial\eta^4}\wedge\frac{\partial}{\partial\mu^{\dot\alpha}},
\end{aligned}
\end{equation}
where $V^{\alpha\dot\alpha}$ and $\alpha^i$ are constants. For generic non-zero parameters $\alpha^i$, the resulting theory has no remaining supersymmetries. For particular values some supersymmetries are preserved.

\paragraph{${\cal N}=1$ nonconformal symmetry. }

When the rank of the $R$-charge part of \eqref{eq:DipoleGauge} is three, the theory has ${\cal N}=1$ nonconformal supersymmetry. This is the case when one of the parameters is zero, say $\alpha_3=0$. The remaining ${\cal N}=1$ supersymmetry is generated by:
\begin{equation}
\begin{aligned}
&P_{\alpha\dot\alpha} = \lambda_\alpha\frac{\partial}{\partial\mu^{\dot\alpha}},\ \ \ Q_\alpha = \lambda_\alpha\frac{\partial}{\partial\eta^3},\ \ \ Q_{\dot\alpha} = \eta^3\frac{\partial}{\partial\mu^{\dot\alpha}},
\end{aligned}
\end{equation}
such that $\{Q_\alpha,Q_{\dot\alpha}\} = 2P_{\alpha\dot\alpha}$.

\paragraph{${\cal N}=2$ nonconformal symmetry. }

On the other hand, when the rank of the $R$-charge part of \eqref{eq:DipoleGauge} is two, the symmetry of the theory is given by an ${\cal N}=2$ nonconformal supersymmetry. In this case, only one of the parameters is non-zero, say $\alpha_2=\alpha_3=0$. The generators of the symmetry algebra are:
\begin{equation}
\begin{aligned}
&P_{\alpha\dot\alpha} = \lambda_\alpha\frac{\partial}{\partial\mu^{\dot\alpha}},\\
&Q_{1\alpha} = \lambda_\alpha\frac{\partial}{\partial\eta^2} - \lambda_\alpha\frac{\partial}{\partial\eta^3},\ \ \ Q^1_{\dot\alpha} = \eta^2\frac{\partial}{\partial\mu^{\dot\alpha}}-\eta^3\frac{\partial}{\partial\mu^{\dot\alpha}},\\
&Q_{2\alpha} = \lambda_\alpha\frac{\partial}{\partial\eta^2} + \lambda_\alpha\frac{\partial}{\partial\eta^3},\ \ \ Q^1_{\dot\alpha} = \eta^2\frac{\partial}{\partial\mu^{\dot\alpha}}+\eta^3\frac{\partial}{\partial\mu^{\dot\alpha}},
\end{aligned}
\end{equation}
such that $\{Q_{i\alpha},Q^j_{\dot\alpha}\} = 2 \delta^j_iP_{\alpha\dot\alpha}$.

\paragraph{Reduction to space-time. }

The deformed 6d hCS is given by:
\begin{equation}\label{eq:DipoleAction}
S_{\tiny \mbox{hCS}} = \int \Omega\wedge \Tr\left(\frac{1}{2}{\cal A}\wedge\bar\partial{\cal A} + \frac{1}{3}{\cal A}\wedge{\cal A}\wedge{\cal A} +  \frac{1}{3}\lambda_\alpha V^{\alpha\dot\alpha}\sum_{I=1}^4\alpha^I\partial_{\dot\alpha}{\cal A}\wedge \eta^I\partial_{I}{\cal A}\wedge {\cal A} \right),
\end{equation}
{with $\alpha^1, \alpha^2, \alpha^3$ three independent parameters, and $\alpha^4 = -\alpha^1-\alpha^2-\alpha^3$}. Using the Woodhouse gauge \eqref{eq:WoodhouseGauge}:
\begin{align}
\begin{split}
S'_{\tiny \mbox{hCS}} = \int \frac{\Omega\wedge\bar\Omega}{\langle\lambda\hat\lambda\rangle^4}\ \Tr\Bigg[ &3\frac{B_{\alpha\beta}\hat\lambda^\alpha\hat\lambda^\beta}{\langle\lambda\hat\lambda\rangle^2}\left(\bar\partial_{\dot\gamma}a^{\dot\gamma} + \frac{1}{2}[a_{\dot\gamma},a^{\dot\gamma}]\right) + 2\frac{\Psi^{I\alpha}\hat\lambda_\alpha}{\langle\lambda\hat\lambda\rangle}\left( \bar\partial_{\dot\gamma}\tilde\chi^{\dot\gamma}_I + [a_{\dot\gamma},\tilde\chi^{\dot\gamma}_I] \right) \\
&+\frac{1}{4}\epsilon^{IJKL}\Phi_{IJ}\left(\bar\partial_{\dot\gamma}\phi_{KL}^{\dot\gamma} + [a_{\dot\gamma},\phi_{KL}^{\dot\gamma}] \right) + \frac{1}{2}\epsilon^{IJKL}\Phi_{IJ}\tilde\chi_K^{\dot\gamma}\tilde\chi_{\dot\gamma L}\\
&\hspace{-3cm} +\lambda_\alpha V^{\alpha\dot\alpha}\sum_{I=1}^4\alpha^I\left( R^I_{\Psi}\frac{\Psi^{I\beta}\hat\lambda_\beta}{\langle\lambda\hat\lambda\rangle} \partial_{\dot\alpha}a_{\dot\gamma}\tilde\chi_{\dot\delta I} + R^I_{\Phi}\epsilon^{IJKL}\Phi_{IJ}\left(\partial_{\dot\alpha}a_{\dot\gamma}\phi_{KL \dot\delta} + \partial_{\dot\alpha}\tilde\chi_{K \dot\gamma}\tilde\chi_{L \dot\delta}\right)\right)\epsilon^{\dot\gamma\dot\delta}\\
& + \Big(b^{\dot\alpha}\bar\partial_0a_{\dot\alpha} +\chi^{I\dot\alpha}\bar\partial_0\tilde\chi_{I\dot\alpha} + \frac{1}{2}\epsilon^{IJKL}\phi^{\dot\alpha}_{IJ}\bar\partial_0\phi_{KL\dot\alpha} \Big)\Bigg].
\end{split}
\end{align}

We then follow the standard procedure to reduce the theory to the 4 dimensional space-time. We first integrate out the Lagrange multipliers $b_{\dot\alpha}$ and $\chi^{i\dot\alpha}$, and then  integrate out the $\mathbb{CP}^1$ fibre. The resulting theory gives the Chiral version (the Self-Dual part) of the Dipole deformation of the ${\cal N}=4$ sYM theory studied in \cite{Guica:2017mtd, Bergman:2000cw, Dasgupta:2001zu}:
\begin{align}\label{eq:DipoleAction}
S_{\tiny \mbox{hCS}}[{\cal A}] = \int \mathrm{d}^4x\ \Tr\Bigg[ B_{\alpha\beta} F^{\alpha\beta} + \Psi^{I\alpha}\star D_{\alpha\dot\alpha}\bar\Psi_I^{\dot\alpha} - \frac{1}{4}D_{\alpha\dot\alpha}\Phi_{IJ}\star D^{\alpha\dot\alpha}\Phi^{IJ} + \bar\Psi_I^{\dot\alpha}\star\Phi^{IJ}\star\bar\Psi_{\dot\alpha J}\Bigg].
\end{align}
where the covariant derivative is defined as:
\begin{equation}
D_{\alpha\dot\alpha}X = \partial_{\alpha\dot\alpha}X + [A_{\alpha\dot\alpha},X] + \alpha^iR^i_XV^{\beta\dot\beta}\partial_{\beta\dot\beta}A_{\alpha\dot\alpha}X + {\cal O}(V).
\end{equation}
and the product of two fields is:
\begin{equation}
X_1\star X_2 = X_1X_2 + \alpha^iR^i_{X_2}V^{\alpha\dot\alpha}\partial_{\alpha\dot\alpha}X_1X_2 - \alpha^iR^i_{X_1}V^{\alpha\dot\alpha}X_1\partial_{\alpha\dot\alpha}X_2 + {\cal O}(V).
\end{equation}
$R^i_X$ is the R-charge with respect to the 3 Cartan generators of $SU(4)$ of the field $X$. We summarize the charges of the fields $\Phi, \Psi, \bar\Psi$ in table 1.
\begin{table}[h]
\begin{center}
\setlength{\tabcolsep}{12pt}
\renewcommand{\arraystretch}{1.0}
\begin{tabular}{cc}
\toprule
Field & $\big(R^1,\,R^2,\,R^3\big)$ \\
\midrule
$\phi^{12}$ & $\big(+\tfrac12,\,+\tfrac12,\,-\tfrac12\big)$ \\
$\phi^{13}$ & $\big(+\tfrac12,\,-\tfrac12,\,+\tfrac12\big)$ \\
$\phi^{14}$ & $\big(+\tfrac12,\,-\tfrac12,\,-\tfrac12\big)$ \\
$\phi^{23}$ & $\big(-\tfrac12,\,+\tfrac12,\,+\tfrac12\big)$ \\
$\phi^{24}$ & $\big(-\tfrac12,\,+\tfrac12,\,-\tfrac12\big)$ \\
$\phi^{34}$ & $\big(-\tfrac12,\,-\tfrac12,\,+\tfrac12\big)$ \\
\midrule
$\Psi^1$ & $\big(+\tfrac34,\,-\tfrac14,\,-\tfrac14\big)$ \\
$\Psi^2$ & $\big(-\tfrac14,\,+\tfrac34,\,-\tfrac14\big)$ \\
$\Psi^3$ & $\big(-\tfrac14,\,-\tfrac14,\,+\tfrac34\big)$ \\
$\Psi^4$ & $\big(-\tfrac14,\,-\tfrac14,\,-\tfrac14\big)$ \\
\bottomrule
\end{tabular}
\caption{Charges under the three Cartan generators of $SU(4)_R$. The conjugate fermions $\bar\Psi_i$ carry the opposite charges. The charges vanishes for both the gauge field $A_{\alpha\dot\alpha}$ and the auxiliary field $B_{\alpha\beta}$.}
\end{center}
\end{table}

\newpage
\section{Holographic duals}\label{sec:holographic_duals}

In this section, we will describe the closed-string dual backgrounds of the deformations studied in the previous sections. These will de deformations of the Chiral Holography proposed in \cite{ChiralHolography}. The initial idea is to turn-on a field that comes from the closed string vertex operators of the B-model studied in the previous sections. The Yang-Baxter equation, which was a consequence of gauge invariance on the open string side, will follow naturally as an on-shell condition of the new deformed background. Moreover, the consistency of this background will also require the introduction of additional fields, which don't end up deforming the brane theory.

As in the open-string sector, we deform the BCOV theory by turning-on bivectors which are product of two generators of the superconformal algebra. Specifically, we will study three cases:
\begin{equation}\label{eq:bivector}
\begin{aligned}
&\hat\gamma_r = V^{IK}{}_{JL}\ G^{J}{}_{I}~ G^{L}{}_{K},\\
&\hat\gamma_c = V^{AC}{}_{BD}\ G^{B}{}_{A}~ G^{D}{}_{C},\\
&\hat\gamma_m = V^{AI}{}_{BJ}\ G^{B}{}_{A}~ G^{J}{}_{I}.
\end{aligned}
\end{equation}
where $G^I{}_J$ and $G^A{}_B$ are generators of the $R$-charge and conformal algebra written in \eqref{eq:GenCorrected}. Again, $\hat\gamma_r$, $\hat\gamma_c$ and $\hat\gamma_m$ are defined respectively as a product of two $R$-charges, two conformal charges, and one $R$-charge with one conformal charge. We will denote by $\hat\gamma_\bullet$ a bivector that can be any of \eqref{eq:bivector}, that is, $\bullet = c$, $r$, or $m$.

The introduction of $\hat\gamma_\bullet$ must be consistent with the backreacted background $\xi_N$. That is, it must obey the deformed BCOV equations of motion. To make this condition explicit, we split 
\begin{equation}
\hat\gamma_\bullet = \gamma_\bullet + \tilde\gamma_\bullet,
\end{equation}
where $\gamma_\bullet \in \PV^{2,0}(X)$ is the part of the deformation pointing along the brane, which does not depend on $N$, and $\tilde\gamma_\bullet\in\PV^{4,2}$ is the correction induced by the backreaction $\xi_N$. The first consistency condition on the new deformed background is:
\begin{equation}\label{eq:CYBE}
[\gamma_{\bullet},\gamma_{\bullet}]=0,
\end{equation}
which is equivalent to requiring that the constant matrices $V^{AB}{}_{CD}, V^{AI}{}_{BJ}, V^{IJ}{}_{KL}$ satisfy the Classical Yang-Baxter equation \eqref{eq:CYBEConformal}, \eqref{eq:CYBEMixed} and \eqref{eq:CYBERcharge} -- see also equation \eqref{eq:ap:CYBE}. This constraint appears on the open-string side by requiring gauge invariance of the theory, while here it appears as an equation of motion. In the worldsheet description, the same condition arises from the nilpotency of the deformed BRST operator~\cite{Viana:2024jxy}. To solve all the others e.o.m. requires the introduction of fields $\tilde\gamma_{\bullet}\in\PV^{4,2}$, $\tilde\beta_{\bullet}\in\PV^{5,1}$ and $\tilde\alpha_{\bullet}\in\PV^{6,0}$ satisfying:
\begin{equation}\label{eq:AddFields}
\begin{aligned}
&\bar\partial\tilde\gamma_{\bullet} + [\gamma_{\bullet},\xi_N]=0,\\
&\bar\partial\tilde\beta_{\bullet} + [\gamma_{\bullet},\tilde\gamma_{\bullet}]=0,\\
&\bar\partial\tilde\alpha_{\bullet} + [\gamma_{\bullet},\tilde\beta_{\bullet}]=0.
\end{aligned}
\end{equation}

We will see that, given a solution for the Classical Yang-Baxter Equation \eqref{eq:CYBE} for the deformations \eqref{eq:bivector}, it is always possible to find fields that solve the equations of motion above, giving a consistent closed string background. The deformed theory is then defined in terms of the deformed kinetic operator:
\begin{equation}
\bar\partial_\bullet = \bar\partial + \left[\gamma_\bullet,-\right] + [\tilde\gamma_\bullet,-] + [\tilde\beta_\bullet,-] + [\tilde\alpha_\bullet,-].
\end{equation}

\medskip
\subsection{Symmetry analysis}

Generic deformations break parts of the global {$\frak{psl}(4|4,\mathbb{C})$} symmetry and an important feature of each deformation is the residual symmetry it preserves. These will be given by deformations of the currents by background fields, just like what happens for the generators of {$\frak{psl}(4|4,\mathbb{C})$} in the presence of the background $\xi_N$. As we will see bellow, the tilded fields \eqref{eq:AddFields} will be fundamental in finding the correct residual symmetries.

{Concretely, let ${\cal T}$ be a generator of the symmetry algebra $\frak{psl}(4|4,\mathbb{C})$. We say that ${\cal T}$ is preserved by the deformation $\gamma$ if it admits a completion $\tilde{\cal T}$, which is conserved with respect to the deformed differential:
\begin{equation}
\bar\partial_\bullet \tilde{\cal T}= 0.
\end{equation}
We solve this equation perturbatively in $N$ and $V$, where $V$ is the number of tensors $V$ present on each field, by writing:
\begin{equation}\label{eq:CorrectedCurrentExpansion}
\tilde{\cal T} = {\cal T} + \Omega_{\cal T} + \tilde{\Omega}_{\cal T} +\tilde{\tilde{\Omega}}_{\cal T},
\end{equation}
where $\Omega_{\cal T}$, $\tilde{\Omega}_{\cal T}$ and $\tilde{\tilde{\Omega}}_{\cal T}$ are of order $N$, $NV$ and $NV^2$ respectively. Expanding of the conservation equation order by order in $N$ and $V$ gives:
\begin{equation}\label{eq:ChargesCorrections}
\begin{aligned}
{\cal O}(N^0V^0):\ & \bar\partial {\cal T} = 0,\\
{\cal O}(N^1V^0):\ & \bar\partial \Omega_{\cal T} + [\xi_N,{\cal T}]=0,\\
{\cal O}(N^0V^1):\ & \hspace{1.4cm} [\gamma_\bullet,{\cal T}]=0,\\
{\cal O}(N^1V^1):\ & \bar\partial \tilde\Omega_{\cal T} + [\gamma_\bullet,\Omega_{\cal T}] + [\tilde\gamma_\bullet,{\cal T}]=0,\\
{\cal O}(N^1V^2):\ & \bar\partial \tilde{\tilde{\Omega}}_{\cal T} + [\gamma_\bullet,\tilde{\Omega}_{\cal T}] + [\tilde\beta_\bullet,{\cal T}]=0,\\
{\cal O}(N^1V^3):\ & \hspace{1.4cm}[\gamma_\bullet,\tilde{\tilde{\Omega}}_{\cal T}]+[\tilde\alpha_\bullet,{\cal T}]=0.\\
\end{aligned}
\end{equation}
The elements in \eqref{eq:CorrectedCurrentExpansion} have fixed degree, which is determined by the equations above. Since ${\cal T}\in\PV^{1,0}$, and $\xi\in\PV^{3,3}$, the $N$-order correction $\Omega_{\cal T}$ is an element of $\PV^{3,2}$. With $\gamma\in\PV^{2,0}$, and $\tilde\gamma\in\PV^{4,2}$, it follows that $\tilde{\Omega}_{\cal T}\in\PV^{4,1}$. Likewise, $\tilde\beta\in\PV^{5,1}$ gives $\tilde{\tilde{\Omega}}_{\cal T}\in\PV^{5,0}$.} Notice that we used the crucial fact that the currents does not suffers corrections from the deformations at the boundary (when $N=0$).

The first equation is just the standard statement that the undeformed charges are holomorphic. The second equation is the one used to find the correction of the currents due to the backreaction $\xi_N$ in \cite{ChiralHolography}. Solving the third equation is equivalent to finding the generators of the global $\mathfrak{psl}(4|4,\mathbb{C})$ symmetry algebra that survive the deformation. In covariant form it reads
\begin{equation}\label{eq:PreservedCondition}
V^{\bf AC}{}_{\bf BD}\, G^{\bf B}{}_{\bf A}\,
\big[\, G^{\bf D}{}_{\bf C},\, {\cal T} \,\big] = 0,
\end{equation}
for generic indices ${\bf A} = (A, I)$.

Given the set of generators that satisfies the equation above, the next two equations in \eqref{eq:ChargesCorrections} gives the corrections of the first and second orders in the deformation parameter. The last one is just a consistent equation. In appendix \ref{app:AlgebraDeformation}, we explain how to find solutions for the fields $\tilde{\Omega}_{\cal T}$ and $\tilde{\tilde{\Omega}}_{\cal T}$.

\medskip
\subsection{Deformations with two R-charges}

The first example we will study will be the deformation defined by a bivector with two $R$-charges:
\begin{equation}
\hat\gamma_r = V^{IK}{}_{JL}\ G^{J}{}_{I}~ G^{L}{}_{K}.
\end{equation}
This field must satisfy the constraint \eqref{eq:CYBE}, which can be written as:
\begin{equation}
\begin{aligned}
&\ V^{IK}{}_{JP}V^{PM}{}_{LN} - V^{IP}{}_{JL}V^{KM}{}_{PN}\\
+&\ V^{KM}{}_{LP}V^{PI}{}_{NJ} - V^{KP}{}_{LN}V^{MI}{}_{PJ}\\
+&\ V^{MI}{}_{NP}V^{PK}{}_{JL} - V^{MP}{}_{NJ}V^{IK}{}_{PL} = 0
\end{aligned}
\end{equation}
This deformation requires the addition of new fields, satisfying the following equations:
\begin{equation}
\begin{aligned}
&\bar\partial\tilde\gamma_r + [\gamma_r,\xi_N]=0,\\
&\bar\partial\tilde\beta_r + [\gamma_r,\tilde\gamma_r]=0,\\
&\bar\partial\tilde\alpha_r + [\gamma_r,\tilde\beta_r]=0.
\end{aligned}
\end{equation}
The equations above are solved by inverting the operator $\bar\partial$. The terms $[\gamma_r,\xi_N]$, $[\gamma_r,\tilde\gamma_r]$ and $[\gamma_r,\tilde\beta_r]$ are $\bar\partial$-closed, as we can explicitly check by using the properties of the Schouten bracket and the fact that $V^{IJ}{}_{KL}$ satisfies the YB equation, that is, $\gamma_r$ satisfies $[\gamma_r,\gamma_r]=0$.

Explicit solutions for these fields are:
\begin{equation}
\begin{aligned}
&\gamma_r = V^{IK}{}_{JL}\ T^{J}{}_{I}~ T^{L}{}_{L}\\
&\tilde\gamma_r = 2V^{IK}{}_{JL}\ T^{J}{}_{I}~ \Omega^{L}{}_{K},\\
&\tilde \beta_r = V^{IK}{}_{JL}V^{MP}{}_{NQ}~T^J{}_I~ T^N{}_M~ \Omega^{LQ}{}_{KP},\\
&\tilde \alpha_r = V^{IK}{}_{JL}V^{MP}{}_{NQ}V^{RT}{}_{SU}~T^J{}_I~ T^N{}_M~ G^S{}_R~ \Omega^{LQU}{}_{KPT},
\end{aligned}
\end{equation}
with:
\begin{equation}
\begin{aligned}
&T^I{}_J = \eta^IW_J - \frac{1}{4}\delta^I_J \eta^KW_K\\
&\Omega^L{}_K = \frac{N}{2}\frac{\epsilon_{KMNP}\bar W^L\bar W^M\bar e^N \bar e^P}{||W||^4}\frac{\epsilon^{ABCD}A_A\varepsilon_B\varepsilon_C\varepsilon_D}{A\cdot Z},\\
&\Omega^{LQ}{}_{KP} = N \frac{\epsilon_{KPMN}\bar W^L\bar W^Q\bar W^M \bar e^N}{||W||^6}\frac{\epsilon^{ABCD}A_A\varepsilon_B\varepsilon_C\varepsilon_D}{A\cdot Z},\\
&\Omega^{LQU}{}_{KPT} = N \frac{\epsilon_{KPTN}\bar W^L\bar W^Q\bar W^U \bar W^N}{||W||^8}\frac{\epsilon^{ABCD}A_A\varepsilon_B\varepsilon_C\varepsilon_D}{A\cdot Z}
\end{aligned}
\end{equation}

The deformed theory then reads:
\begin{equation}
\bar\partial_r =\bar\partial + [\xi_N,-] + [\gamma_r,-] + [\tilde\gamma_r,-] + [\tilde\beta_r,-] + [\tilde\alpha_r,-],
\end{equation}

\medskip
\subsubsection{Deformation with Cartan generators}

One of the solution we studied in chapter 4 is a product of two Cartan generators of the $R$-charge. The bivector is specified by:
\begin{equation}
V^{12}{}_{12} = \gamma_3,\ \ \ V^{13}{}_{13} = -\gamma_2,\ \ \ V^{23}{}_{23} = \gamma_1,
\end{equation}
with the other components being zero. The bivector reads:
\begin{equation}
\begin{aligned}
\gamma_r = \ &\frac{1}{4}\Big( 2\gamma_3  + \gamma_2 + \gamma_1 \Big) W_1W_2\eta^1\eta^2 - \frac{1}{4}\Big( 2\gamma_2 + \gamma_3 + \gamma_1 \Big) W_1W_3\eta^1\eta^3\\ + &\frac{1}{4}\Big( 2\gamma_1 + \gamma_3 + \gamma_2 \Big) W_2W_3\eta^2\eta^3\ + \frac{1}{4}\Big( \gamma_2-\gamma_3\Big)W_1W_4\eta^1\eta^4\\ + &\frac{1}{4}\Big( \gamma_3 - \gamma_1 \Big)W_2W_4\eta^2\eta^4 + \frac{1}{4}\Big(\gamma_1-\gamma_2\Big)W_3W_4\eta^3\eta^4,
\end{aligned}
\end{equation}
and the additional fields are:
\begin{equation}
\begin{aligned}
\tilde\gamma_r = &\ 2\gamma_3\Big(T^1{}_1\,\Omega^2{}_2-T^2{}_2\,\Omega^1{}_1\Big)\\
&-2\gamma_2\Big(T^1{}_1\,\Omega^3{}_3-T^3{}_3\,\Omega^1{}_1\Big)
\\&+2\gamma_1\Big(T^2{}_2\,\Omega^3{}_3-T^3{}_3\,\Omega^2{}_2\Big),\\[4pt]
\tilde\beta_r = &\ 2\,T^1{}_1T^2{}_2\Big(\gamma_3^2\,\Omega^{12}{}_{12}-\gamma_2\gamma_3\,\Omega^{13}{}_{13}+\gamma_1\gamma_3\,\Omega^{23}{}_{23}\Big)\\&-2\,T^1{}_1T^3{}_3\Big(\gamma_2\gamma_3\,\Omega^{12}{}_{12}-\gamma_2^2\,\Omega^{13}{}_{13}+\gamma_1\gamma_2\,\Omega^{23}{}_{23}\Big)\\
&+2\,T^2{}_2T^3{}_3\Big(\gamma_1\gamma_3\,\Omega^{12}{}_{12}-\gamma_1\gamma_2\,\Omega^{13}{}_{13}+\gamma_1^2\,\Omega^{23}{}_{23}\Big),\\[4pt]
\tilde\alpha_r = &\ 0 .
\end{aligned}
\end{equation}

\paragraph{Supersymmetric case: Leigh-Strassler deformation. }

The specific case where all the deformation parameters are equal, $\gamma_i=\beta$, an ${\cal N}=1$ supersymmetric theory. The deformation is given by:
\begin{equation}
\begin{aligned}
\gamma_r = &\ \beta W_1W_2\eta^1\eta^2 - \beta W_1W_3\eta^1\eta^3 + \beta W_2W_3\eta^2\eta^3
\end{aligned}
\end{equation}
The undeformed ${\cal N}=1$ superconformal symmetry is given by the following generators of $\frak{su}(2,2|1)$, where the bosonic part are the conformal algebra together with the $U(1)$ R-charge, generated by:
\begin{align}
\begin{split}
&\textbf{Conformal: }\ \ T^A{}_B = Z^A\varepsilon_B - \frac{1}{4}\delta^A{}_B Z^C\varepsilon_C\\
&\textbf{R-charge: }\ \ R = \eta^4W_4 - \frac{1}{4}\eta^I W_I\\
&\textbf{Super-symmetry: }\ \ Q^{\alpha} = \lambda^\alpha W_4,\ \ \ Q_{\dot\alpha} = \varepsilon_{\dot\alpha}\eta^4\\
&\textbf{Super-conformal: }\ \ S_{\alpha} = \varepsilon_\alpha \eta^4,\ \ \ S^{\dot\alpha} = \mu^{\dot\alpha}W_4
\end{split}
\end{align}
Additionally, there is an additional $U(1)\times U(1)$ non-R-symmetry, preserving the ${\cal N}=1$ superconformal symmetry. It is generated by:
\begin{equation}
\begin{aligned}
&H_1 = \eta^1W_1 - \eta^2W_2,\ \ \ \ \ H_2 = \eta^2W_2 - \eta^3W_3
\end{aligned}
\end{equation}

These currents receives a correction of order $N$ due to the backreaction field $\xi_N$, and of order $N\beta$ and $NV^2$ due to the background fields $\gamma_r, \tilde\gamma_r, \tilde\beta_r$.

\paragraph{Correction to the currents. }

We can write explicitly the corrections of the ${\cal N}=1$ currents which are proportional to $NV$ and $NV^2$. Denoting the generators of this algebra as $\tilde{\cal T}$, it satisfies $\bar\partial_r{\cal T}=0$. We can expand the generator as:
\begin{equation}
\tilde{\cal T} = {\cal T} + \Omega_{\cal T} + \tilde{\Omega}_{\cal T} +\tilde{\tilde{\Omega}}_{\cal T},
\end{equation}
where the first term is the undeformed current:
\begin{equation}
{\cal T} = \left\{ T^A{}_B,\ R\ \big|\ Q^\alpha,\ Q_{\dot\alpha},\ S_\alpha,\ S^{\dot\alpha} \right\},
\end{equation}
the second term is of order $N$, already computed by the deformation of $\xi_N$:
\begin{equation}
\Omega_{\cal T} = \left\{ \Omega^A{}_B,\ \Omega_R\ \big|\ \Omega^\alpha,\ \Omega_{\dot\alpha},\ \Omega_\alpha,\ \Omega^{\dot\alpha} \right\},
\end{equation}
and the last two terms are corrections of order $\beta N$ and $V^2N$ respectively:
\begin{equation}
\begin{aligned}
&\tilde{\Omega}_{\cal T} = \left\{ \tilde{\Omega}^A{}_B,\ \tilde{\Omega}_R\ \big|\ \tilde{\Omega}^\alpha,\ \tilde{\Omega}_{\dot\alpha},\ \tilde{\Omega}_\alpha,\ \tilde{\Omega}^{\dot\alpha} \right\},\hspace{1cm} \tilde{\tilde{\Omega}}_{\cal T} = \left\{ \tilde{\tilde{\Omega}}^A{}_B,\ \tilde{\tilde{\Omega}}_R\ \big|\ \tilde{\tilde{\Omega}}^\alpha,\ \tilde{\tilde{\Omega}}_{\dot\alpha},\ \tilde{\tilde{\Omega}}_\alpha,\ \tilde{\tilde{\Omega}}^{\dot\alpha} \right\}.
\end{aligned}
\end{equation}
The equations they satisfies are:
\begin{equation}
\begin{aligned}
{\cal O}(N^0V^0):\ & \bar\partial {\cal T} = 0,\\
{\cal O}(N^1V^0):\ & \bar\partial \Omega_{\cal T} + [\xi_N,{\cal T}]=0,\\
{\cal O}(N^1V^1):\ & \bar\partial \tilde\Omega_{\cal T} + [\gamma_r,\Omega_{\cal T}] + [\tilde\gamma_r,{\cal T}]=0,\\
{\cal O}(N^1V^2):\ & \bar\partial \tilde{\tilde{\Omega}}_{\cal T} + [\gamma_r,\tilde{\Omega}_{\cal T}] + [\tilde\beta_r,{\cal T}]=0,
\end{aligned}
\end{equation}

The corrections for the conformal algebra sector are:
\begin{equation}
\begin{aligned}
\tilde\Omega^A{}_B = &\ \gamma_3\Big(T^1{}_1\,\Omega^{2A}{}_{2B}-T^2{}_2\,\Omega^{1A}{}_{1B}\Big)
-\gamma_2\Big(T^1{}_1\,\Omega^{3A}{}_{3B}-T^3{}_3\,\Omega^{1A}{}_{1B}\Big)\\
&\hspace{2cm}
+\gamma_1\Big(T^2{}_2\,\Omega^{3A}{}_{3B}-T^3{}_3\,\Omega^{2A}{}_{2B}\Big),\\
\tilde{\tilde\Omega}{}^A{}_B = &\ 2\,T^1{}_1T^2{}_2\Big(\gamma_3^2\,\Omega^{12A}{}_{12B}-\gamma_2\gamma_3\,\Omega^{13A}{}_{13B}+\gamma_1\gamma_3\,\Omega^{23A}{}_{23B}\Big)\\
&-2\,T^1{}_1T^3{}_3\Big(\gamma_2\gamma_3\,\Omega^{12A}{}_{12B}-\gamma_2^2\,\Omega^{13A}{}_{13B}+\gamma_1\gamma_2\,\Omega^{23A}{}_{23B}\Big)\\
&+2\,T^2{}_2T^3{}_3\Big(\gamma_1\gamma_3\,\Omega^{12A}{}_{12B}-\gamma_1\gamma_2\,\Omega^{13A}{}_{13B}+\gamma_1^2\,\Omega^{23A}{}_{23B}\Big),
\end{aligned}
\end{equation}
where:
\begin{equation}
\begin{aligned}
&\Omega^{IA}{}_{JB} = N \frac{\epsilon_{JLMN}\bar W^I\bar W^L\bar e^M\eta^N}{||W||^4}\frac{\epsilon^{ACDE}A_BA_C\varepsilon_D\varepsilon_E}{(A\cdot Z)^2},\\
&\Omega^{IKA}{}_{JLB} = N\frac{\epsilon_{JLMN}\bar W^I\bar W^K\bar W^M \eta^N}{||W||^6}\frac{\epsilon^{ACDE}A_BA_C\varepsilon_D\varepsilon_E}{(A\cdot Z)^2}.
\end{aligned}
\end{equation}

\medskip

The corrections for the $R$-charge is:
\begin{equation}
\begin{aligned}
\tilde\Omega_R = &\ \gamma_3\Big(T^1{}_1\,\Omega^{24}{}_{24}-T^2{}_2\,\Omega^{14}{}_{14}\Big)
-\gamma_2\Big(T^1{}_1\,\Omega^{34}{}_{34}-T^3{}_3\,\Omega^{14}{}_{14}\Big)\\
&\hspace{2cm}+\gamma_1\Big(T^2{}_2\,\Omega^{34}{}_{34}-T^3{}_3\,\Omega^{24}{}_{24}\Big),\\
\tilde{\tilde\Omega}_R = &\ 2\Big(\gamma_3\,T^1{}_1T^2{}_2-\gamma_2\,T^1{}_1T^3{}_3+\gamma_1\,T^2{}_2T^3{}_3\Big)
\Big(\gamma_3\,\Omega^{124}{}_{124}-\gamma_2\,\Omega^{134}{}_{134}+\gamma_1\,\Omega^{234}{}_{234}\Big)\\
= &\ -2N\big(\gamma_1+\gamma_2+\gamma_3\big)\frac{\bar W^1\bar W^2\bar W^3\bar W^4}{||W||^8}\\
&\hspace{1cm}\times\Big(\gamma_3\,T^1{}_1T^2{}_2-\gamma_2\,T^1{}_1T^3{}_3+\gamma_1\,T^2{}_2T^3{}_3\Big)
\frac{\epsilon^{ABCD}A_A\varepsilon_B\varepsilon_C\varepsilon_D}{A\cdot Z}.
\end{aligned}
\end{equation}
Finally, The corrections for the supersymmetric charges are given by:
\begin{equation}
\begin{aligned}
\tilde\Omega^A = &\ \gamma_3\Big(T^1{}_1\,\Omega^{2A}{}_{24}-T^2{}_2\,\Omega^{1A}{}_{14}\Big)
-\gamma_2\Big(T^1{}_1\,\Omega^{3A}{}_{34}-T^3{}_3\,\Omega^{1A}{}_{14}\Big)\\
&\hspace{2cm}+\gamma_1\Big(T^2{}_2\,\Omega^{3A}{}_{34}-T^3{}_3\,\Omega^{2A}{}_{24}\Big),\\
\tilde{\tilde\Omega}{}^A = &\ \Big(\gamma_3\,T^1{}_1T^2{}_2-\gamma_2\,T^1{}_1T^3{}_3+\gamma_1\,T^2{}_2T^3{}_3\Big)
\Big[\gamma_3\Big(\Omega^{12A}{}_{124}-\Omega^{21A}{}_{214}\Big)\\
&\hspace{3cm}
-\gamma_2\Big(\Omega^{13A}{}_{134}-\Omega^{31A}{}_{314}\Big)
+\gamma_1\Big(\Omega^{23A}{}_{234}-\Omega^{32A}{}_{324}\Big)\Big],\\[4pt]
\end{aligned}
\end{equation}

\begin{equation}
\begin{aligned}
\tilde\Omega_A = &\ \gamma_3\Big(T^1{}_1\,\Omega^{24}{}_{2A}-T^2{}_2\,\Omega^{14}{}_{1A}\Big)
-\gamma_2\Big(T^1{}_1\,\Omega^{34}{}_{3A}-T^3{}_3\,\Omega^{14}{}_{1A}\Big)\\
&\hspace{2cm}+\gamma_1\Big(T^2{}_2\,\Omega^{34}{}_{3A}-T^3{}_3\,\Omega^{24}{}_{2A}\Big),\\
\tilde{\tilde\Omega}_A = &\ \Big(\gamma_3\,T^1{}_1T^2{}_2-\gamma_2\,T^1{}_1T^3{}_3+\gamma_1\,T^2{}_2T^3{}_3\Big)
\Big[\gamma_3\Big(\Omega^{124}{}_{12A}-\Omega^{214}{}_{21A}\Big)\\
&\hspace{3cm}
-\gamma_2\Big(\Omega^{134}{}_{13A}-\Omega^{314}{}_{31A}\Big)
+\gamma_1\Big(\Omega^{234}{}_{23A}-\Omega^{324}{}_{32A}\Big)\Big],
\end{aligned}
\end{equation}
where $A=(\alpha,\dot\alpha)$. This gives the complete set of generators of the ${\cal N}=1$ Superconformal algebra for the deformed closed string background.

\medskip
\medskip

Similarly, the corrections to the $U(1)\times U(1)$ non-R-symmetry charges are:
\begin{equation}
\begin{aligned}
&\tilde{V}_1 = H_1 + \Omega_1 + \tilde{\Omega}_1 + \tilde{\tilde{\Omega}}_1,\ \ \ \ \ \tilde{V}_2 = H_2 + \Omega_2 + \tilde{\Omega}_2 + \tilde{\tilde{\Omega}}_2.
\end{aligned}
\end{equation}
The corrections of order $N\beta$ and $NV^2$ are:
\begin{equation}
\begin{aligned}
&\tilde\Omega_1 = \Omega^{12}{}_{12}\Big[\gamma_3\big(T^2{}_2-T^1{}_1\big)+\big(\gamma_1-\gamma_2\big)T^3{}_3\Big]
+\Big(\Omega^{23}{}_{23}-\Omega^{13}{}_{13}\Big)\Big(\gamma_1\,T^2{}_2-\gamma_2\,T^1{}_1\Big),\\[4pt]
&\tilde{\tilde\Omega}_1 = \frac{2N\big(\gamma_1-\gamma_2\big)}{||W||^8}\,\bar W^1\bar W^2\bar W^3\bar W^4
\Big(\gamma_3\,T^1{}_1T^2{}_2-\gamma_2\,T^1{}_1T^3{}_3+\gamma_1\,T^2{}_2T^3{}_3\Big)
\frac{\epsilon^{ABCD}A_A\varepsilon_B\varepsilon_C\varepsilon_D}{A\cdot Z},\\[4pt]
&\\
&\tilde\Omega_2 = \Omega^{23}{}_{23}\Big[\big(\gamma_2-\gamma_3\big)T^1{}_1+\gamma_1\big(T^3{}_3-T^2{}_2\big)\Big]
+\Big(\Omega^{12}{}_{12}-\Omega^{13}{}_{13}\Big)\Big(\gamma_2\,T^3{}_3-\gamma_3\,T^2{}_2\Big),\\[4pt]
&\tilde{\tilde\Omega}_2 = \frac{2N\big(\gamma_2-\gamma_3\big)}{||W||^8}\,\bar W^1\bar W^2\bar W^3\bar W^4
\Big(\gamma_3\,T^1{}_1T^2{}_2-\gamma_2\,T^1{}_1T^3{}_3+\gamma_1\,T^2{}_2T^3{}_3\Big)
\frac{\epsilon^{ABCD}A_A\varepsilon_B\varepsilon_C\varepsilon_D}{A\cdot Z}.
\end{aligned}
\end{equation}

\medskip
\subsection{Non-commutative deformation}

Another possible deformation is given by a bivector with two conformal generators:
\begin{equation}\label{eq:BivectorNC}
\gamma_c = V^{AC}{}_{BD}\ G^{B}{}_{A}~ G^{D}{}_{C}.
\end{equation}
This type of deformation was known to give rise to non-commutative gauge theories when implemented on space-time \cite{Szabo:2001kg, Meier:2023lku, Meier:2023kzt}. The constraint \eqref{eq:CYBE} the bivector field \eqref{eq:BivectorNC} satisfies in this case is:
\begin{equation}
\begin{aligned}
&\ V^{AC}{}_{BG}V^{GE}{}_{DF} - V^{AG}{}_{BD}V^{CE}{}_{GF}\\
+&\ V^{CE}{}_{DG}V^{GA}{}_{FB} - V^{CG}{}_{DF}V^{EA}{}_{GB}\\
+&\ V^{EA}{}_{FG}V^{GC}{}_{BD} - V^{EG}{}_{FB}V^{AC}{}_{GD} = 0.
\end{aligned}
\end{equation}
The other additional fields are:
\begin{equation}
\begin{aligned}
&\gamma_c = V^{AC}{}_{BD}~ T^{B}{}_{A}~ T^{D}{}_{C}\\
&\tilde\gamma_c = 2V^{AC}{}_{BD}~ T^{B}{}_{A}~ \Omega^{D}{}_{C}\\
&\tilde \beta_c = V^{AA'}{}_{BB'}V^{CC'}{}_{DD'}~T^B{}_A~ T^D{}_C~ \Omega^{B'D'}{}_{A'C'},\\
&\tilde \alpha_c = V^{AA'}{}_{BB'}V^{CC'}{}_{DD'}V^{EE'}{}_{FF'}~T^B{}_A~ T^D{}_C~ T^F{}_E~ \Omega^{B'D'F'}{}_{A'C'E'},
\end{aligned}
\end{equation}
with:
\begin{equation}
\begin{aligned}
&T^A{}_B = Z^A\varepsilon_B - \frac{1}{4}\delta^A_B Z^C\varepsilon_C\\
&\Omega^A{}_B =  \frac{N}{2}\frac{\epsilon_{IJKL}\bar W^I\bar e^J\bar e^K \eta^L}{||W||^2}\frac{\epsilon^{ACDE}A_BA_C\varepsilon_D\varepsilon_E}{(A\cdot Z)^2},\\
&\Omega^{AC}{}_{BD} = -N\frac{\epsilon_{JKLM}\bar W^J\bar e^K\eta^L \eta^M}{||W||^2}\frac{\epsilon^{CAFE}A_BA_DA_F\varepsilon_E}{(A\cdot Z)^3}.
\end{aligned}
\end{equation}
The consistency equations it satisfies are:
\begin{equation}
\begin{aligned}
&\bar\partial\tilde\gamma_c + [\gamma_c,\xi_N]=0,\\
&\bar\partial\tilde\beta_c + [\gamma_c,\tilde\gamma_c]=0,\\
&\bar\partial\tilde\alpha_c+[\gamma_c,\tilde\beta_c]=0,
\end{aligned}
\end{equation}
The deformed BRST operator is:

\begin{equation}
\bar\partial_{_{conf}} =\bar\partial + [\xi_N,-] + [\gamma_{c},-] + [\tilde\gamma_{c},-] + [\tilde\beta_{c},-] + [\tilde\alpha_{c},-].
\end{equation}

\medskip
\subsubsection{Groenewold-Moyal Deformation}

The Groenewold-Moyal Deformation is given by:
\begin{equation}
\begin{aligned}
&\gamma_c = V^{\alpha\beta\dot\alpha\dot\beta}\lambda_\alpha\lambda_\beta\varepsilon_{\dot\alpha}\varepsilon_{\dot\beta},\\
&\tilde\gamma_c = N\,V^{\alpha\beta\dot\alpha\dot\beta}\,\lambda_\alpha\varepsilon_{\dot\alpha}\,
\frac{\epsilon_{IJKL}\bar W^I\bar e^J\bar e^K\eta^L}{||W||^2}\,
\frac{\epsilon^{\dot\rho\dot\sigma}A_{\dot\beta}\big(A_\beta\varepsilon_{\dot\rho}\varepsilon_{\dot\sigma}-2A_{\dot\rho}\varepsilon_\beta\varepsilon_{\dot\sigma}\big)}{(A\cdot Z)^2},\\
&\tilde\beta_c = N\,V^{\alpha\beta\dot\alpha\dot\beta}V^{\gamma\delta\dot\gamma\dot\delta}\,
\lambda_\alpha\lambda_\gamma\varepsilon_{\dot\alpha}\varepsilon_{\dot\gamma}\,
\frac{\epsilon_{JKLM}\bar W^J\bar e^K\eta^L\eta^M}{||W||^2}\,
\frac{\epsilon_{\beta\delta}\epsilon^{\dot\rho\dot\sigma}A_{\dot\beta}A_{\dot\delta}A_{\dot\rho}\varepsilon_{\dot\sigma}}{(A\cdot Z)^3},\\
&\tilde\alpha_c = 0.
\end{aligned}
\end{equation}

\paragraph{Residual ${\cal N}=4$ nonconformal symmetry. }

The symmetries of this theory is given by a ${\cal N}=4$ nonconformal symmetry, given by:
\begin{equation}
\begin{aligned}
&P_{\alpha\dot\alpha} = \lambda_\alpha\varepsilon_{\dot\alpha},\ \ \ Q_{i\alpha} = \sqrt{2}~\lambda_\alpha W_i,\ \ \ Q^i_{\dot\alpha} = \sqrt{2}~\varepsilon_{\dot\alpha}\eta^i,
\end{aligned}
\end{equation}
such that $\{Q_{i\alpha},Q^j_{\dot\alpha}\} = 2 \delta^j_iP_{\alpha\dot\alpha}$. Similarly to the Leigh-Strassler case, the corrections to remaining conserved charges can computed following appendix \ref{app:AlgebraDeformation}.

\medskip
\subsection{Mixed deformation}

The last two examples we studied involved deformations of with $R$-charge, which breaks internal supersymmetries, and the non-commutative deformation, which breaks the conformal symmetries. The mixed deformation, which we study now, is the intermediate type of these two cases, with a bivector that combines the $R$-charge and conformal generators:
\begin{equation}
\gamma_m = V^{AI}{}_{BJ}~ G^{B}{}_{A}~ G^{J}{}_{I}.
\end{equation}
The constraint \eqref{eq:CYBE} can be written as in this case as:
\begin{equation}
\begin{aligned}
&V^{AI}{}_{CJ}V^{CK}{}_{BL} - V^{CI}{}_{BJ}V^{AK}{}_{CL} = 0,\\
&V^{AI}{}_{BK}V^{CK}{}_{DJ} - V^{AK}{}_{BJ}V^{CI}{}_{KD} = 0.\\
\end{aligned}
\end{equation}
The solutions for the additional fields involves more terms when compared with the previous two cases:
\begin{equation}
\begin{aligned}
&\tilde\gamma_m = V^{AI}{}_{BJ}~ G^{J}{}_{I}~ \Omega^{B}{}_{A},\\
&\\
&\tilde \beta_m = V^{AI}{}_{BJ}V^{CK}{}_{DL}~G^I{}_J~ G^L{}_K~ \Omega^{BD}{}_{AC} - 2V^{AI}{}_{BJ}V^{CK}{}_{DL}~G^B{}_A~ G^L{}_K~ \Omega^{DJ}{}_{CI},\\
&\\
&\tilde \alpha_m = V^{AI}{}_{BJ}V^{CK}{}_{DL}V^{EM}{}_{FN}~G^J{}_I~ G^L{}_K~ G^B{}_A~ \Omega^{NDF}{}_{MCE}.
\end{aligned}
\end{equation}
As one can see, the solution for $\tilde\gamma_m$ involves the terms $\Omega^A{}_B$ and $\Omega^I{}_J$, already present in the previous cases. The solution for $\tilde\beta_m$ involves the terms $\Omega^{LQ}{}_{KP}$ and $\Omega^{AC}{}_{BD}$, which we also known from the previous cases, and now we have the additional term:
\begin{equation}
\Omega^{AI}{}_{BJ} = N \frac{\epsilon_{JLMN}\bar W^I\bar W^L\bar e^M\eta^N}{||W||^4}\frac{\epsilon^{ACDE}A_BA_C\varepsilon_D\varepsilon_E}{(A\cdot Z)^2}.
\end{equation}
Similarly, the solution for $\tilde\alpha_m$ involves the new term:
\begin{equation}
\begin{aligned}
& \Omega^{IAC}{}_{JBD} =  N\frac{\epsilon_{JKLM}\bar W^I\bar W^K\eta^L \eta^M}{||W||^4}\frac{\epsilon^{CAFE}A_BA_DA_F\varepsilon_E}{(A\cdot Z)^3}
\end{aligned}
\end{equation}

\medskip
\subsubsection{Dipole deformation}

The dipole deformation is given by:
\begin{equation}\label{eq:Dipole}
\begin{aligned}
\gamma_m = &\alpha^1V^{\alpha\dot\alpha} \lambda_\alpha W_1\varepsilon_{\dot\alpha}\eta^1 +  \alpha^2V^{\alpha\dot\alpha} \lambda_\alpha W_2\varepsilon_{\dot\alpha}\eta^2 +  \alpha^3V^{\alpha\dot\alpha} \lambda_\alpha W_3\varepsilon_{\dot\alpha}\eta^3\\ &-(\alpha^1+\alpha^2+\alpha^3)V^{\alpha\dot\alpha} \lambda_\alpha W_4\varepsilon_{\dot\alpha}\eta^4.
\end{aligned}
\end{equation}
The additional fields reads:
\begin{equation}
\begin{aligned}
&\tilde\gamma_m = \frac{N}{2}\,V^{\alpha\dot\alpha}\Big(\alpha^1W_1\eta^1+\alpha^2W_2\eta^2+\alpha^3W_3\eta^3-(\alpha^1+\alpha^2+\alpha^3)W_4\eta^4\Big)
\frac{\epsilon_{IJKL}\bar W^I\bar e^J\bar e^K\eta^L}{||W||^2}\\
&\hspace{1cm}\times\frac{\epsilon^{\dot\rho\dot\sigma}A_{\dot\alpha}\big(A_\alpha\varepsilon_{\dot\rho}\varepsilon_{\dot\sigma}-2A_{\dot\rho}\varepsilon_\alpha\varepsilon_{\dot\sigma}\big)}{(A\cdot Z)^2},\\[6pt]
&\tilde\beta_m = -2N\,V^{\alpha\dot\alpha}V^{\beta\dot\beta}\,\lambda_\alpha\varepsilon_{\dot\alpha}
\Big(\alpha^1W_1\eta^1+\alpha^2W_2\eta^2+\alpha^3W_3\eta^3-(\alpha^1+\alpha^2+\alpha^3)W_4\eta^4\Big)\\
&\hspace{1cm}\times\frac{\Big(\alpha^1\epsilon_{1LMN}\bar W^1+\alpha^2\epsilon_{2LMN}\bar W^2+\alpha^3\epsilon_{3LMN}\bar W^3-(\alpha^1+\alpha^2+\alpha^3)\epsilon_{4LMN}\bar W^4\Big)\bar W^L\bar e^M\eta^N}{||W||^4}\\
&\hspace{1cm}\times\frac{\epsilon^{\dot\rho\dot\sigma}A_{\dot\beta}\big(A_\beta\varepsilon_{\dot\rho}\varepsilon_{\dot\sigma}-2A_{\dot\rho}\varepsilon_\beta\varepsilon_{\dot\sigma}\big)}{(A\cdot Z)^2},\\[6pt]
&\tilde\alpha_m = 0.
\end{aligned}
\end{equation}

\medskip
\noindent
Again, as in the gauge theory side, the residual symmetries depends on the rank of the bivector \eqref{eq:Dipole}. There are two cases with remaining supersymmetries:
\paragraph{${\cal N}=1$ nonconformal symmetry. }

When one of the parameters is zero, say $\alpha_3=0$, we have a remaining ${\cal N}=1$ supersymmetry, generated by:
\begin{equation}
\begin{aligned}
&P_{\alpha\dot\alpha} = \lambda_\alpha\varepsilon_{\dot\alpha},\ \ \ Q_\alpha = \lambda_\alpha (W_3 - W_4),\ \ \ Q_{\dot\alpha} = \varepsilon_{\dot\alpha}(\eta^3-\eta^4),
\end{aligned}
\end{equation}
such that $\{Q_\alpha,Q_{\dot\alpha}\} = 2P_{\alpha\dot\alpha}$.

\paragraph{${\cal N}=2$ nonconformal symmetry. }

On the other hand, when only one of the parameters is non-zero, let us say $\alpha_2=\alpha_3=0$, the symmetry of the theory is given by an ${\cal N}=2$ nonconformal symmetry:
\begin{equation}
\begin{aligned}
&P_{\alpha\dot\alpha} = \lambda_\alpha\varepsilon_{\dot\alpha},\\
&Q_{1\alpha} = \lambda_\alpha (W_2 - W_3),\ \ \ Q^1_{\dot\alpha} = \varepsilon_{\dot\alpha}(\eta^2-\eta^3),\\
&Q_{2\alpha} = \lambda_\alpha (W_2+W_3),\ \ \ Q^2_{\dot\alpha} = \varepsilon_{\dot\alpha}(\eta^2+\eta^3),
\end{aligned}
\end{equation}
such that $\{Q_{i\alpha},Q^j_{\dot\alpha}\} = 2 \delta^j_iP_{\alpha\dot\alpha}$.

\section{Discussion}\label{sec:discussion}

In this paper we started the studied of a class of deformations of $\mathcal{N}=4$ self-dual Yang-Mills in the framework of Chiral Holography. These include the self-dual sector of many integrable deformations of ${\cal N}=4$ sYM theory studied in the literature. We showed how they can be derived from open-closed string amplitudes in the topological B-model, which we computed up to second order in the deformation and found the Yang-Baxter equations as a gauge invariance condition. We also computed their holographic duals, performing an extensive study of the bulk realization of their symmetries, and found the Yang-Baxter equations as classical bulk equations of motion. 

These holographic pairs can be seen as weak-weak, perturbative duals. In order to reintroduce the coupling D9-branes wrapping the twistor sphere and the normal directions to the D5-brane should be introduced \cite{ChiralHolography}. From the gauge theory point of view, this produces the non-local MHV vertex, generated by integrating out D9-D5 strings. Turning on the background bivector $\gamma$ then deforms these D9-D5 strings, thus deforming the MHV vertex. We expect to recover an analogous non-local vertex as in \cite{Adamo} from another open-closed computation. These theories should then be perturbatively equivalent to the deformations of full $\N=4$ sYM.

Even though the self-dual sector doesn't have an YM coupling, the beta-function of the full theory can still be computed at least at one-loop. In \cite{bittleston_one-loop_2025} the authors computed the one-loop beta function from an index computation on twistor space. While $\N=4$ sYM is conformal, some of the deformations we studied break conformal symmetry and will have a non-vanishing beta-function. The bulk realization of these beta-function computations should also be interesting, perhaps arising in a similar vein to \cite{costello_holography_2026}. Another use of the holographic dual is in the lines of \cite{behan2026singletracebpscohomology4d} where it was useful in computing large N BPS cohomology.

Many classical and quantum integrable systems are related to dimensional reductions of self-dual Yang-Mills \cite{Mason:1991rf} and hCS on twistor space \cite{Bittleston2023}. In this context, non-commutative gauge theory was studied in \cite{bittleston_non-commutative_2025,Adamo}. It will be interesting to see which kind of integrable systems correspond to the deformations of self-dual Yang-Mills studied here.

\paragraph{Acknowledgments}

We thank Atul Sharma, Stijn van Togeren, Tim Meier and Lewis Cole for useful discussions. Claude was only used in assisting with the figure in equation \eqref{conformalmatrix}. All ideas were generated by, and computations performed by, humans.

This work was financed in part by the São Paulo Research Foundation (FAPESP), Brasil, Process Number 2024/12765-6 and CNPq under grant 303408/2024-3. The work of RG was partially supported by FAPESP via grant 2025/12971-8. The work of EV was supported by ICTP-SAIFR FAPESP grant 2019/21281-4.

\newpage
\appendix

\section{Local coordinates}\label{app:local}

Here we present how to go from global to local coordinates. First we study the projective space, and then the total space given by the bundle $X$, defined previously.

\paragraph{Projective space. }

Given the projective space $\mathbb{CP}^3$, we can define the projection map:
\begin{equation}\label{eq:pi}
\pi:\mathbb{C}^4 - \{0\}\to \mathbb{CP}^3.
\end{equation}
Given a point on $\mathbb{C}^4$ with global coordinates $(Z^0,\cdots,Z^3)$, we choose a patch where $Z^0\ne0$ and define the corresponding affine coordinates on $\mathbb{CP}^3$:
\begin{equation}\label{eq:local}
z^a = \frac{Z^a}{Z^0},\ \ \ \ \ \ a=1,2,3.
\end{equation}
In this patch, the projection can be explicitly written as:
\begin{equation}
\pi(Z^0,Z^1,Z^2,Z^3) = [(1,z^1,z^2,z^3)]
\end{equation}
The holomorphic vector fields on $\mathbb{CP}^3$ are, in global coordinates, of the form:
\begin{equation}\label{eq:vectorGlobal}
Z^A\frac{\partial}{\partial Z^B},
\end{equation}
The number of holomorphic vector fields on projective space is then $8$. Using the map \eqref{eq:pi}, the vector field \eqref{eq:vectorGlobal} descends to vector fields on projective space, which in local coordinates \eqref{eq:local} reads:
\begin{align}
\begin{split}
&\pi_*\left( Z^0\frac{\partial}{\partial Z^0}\right) = -z^a\frac{\partial}{\partial z^a},\\
&\pi_* \left(Z^0\frac{\partial}{\partial Z^a} \right) = \frac{\partial}{\partial z^a}\\
&\pi_* \left( Z^a\frac{\partial}{\partial Z^0} \right) = -z^a z^b \frac{\partial}{\partial z^b}\\
&\pi_* \left( Z^a\frac{\partial}{\partial Z^b} \right) = z^a\frac{\partial}{\partial z^b},
\end{split}
\end{align}
Which tells us that the holomorphic vector fields in local coordinates reads:
\begin{equation}
\frac{\partial}{\partial z^a},\ \ \ \ z^a\frac{\partial}{\partial z^b},\ \ \ \ z^a z^b \frac{\partial}{\partial z^b}.
\end{equation}
As a consistency check, we can see that the Euler vector field $E=Z^A\frac{\partial}{\partial Z^A}$ gets maped to zero on the projective space under $\pi_*$.

\paragraph{Bulk space. }

Now considering the space $X={\cal O}(-1)^{\oplus 4}\to\mathbb{PT}$, we have the map:
\begin{equation}
\Pi: (\mathbb{C}^4-\{0\})\times \mathbb{C}^4 \to X,
\end{equation}
where for a given point $(Z;W)$ in $(\mathbb{C}^4-\{0\})\times \mathbb{C}^4$, we choose the patch where $Z^0\ne0$ to go to local coordinates:
\begin{align}
\begin{split}
&z^a = \frac{Z^a}{Z^0},\ \ \ \ \ \ a=1,2,3\\
&w^I = Z^0 W^I,\ \ \ I=1,\cdots,4.
\end{split}
\end{align}
In these set of coordinates the fields $W^I\frac{\partial}{\partial W^J}$ gets mapped to:
\begin{equation}
\Pi_*\left(W^I\frac{\partial}{\partial W^J}\right) = w^I\frac{\partial}{\partial w^J}
\end{equation}

\section{Global symmetries}\label{app:symm}

The elements \eqref{eq:ap:GenCorrected} are shown to be the generators of the $\mathfrak{psl}(4|4,\mathbb{C})$ algebra. In this appendix, we will explicitly compute the commutation relations of these elements, showing that it in fact generates the algebra. The subtlety is that the algebra only closes on the cohomology, that is, the commutation relations is satisfied up to a $\bar\partial_N$-exact term. The commutation relation of the generators are:
\begin{align}
  \big[T^I{}_J,\, T^K{}_L\big] &= f^{NIK}{}_{MJL}\; T^M{}_N, \label{eq:algebra-eta}\\
  \big[T^A{}_B,\, T^C{}_D\big] &= f^{FAC}{}_{EBD}\; T^E{}_F, \label{eq:algebra-Z}
\end{align}
with structure constants
\begin{align}
f^{NIK}{}_{MJL} &= \delta^K_J\,\delta^I_M\,\delta^N_L - \delta^I_L\,\delta^K_M\,\delta^N_J, \label{eq:ap:fR}\\
f^{FAC}{}_{EBD} &= \delta^C_B\,\delta^A_E\,\delta^F_D - \delta^A_D\,\delta^C_E\,\delta^F_B, \label{eq:ap:fConf}
\end{align}
The generators $T$ are corrected by an expression $\Omega$ of order $N$, as shown in \cite{ChiralHolography}. We will see that after the correction, the commutation relations above are preserved in the cohomology. We introduce a cleaner notation by denoting $t_i$ the generators of the algebra:
\begin{equation}
t_i \equiv \{  T^I{}_J,\ \  T^A{}_B,\ \ T^A{}_J,\ \  T^I{}_B\}.
\end{equation}
The elements $t_i$ satisfies the commutation relations for the algebra, with the corresponding structure constants $f^k{}_{ij}$:
\begin{equation}\label{eq:ap:comm0}
[t_i,t_j]=f^k{}_{ij}t_k.
\end{equation}
The corrections for $t_i$ are $\Omega_i$:
\begin{equation}
\Omega_i \equiv \{  \Omega^I{}_J,\ \  \Omega^A{}_B,\ \ \Omega^A{}_J,\ \  \Omega^I{}_B\}.
\end{equation}
The claim is that the corrected generators, defined as:
\begin{equation}
g_i = t_i + \Omega_i,
\end{equation}
Still satisfies this relation of the algebra. This means computing the commutator:
\begin{equation}
\left[g_i, g_j\right] = [t_i,t_j] + [\Omega_i,t_j] + [t_i,\Omega_j] + [\Omega_j,\Omega_j].
\end{equation}
We will see that there exist a field $\Omega_{ij}$ such that:
\begin{equation}\label{eq:ap:CohomologicalCommutatorI}
\begin{aligned}
&[\Omega_i,t_j] + [t_i,\Omega_j] = \left[t_{[i},\Omega_{j]}\right]  = f^k{}_{ij}\Omega_k + \bar\partial\Omega_{ij}\\
&[\Omega_j,\Omega_j] = 0.
\end{aligned}
\end{equation}
In particular, $[\xi_N,\Omega_i]=0$, in such a way that the generators $g_i$ still satisfies the lie algebra commutation relations of \eqref{eq:ap:comm0}, but only on the $\bar\partial_N$-cohomology:
\begin{equation}\label{eq:ap:CommutatorAlgebra}
\left[g_i, g_j\right] = f^k{}_{ij}g_k + \bar\partial_N\Omega_{ij}.
\end{equation}

Going further, we will compute the commutation relation of $t_i$ with $\Omega_{ij}$. We will see the existence of a field $\Omega_{ijk}$ such that:
\begin{equation}\label{eq:ap:CohomologicalCommutatorII}
\left[t_{[i},\Omega_{jk]}\right] = -f^l{}_{[ij}\Omega_{k]l} + \bar\partial\Omega_{ijk}.
\end{equation}

We will compute the forms of the fields $\Omega_{ij}$ and $\Omega_{ijk}$. In terms of the index notation used in the text:
\begin{equation}
\Omega_{ij}=\left\{\Omega^{IJ}{}_{KL},\ \Omega^{IA}{}_{JB},\ \Omega^{AB}{}_{CD},\ \Omega^{IA}{}_{JK},\ \Omega^{IK}{}_{JB},\ \Omega^{AB}{}_{JC},\ \Omega^{IA}{}_{CD}\right\}
\end{equation}
\begin{equation}
\begin{aligned}
\Omega_{ijk}=\Big\{&\Omega^{IJM}{}_{KLN},\ \Omega^{IJA}{}_{KLB},\ \Omega^{IJA}{}_{KLN},\ \Omega^{IJM}{}_{KLB},\\
&\ \ \ \ \Omega^{ABI}{}_{CDJ},\ \Omega^{ABE}{}_{CDF},\ \Omega^{ABE}{}_{CDJ},\ \Omega^{ABI}{}_{CDF},\\
&\ \ \ \ \ \ \ \ \Omega^{AIK}{}_{BJD},\ \Omega^{AIC}{}_{BJL},\ \cdots\Big\}
\end{aligned}
\end{equation}
There are more fields of the form $\Omega_{ijk}$, but we only wrote the relevant ones used in this paper.

\medskip
\subsection{Closure of the algebra}

The generators of the $\frak{psl}(4|4,\mathbb{C})$ global symmetry algebra are given by:
\begin{equation}
g_i = \ \left\{\   G^I{}_J,\ \  G^A{}_B,\ \  G^A{}_J,\ \  G^I{}_B \ \right\},
\end{equation}
which is a sum of two terms, $t_i$ and $\Omega_i$:
\begin{equation}\label{eq:ap:GenCorrected}
\begin{aligned}
& G^I{}_J = T^I{}_J + \Omega^I{}_J,\\
& G^A{}_B = T^A{}_B + \Omega^A{}_B,\\
& G^A{}_J = T^A{}_J + \Omega^A{}_J,\\
& G^I{}_B = T^I{}_B + \Omega^I{}_B.
\end{aligned}
\end{equation}
The explicit form of these generators in our context is:
\begin{equation}
\begin{aligned}
&T^I{}_J = \eta^I W_J - \frac{1}{4}\delta^I_J\eta^K W_K,\ \ \ \ \Omega^I{}_J = \frac{N}{2}\frac{\epsilon_{JKLM}\bar W^I\bar W^K\bar e^L \bar e^M}{||W||^4}\frac{\epsilon^{ABCD}A_A\varepsilon_B\varepsilon_C\varepsilon_D}{A\cdot Z},\\
&T^A{}_B = Z^A\varepsilon_B - \frac{1}{4}\delta^A_BZ^C\varepsilon_C,\ \ \ \ \Omega^A{}_B =  \frac{N}{2}\frac{\epsilon_{IJKL}\bar W^I\bar e^J\bar e^K \eta^L}{||W||^2}\frac{\epsilon^{ACDE}A_BA_C\varepsilon_D\varepsilon_E}{(A\cdot Z)^2},\\
&T^I{}_A = \eta^I\varepsilon_A,\ \ \ \ \ \ \ \ \ \ \ \ \ \ \ \ \ \ \ \ \ \ \ \Omega^I{}_A = \frac{N}{2}\frac{\epsilon_{JKLM}\bar W^I\bar W^J\bar e^K\bar e^L \eta^M}{||W||^4}\frac{\epsilon^{BCDE}A_AA_B\varepsilon_C\varepsilon_D\varepsilon_E}{(A\cdot Z)^2},\\
&T^A{}_I = Z^AW_I,\ \ \ \ \ \ \ \ \ \ \ \ \ \ \ \ \ \ \ \ \ \Omega^A{}_I = -\frac{N}{2}\frac{\epsilon_{IJKL}\bar W^J\bar e^K\bar e^L}{||W||^2}\frac{\epsilon^{ABCD}A_B\varepsilon_C\varepsilon_D}{A\cdot Z},
\end{aligned}
\end{equation}
where we have introduced a basis of projective $(0,1)$-forms on the fibers of $\mathcal{O}(-1)^{\oplus 4}$,
\begin{equation}
\bar{e}^I := \partial^I\bar{\partial}\log||W||^2 = \bar{\partial}\biggl(\frac{\bar{W}^I}{||W||^2}\biggr) = \frac{d\bar{W}^I}{||W||^2} - \frac{\bar{W}^IW_Jd\bar{W}^J}{||W||^4}.
\end{equation}

In this appendix, we will check that the generators \eqref{eq:ap:GenCorrected} still generates the $\mathfrak{psl}(4|4,\mathbb{C})$ algebra. For this purpose, we compute the Schouten bracket of the generators, and check that it gives the desired algebra. The commutation relation of the undeformed generators are:
\begin{equation}
\begin{aligned}
&[T^I{}_J, T^K{}_L] = \delta^I_L T^K{}_J - \delta^K_J T^I{}_L,\\
&[T^A{}_B, T^C{}_D] = \delta^C_B T^A{}_D - \delta^A_D T^C{}_B,\\
&[T^I{}_J, T^K{}_A] = - \delta^K_J T^I{}_A + \frac{1}{4} \delta^I_J T^K{}_A,\\
&[T^I{}_J, T^A{}_K] = \delta^I_K T^A{}_J - \frac{1}{4} \delta^I_J T^A{}_K,\\
&[T^A{}_B, T^I{}_C] = - \delta^A_C T^I{}_B + \frac{1}{4} \delta^A_B T^I{}_C,\\
&[T^A{}_B, T^C{}_I] = \delta^C_B T^A{}_I - \frac{1}{4} \delta^A_B T^C{}_I\\
&[T^I{}_A, T^B{}_J] = \delta_A^B T^I{}_J - \delta^I_JT^B{}_A
\end{aligned}
\end{equation}
The other commutators are all zero. After the correction \eqref{eq:ap:GenCorrected}, these commutators relations are still valid but only on the cohomology, as written in equation \eqref{eq:ap:CommutatorAlgebra}. The explicit for of the fields $\Omega_{ij}$ are:
\begin{equation}
\begin{aligned}
&\Omega^{IK}{}_{JL} = N \epsilon_{JLNP}\frac{\bar W^I\bar W^K\bar W^N \bar e^P}{||W||^6}\frac{\epsilon^{ABCD}A_A\varepsilon_B\varepsilon_C\varepsilon_D}{A\cdot Z}\\
&\Omega^{AC}{}_{BD} = -N\frac{\epsilon_{JKLM}\bar W^J\bar e^K\eta^L \eta^M}{||W||^2}\frac{\epsilon^{CAFE}A_BA_DA_F\varepsilon_E}{(A\cdot Z)^3}\\
&\Omega^{IA}{}_{JB} = N \frac{\epsilon_{JLMN}\bar W^I\bar W^L\bar e^M\eta^N}{||W||^4}\frac{\epsilon^{ACDE}A_BA_C\varepsilon_D\varepsilon_E}{(A\cdot Z)^2},\\
&\Omega^{IK}{}_{JA} = N\frac{\epsilon_{JLMN}\bar W^I\bar W^K\bar W^L\bar e^M \eta^N}{||W||^6}\frac{\epsilon^{BCDE}A_AA_B\varepsilon_C\varepsilon_D\varepsilon_E}{(A\cdot Z)^2},\\
&\Omega^{IA}{}_{JK} = - N\frac{\epsilon_{JKMN}\bar W^I\bar W^M\bar e^N}{||W||^4}\frac{\epsilon^{ABCD}A_B\varepsilon_C\varepsilon_D}{A\cdot Z},\\
&\Omega^{AI}{}_{BC} =  N\frac{\epsilon_{JKLM}\bar W^I\bar W^J\bar e^K\eta^L\eta^M}{||W||^4}\frac{\epsilon^{ADEF}A_BA_CA_D\varepsilon_E\varepsilon_F}{(A\cdot Z)^3},\\
&\Omega^{AC}{}_{BI} = N\frac{\epsilon_{IJKL}\bar W^J\bar e^K\eta^L}{||W||^2}\frac{\epsilon^{ACDE}A_BA_D\varepsilon_E}{(A\cdot Z)^2},\\
&\Omega^{IJ}{}_{AB} = N\frac{\epsilon_{KLMN}\bar W^I\bar W^J\bar W^K\bar e^L\eta^M \eta^N}{||W||^6}\frac{\epsilon^{CDEF}A_AA_BA_C\varepsilon_D\varepsilon_E\varepsilon_F}{(A\cdot Z)^3},\\
&\Omega^{AB}{}_{IJ} = N\frac{\epsilon_{IJKL}\bar W^K\bar e^L}{||W||^2}\frac{\epsilon^{ABCD}A_C\varepsilon_D}{A\cdot Z}.
\end{aligned}
\end{equation}

In what follows, we will show this explicitly. We will compute the Schouten bracket for the first two cases above, and just write the form of the fields for the rest.

\paragraph{R-charge with R-charge. }
Let us check the closure of the algebra for the $R$-charge generators:
\begin{equation}\label{eq:ap:CommutatorsRcharge}
\begin{aligned}
&[T^I{}_J, T^K{}_L] = [T^I{}_J, T^K{}_L] + [T^I{}_J, \Omega^K{}_L] + [\Omega^I{}_J, T^K{}_L] + [\Omega^I{}_J, \Omega^K{}_L]
\end{aligned}
\end{equation}
The first term is the commutation relation of the undeformed generators:
\begin{equation}
[T^I{}_J, T^K{}_L] = \delta^I_L T^K{}_J - \delta^K_J T^I{}_L.
\end{equation}
To evaluate the second and third terms, we notice:
\begin{equation}
[\eta^IW_J,\Omega^K{}_L] = \frac{N}{2}\frac{\epsilon_{LMNP}\bar W^K \bar W^M\bar e^N \bar e^P}{||W||^4}\left(-4\frac{\bar W^IW_J}{||W||^2}\right) = \Omega^K{}_L\left(-4\frac{\bar W^IW_J}{||W||^2}\right),
\end{equation}
and therefore:
\begin{equation}
[T^I{}_J,\Omega^K{}_L]  = \Omega^K{}_L\left(\delta^I_J-4\frac{\bar W^IW_J}{||W||^2}\right),
\end{equation}
The second and third terms in \eqref{eq:ap:CommutatorsRcharge} are then:
\begin{equation}
[T^I{}_J, \Omega^K{}_L] - [T^K{}_L,\Omega^I{}_J] = \delta^I_J \Omega^K{}_L  - \delta^K_L \Omega^I{}_J - 4\left(\frac{\bar W^IW_J\Omega^K{}_L}{||W||^2}  - \frac{\bar W^KW_L\Omega^I{}_J}{||W||^2}\right).
\end{equation}
Using the relation $\delta^I_{[J}\epsilon_{KLMN]}=0$, we get:
\begin{equation}
\begin{aligned}
&\delta^I_J \Omega^K{}_L  - \delta^K_L \Omega^I{}_J = \delta^I_L \Omega^K{}_J  - \delta^K_J \Omega^I{}_L\\
& +\left(- 2 \frac{\epsilon_{JLNP}\bar W^I\bar W^K\bar e^N \bar e^P}{||W||^4} + 2 \frac{\epsilon_{JLNP}\bar W^I\bar e^K\bar W^N \bar e^P}{||W||^4} + 2 \frac{\epsilon_{JLNP}\bar e^I\bar W^K\bar W^N \bar e^P}{||W||^4}\right)F,
\end{aligned}
\end{equation}
where $F=\frac{N}{2}\frac{\epsilon^{ABCD}A_A\varepsilon_B\varepsilon_C\varepsilon_D}{A\cdot Z}$. Now, writing explicitly $W_{[I}\epsilon_{JKLM]}$:
\begin{equation}
\begin{aligned}
&\frac{\bar W^IW_J\Omega^K{}_L}{||W||^2}  - \frac{\bar W^KW_L\Omega^I{}_J}{||W||^2}\\
=&\ \frac{\bar W^I\bar W^K}{||W||^2}\left(W_J\epsilon_{LMNP} - W_L\epsilon_{JMNP}\right)\frac{\bar W^M\bar e^N\bar e^P}{||W||^4}F\\
=& - \frac{\epsilon_{JLNP}\bar W^I\bar W^K\bar e^N \bar e^P}{||W||^4}F
\end{aligned}
\end{equation}
All together:
\begin{equation}
\begin{aligned}
&[T^I{}_J, \Omega^K{}_L] - [T^K{}_L,\Omega^I{}_J] = \delta^I_L \Omega^K{}_J  - \delta^K_J \Omega^I{}_L\\
& +\left(2 \frac{\epsilon_{JLNP}\bar W^I\bar W^K\bar e^N \bar e^P}{||W||^4} + 2 \frac{\epsilon_{JLNP}\bar W^I\bar e^K\bar W^N \bar e^P}{||W||^4} + 2 \frac{\epsilon_{JLNP}\bar e^I\bar W^K\bar W^N \bar e^P}{||W||^4}\right)F\\
&= \delta^I_L \Omega^K{}_J  - \delta^K_J \Omega^I{}_L + \bar\partial\left(2\frac{\epsilon_{JLNP}\bar W^I\bar W^K\bar W^N \bar e^P}{||W||^6}F\right).
\end{aligned}
\end{equation}
We therefore conclude that the algebra of the $R$-charge closes on the cohomology:
\begin{equation}
[G\indices{^I_J}, G\indices{^K_L}] = \delta\indices{^I_L}G\indices{^K_J} - \delta\indices{^K_J}G\indices{^I_L} + \bar\partial_N\left(\Omega^{IK}{}_{JL}\right),
\end{equation}
with:
\begin{equation}
\Omega^{IK}{}_{JL} = N \epsilon_{JLNP}\frac{\bar W^I\bar W^K\bar W^N \bar e^P}{||W||^6}\frac{\epsilon^{ABCD}A_A\varepsilon_B\varepsilon_C\varepsilon_D}{A\cdot Z}
\end{equation}

\paragraph{Conformal charge with Conformal charge. }

Let us now check the closure of the conformal generators:
\begin{equation}
[T^A{}_B,T^C{}_D] = [ T^A{}_B, T^C{}_D] + [ T^A{}_B, \Omega^C{}_D] + [ \Omega^A{}_B, T^C{}_D] + [ \Omega^A{}_B, \Omega^C{}_D]
\end{equation}
Again, the first term is the commutation relation of the undeformed generators:
\begin{equation}
[T^A{}_B, T^C{}_D] = \delta^C_B T^A{}_D - \delta^A_D T^C{}_B,
\end{equation}
For the second and third terms, we have:
\begin{equation}
\begin{aligned}
&[Z^A\varepsilon_B,\Omega^C{}_D] = N\frac{\epsilon_{IJKL}\bar W^I\bar e^J\bar e^K\eta^L}{||W||^2}\left(\frac{Z^AA_B}{A\cdot Z}\frac{\epsilon^{CEFG}A_DA_E\varepsilon_F\varepsilon_G}{(A\cdot Z)^2} + \frac{\epsilon^{CFEA}A_DA_F\varepsilon_E\varepsilon_B}{(A\cdot Z)^2}\right)
\end{aligned}
\end{equation}
It therefore follows that:
\begin{equation}
[T^A{}_B,\Omega^C{}_D] = \Omega^C{}_D\left(-2\frac{Z^AA_B}{A\cdot Z} + \delta^A_B\right)- 2 H \frac{\epsilon^{CAFE}A_DA_F\varepsilon_E\varepsilon_B}{(A\cdot Z)^2},
\end{equation}
where $H = \frac{N}{2}\frac{\epsilon_{IJKL}\bar W^I\bar e^J\bar e^K\eta^L}{||W||^2}$. It then follows that the middle terms are of the form:
\begin{equation}
\begin{aligned}
&[ T^A{}_B, \Omega^C{}_D ] - [ T^C{}_D, \Omega^A{}_B ]  = \delta^A_B\Omega^C{}_D - \delta^C_D\Omega^A{}_B\\
& -2\frac{Z^AA_B}{A\cdot Z}\Omega^C{}_D +  2\frac{Z^CA_D}{A\cdot Z}\Omega^A{}_B - 2H\frac{\epsilon^{CAFE}A_DA_F\varepsilon_E\varepsilon_B}{(A\cdot Z)^2} - 2H\frac{\epsilon^{CAFE}A_BA_F\varepsilon_E\varepsilon_D}{(A\cdot Z)^2}
\end{aligned}
\end{equation}
Using the identity $\delta^{[A}_B\epsilon^{CEFG]}=0$, we get:
\begin{equation}
\begin{aligned}
&\delta^A_B\Omega^C{}_D - \delta^C_D\Omega^A{}_B = \delta^C_B\Omega^A{}_D - \delta^A_D\Omega^C{}_B\\
&+2H\frac{\epsilon^{CAFE}A_BA_D\varepsilon_F\varepsilon_E}{(A\cdot Z)^2} + 2H\frac{\epsilon^{CAFE}A_DA_F\varepsilon_E\varepsilon_B}{(A\cdot Z)^2} + 2H\frac{\epsilon^{CAFE}A_BA_F\varepsilon_E\varepsilon_D}{(A\cdot Z)^2}.
\end{aligned}
\end{equation}
and:
\begin{equation}
\begin{aligned}
& -2\frac{Z^AA_B}{A\cdot Z}\Omega^C{}_D +  2\frac{Z^CA_D}{A\cdot Z}\Omega^A{}_B = -2H\frac{\epsilon^{CAFE}A_BA_D\varepsilon_F\varepsilon_E}{(A\cdot Z)^2} + 4H(Z\cdot \varepsilon)\frac{\epsilon^{CAFE}A_BA_DA_F\varepsilon_E}{(A\cdot Z)^3}
\end{aligned}
\end{equation}
All together:
\begin{equation}
[ T^A{}_B, \Omega^C{}_D ] - [ T^C{}_D, \Omega^A{}_B ]  = \delta^C_B\Omega^A{}_D - \delta^A_D\Omega^C{}_B + 4HZ\cdot \varepsilon\frac{\epsilon^{CAFE}A_BA_DA_F\varepsilon_E}{(A\cdot Z)^3}
\end{equation}
We now notice that the last term above is $\bar\partial_N$-exact. To check this, we note:
\begin{equation}
\begin{aligned}
HZ\cdot \varepsilon & = \frac{N}{2}\frac{W_M\epsilon_{IJKL}\bar W^I\bar e^J\bar e^K\eta^L \eta^M}{||W||^2}\\
& = -\frac{N}{4}\epsilon_{JKLM}\bar e^J\bar e^K\eta^L \eta^M = \bar\partial\left(-\frac{N}{4}\frac{\epsilon_{JKLM}\bar W^J\bar e^K\eta^L \eta^M}{||W||^2}\right)
\end{aligned}
\end{equation}
where in the first line we used the relation $Z^A\varepsilon_A = \eta^IW_I$, while going to the second line we use the relation $W_{[M}\epsilon_{IJKL]}=0$, together with $W_I\bar e^I=0$. Therefore:
\begin{equation}
\begin{split}
    [ T^A{}_B, \Omega^C{}_D ] - [ T^C{}_D, \Omega^A{}_B ]  &= \delta^C_B\Omega^A{}_D - \delta^A_D\Omega^C{}_B\\ &+ \bar\partial_N\left(-N\frac{\epsilon_{JKLM}\bar W^J\bar e^K\eta^L \eta^M}{||W||^2}\frac{\epsilon^{CAFE}A_BA_DA_F\varepsilon_E}{(A\cdot Z)^3}\right)
\end{split}
\end{equation}

We then see that for the conformal generators, we have:
\begin{equation}
[G^A{}_B,G^C{}_D] = \delta^C_B G^A{}_D - \delta^A_D G^C{}_B + \bar\partial_N\left(\Omega^{AC}{}_{BD}\right),
\end{equation}
where:
\begin{equation}
\Omega^{AC}{}_{BD} = -N\frac{\epsilon_{JKLM}\bar W^J\bar e^K\eta^L \eta^M}{||W||^2}\frac{\epsilon^{CAFE}A_BA_DA_F\varepsilon_E}{(A\cdot Z)^3}
\end{equation}

\paragraph{R-charge with Conformal charge. }

\begin{equation}
[G^A{}_B, G^I{}_J] = \bar\partial_N\left(\Omega^{IA}{}_{JB}\right),
\end{equation}
where:
\begin{equation}
\Omega^{IA}{}_{JB} = N \frac{\epsilon_{JLMN}\bar W^I\bar W^L\bar e^M\eta^N}{||W||^4}\frac{\epsilon^{ACDE}A_BA_C\varepsilon_D\varepsilon_E}{(A\cdot Z)^2}
\end{equation}

\paragraph{R-charge with Supercharge. }

Here, we mean supercharge generators the generators that are off-diagonal. These elements generates the supersymmetry and the supercharge. The commutation relation is:
\begin{equation}
\begin{aligned}
&[G^I{}_J, G^K{}_A] = - \delta^K_J G^I{}_A + \frac{1}{4} \delta^I_J G^K{}_A + \bar\partial_N\left(\Omega^{IK}{}_{JA}\right),\\
&[G^I{}_J, G^A{}_K] = \delta^I_K G^A{}_J - \frac{1}{4} \delta^I_J G^A{}_K + \bar\partial_N\left(\Omega^{IA}{}_{JK}\right),
\end{aligned}
\end{equation}
with:
\begin{equation}
\begin{aligned}
&\Omega^{IK}{}_{JA} = N\frac{\epsilon_{JLMN}\bar W^I\bar W^K\bar W^L\bar e^M \eta^N}{||W||^6}\frac{\epsilon^{BCDE}A_AA_B\varepsilon_C\varepsilon_D\varepsilon_E}{(A\cdot Z)^2},\\
&\Omega^{IA}{}_{JK} = - N\frac{\epsilon_{JKMN}\bar W^I\bar W^M\bar e^N}{||W||^4}\frac{\epsilon^{ABCD}A_B\varepsilon_C\varepsilon_D}{A\cdot Z}.
\end{aligned}
\end{equation}

\paragraph{Conformal charge with Supercharge. }

\begin{equation}
\begin{aligned}
&[G^A{}_B, G^I{}_C] = - \delta^A_C G^I{}_B + \frac{1}{4} \delta^A_B G^I{}_C + \bar\partial_N\left(\Omega^{AI}{}_{BC}\right),\\
&[G^A{}_B, G^C{}_I] = \delta^C_B G^A{}_I - \frac{1}{4} \delta^A_B G^C{}_I + \bar\partial_N\left(\Omega^{AC}{}_{BI}\right)
\end{aligned}
\end{equation}
with:
\begin{equation}
\begin{aligned}
&\Omega^{AI}{}_{BC} =  N\frac{\epsilon_{JKLM}\bar W^I\bar W^J\bar e^K\eta^L\eta^M}{||W||^4}\frac{\epsilon^{ADEF}A_BA_CA_D\varepsilon_E\varepsilon_F}{(A\cdot Z)^3},\\
&\Omega^{AC}{}_{BI} = N\frac{\epsilon_{IJKL}\bar W^J\bar e^K\eta^L}{||W||^2}\frac{\epsilon^{ACDE}A_BA_D\varepsilon_E}{(A\cdot Z)^2}.
\end{aligned}
\end{equation}

\paragraph{Supercharge with Supercharge. }\label{ap:CYBE}

\begin{equation}
\begin{aligned}
&[G^I{}_A, G^J{}_B] = \bar\partial_N\left(\Omega^{IJ}{}_{AB}\right)\\
&[G^A{}_I, G^B{}_J] = \bar\partial_N\left(\Omega^{AB}{}_{IJ}\right) \\
&[G^I{}_A, G^B{}_J] = \delta_A^B G^I{}_J - \delta^I_JG^B{}_A + \bar\partial_N\left(\Omega^{IB}{}_{AJ}\right)\\
\end{aligned}
\end{equation}
with:
\begin{equation}
\begin{aligned}
&\Omega^{IJ}{}_{AB} = N\frac{\epsilon_{KLMN}\bar W^I\bar W^J\bar W^K\bar e^L\eta^M \eta^N}{||W||^6}\frac{\epsilon^{CDEF}A_AA_BA_C\varepsilon_D\varepsilon_E\varepsilon_F}{(A\cdot Z)^3},\\
&\Omega^{AB}{}_{IJ} = N\frac{\epsilon_{IJKL}\bar W^K\bar e^L}{||W||^2}\frac{\epsilon^{ABCD}A_C\varepsilon_D}{A\cdot Z},\\
&\Omega^{IB}{}_{AJ} = N\frac{\epsilon_{JKLM}\bar W^I\bar W^K\bar e^L \eta^M}{||W||^4}\frac{\epsilon^{BCDE}A_AA_C\varepsilon_D\varepsilon_E}{(A\cdot Z)^2}.
\end{aligned}
\end{equation}

\medskip
\subsection{Deformation of the algebra}\label{app:AlgebraDeformation}

Back to the equation \eqref{eq:ap:CohomologicalCommutatorII}, the explicit form of the fields $\Omega_{ijk}$ can be computed by brute force, and the result is:
\begin{equation}
\begin{aligned}
&\Omega^{IJM}{}_{KLN} = N\frac{\epsilon_{KLNP}\bar W^I\bar W^J\bar W^M\bar W^P}{||W||^8}\frac{\epsilon^{ABCD}A_A\varepsilon_B\varepsilon_C\varepsilon_D}{A\cdot Z},\\
&\Omega^{IJA}{}_{KLB} = N \epsilon_{KLNP}\frac{\bar W^I\bar W^J\bar W^N \eta^P}{||W||^6}\frac{\epsilon^{ACDF}A_BA_C\varepsilon_D\varepsilon_F}{(A\cdot Z)^2},\\
&\Omega^{IJA}{}_{KLN} = N \epsilon_{KLNP}\frac{\bar W^I\bar W^J\bar W^P}{||W||^6}\frac{\epsilon^{ABCD}A_B\varepsilon_C\varepsilon_D}{A\cdot Z},\\
&\Omega^{IJM}{}_{KLB} = N \epsilon_{KLNP}\frac{\bar W^I\bar W^J \bar W^M\bar W^N \eta^P}{||W||^8}\frac{\epsilon^{CDEF}A_BA_C\varepsilon_D\varepsilon_E\varepsilon_F}{(A\cdot Z)^2},\\
&\Omega^{ABI}{}_{CDJ} = N\frac{\epsilon_{JKLM}\bar W^I \bar W^K \eta^L \eta^M}{||W||^2}\frac{\epsilon^{ABFE}A_CA_DA_F\varepsilon_E}{(A\cdot Z)^3},\\
&\Omega^{ABE}{}_{CDF} = N\frac{\epsilon_{IJKL}\bar W^I\eta^J\eta^K\eta^L}{||W||^2}\frac{\epsilon^{ABEG}A_CA_DA_FA_G}{(A\cdot Z)^4},\\
&\Omega^{ABE}{}_{CDJ} = N\frac{\epsilon_{JKLM}\bar W^K\eta^L \eta^M}{||W||^2}\frac{\epsilon^{ABEF}A_CA_DA_F}{(A\cdot Z)^3},\\
&\Omega^{ABI}{}_{CDF} = N\frac{\epsilon_{JKLM}\bar W^I\bar W^J\eta^K\eta^L \eta^M}{||W||^4}\frac{\epsilon^{ABEG}A_CA_DA_FA_E\varepsilon_G}{(A\cdot Z)^4},\\
&\Omega^{IAK}{}_{JBD} = N \frac{\epsilon_{JLMN}\bar W^I\bar W^K\bar W^L\eta^M\eta^N}{||W||^6}\frac{\epsilon^{ACEF}A_BA_DA_C\varepsilon_E\varepsilon_F}{(A\cdot Z)^3},\\
&\Omega^{IAC}{}_{JBL} = N \frac{\epsilon_{JLMN}\bar W^I\bar W^M\eta^N}{||W||^4}\frac{\epsilon^{ACDE}A_BA_D\varepsilon_E}{(A\cdot Z)^2}
\end{aligned}
\end{equation}

The relations \eqref{eq:ap:CohomologicalCommutatorI} and \eqref{eq:ap:CohomologicalCommutatorII} will now be used to solve the equations \eqref{eq:AddFields} and \eqref{eq:ChargesCorrections}. We first write the bivector fields \eqref{eq:bivector} as:
\begin{equation}\label{eq:ap:bivector}
\gamma_\bullet = V^{ij}t_it_j.
\end{equation}
The Classical Yang-Baxter equation \eqref{eq:CYBE} can written as:
\begin{equation}\label{eq:ap:CYBE}
V^{m[i}f^j{}_{mn}V^{k]n}= V^{mi}f^j{}_{mn}V^{kn} + V^{mj}f^k{}_{mn}V^{in} + V^{mk}f^i{}_{mn}V^{jn} = 0.
\end{equation}
By using the structure constants \eqref{eq:ap:fConf} and \eqref{eq:ap:fR}, the equation above reproduces \eqref{eq:CYBEConformal}, \eqref{eq:CYBERcharge} and \eqref{eq:CYBEMixed}.

This the field $\gamma_\bullet$, satisfying the equation \eqref{eq:ap:CYBE} above, we can solve the equations \eqref{eq:AddFields} for the additional fields $\tilde\alpha_\bullet, \tilde\beta_\bullet, \tilde\gamma_\bullet$. The result is:
\begin{equation}\label{eq:ap:Addfields}
\begin{aligned}
&\tilde\gamma_\bullet = 2V^{ij}t_i\Omega_j,\ \ \ \ \ \tilde\beta_\bullet = V^{ij}V^{kl}t_it_k\Omega_{jl},\ \ \ \ \ \tilde\alpha_\bullet = V^{ij}V^{kl}V^{mn}t_it_kt_m\Omega_{jln},
\end{aligned}
\end{equation}
which can easily be checked by using equations \eqref{eq:ap:CYBE}, \eqref{eq:ap:CohomologicalCommutatorI} and \eqref{eq:ap:CohomologicalCommutatorII}. For instance, the equation for $\tilde\alpha_\bullet$:
\begin{equation}
\begin{aligned}
[\gamma_\bullet,\tilde\beta_\bullet]=&\ \left[V^{ij}t_it_j,V^{kl}V^{mn}t_kt_m\Omega_{ln}\right]\\
=&\ V^{ij}V^{kl}V^{mn}\left(2t_it_k[t_j,t_m]\Omega_{ln}] - t_it_kt_m[t_j,\Omega_{ln}] \right)\\
=&\ V^{ij}V^{kl}V^{mn}\left(2f^p{}_{jm}t_it_kt_p\Omega_{ln} - f^p{}_{jl}t_it_kt_m\Omega_{pn} - t_it_kt_m\bar\partial\Omega_{jln}\right)\\
=&\ -\bar\partial\left(V^{ij}V^{kl}V^{mn} t_it_kt_m\Omega_{jln}\right) +  V^{ij}V^{kl}V^{mn}\left(2f^p{}_{jm}t_it_kt_p\Omega_{ln} - f^p{}_{jl}t_it_kt_m\Omega_{pn}\right)
\end{aligned}
\end{equation}
The last term can be rewritten as:
\begin{equation}
\begin{aligned}
&\ V^{ij}V^{kl}V^{mn}\left(2f^p{}_{jm}t_it_kt_p\Omega_{ln} - f^p{}_{jl}t_it_kt_m\Omega_{pn}\right)\\
= &\ V^{ji}f^p{}_{jm}V^{nm}\left(2t_it_p\Omega_{ln} + t_i\Omega_{pl}t_n\right)V^{kl}t_k\\
= &\ V^{kl}t_k(V^{ji}f^n{}_{jm}V^{pm}+V^{jp}f^i{}_{jm}V^{nm}+V^{jn}f^p{}_{jm}V^{im})t_it_n\Omega_{pl},
\end{aligned}
\end{equation}
which is zero by the Yang-Baxter equation \eqref{eq:ap:CYBE}. It therefore follows that $\bar\partial\tilde\alpha_\bullet + [\gamma_\bullet,\tilde\beta_\bullet]=0$, for $\tilde\alpha_\bullet$ of the form \eqref{eq:ap:Addfields}. We can similarly check the equations for $\tilde\beta_\bullet$ and $\tilde\gamma_\bullet$.

Now, we are ready to give the corrections to the algebra generators $t_i$, due to the deformation \eqref{eq:ap:bivector}. The symmetry the deformation preserves is parametrized by ${\cal T}^i$:
\begin{equation}
{\cal T} = {\cal T}^it_i,
\end{equation}
solving the following equation:
\begin{equation}\label{eq:ap:ConservedCharges}
{\cal T}^iV^{j[k}f^{l]}{}_{ij}=0.
\end{equation}
The residual symmetry of the theory is given by the set of ${\cal T}^i$ satisfying \eqref{eq:ap:ConservedCharges}. The correction to the conserved charge is given by the fields $\Omega_{\cal T}, \tilde{\Omega}_{\cal T}$ and $\tilde{\tilde{\Omega}}_{\cal T}$ satisfying the equations \eqref{eq:ChargesCorrections}. The solution is given by:
\begin{equation}
\Omega_{\cal T} = {\cal T}^i\Omega_i,\ \ \ \tilde{\Omega}_{\cal T} = {\cal T}^iV^{jk}t_j\Omega_{ki},\ \ \ \tilde{\tilde{\Omega}}_{\cal T} = {\cal T}^iV^{jk}V^{lm}t_jt_l\Omega_{kmi}
\end{equation}
Let us check the expression for $\tilde{\Omega}_{\cal T}$:
\begin{equation}
\begin{aligned}
[\gamma_\bullet,\Omega_{\cal T}] + [\tilde\gamma_\bullet,{\cal T}] =\ &{\cal T}^k\Big(\left[V^{ij}t_it_j,\Omega_k\right] +2\left[V^{ij}t_i\Omega_j,t_k\right] \Big),\\
=\ &{\cal T}^k\Big(2t_iV^{ij}\Big(\left[t_j,\Omega_k\right] +\left[\Omega_j,t_k\right]\Big) + 2V^{ij}f^l{}_{ik}t_l\Omega_j \Big)\\
=\ &{\cal T}^k\Big(2t_iV^{ij}\Big( f^l{}_{jk}\Omega_l + \bar\partial\Omega_{jk}\Big) + 2V^{ij}f^l{}_{ik}t_l\Omega_j \Big)\\
=\ & 2{\cal T}^kV^{i[j}f^{l]}{}_{ik}t_l\Omega_j +  \bar\partial\left(2{\cal T}^kV^{ij}t_i\Omega_{jk}\right)\\
=\ &\bar\partial \tilde\Omega_{\cal T}\\
\end{aligned}
\end{equation}
Where we used \eqref{eq:ap:CohomologicalCommutatorI} and the fact that ${\cal T}$ is a residual symmetry via de conservation condition \eqref{eq:ap:ConservedCharges}. We can similarly check the equation for $\tilde{\tilde{\Omega}}_{\cal T}$, by using CYBE \eqref{eq:ap:CYBE}, the conservation condition \eqref{eq:ap:ConservedCharges}, and the relation $\eqref{eq:ap:CohomologicalCommutatorII}$.

\bibliographystyle{JHEP}
\bibliography{refs}

@misc{behan2026singletracebpscohomology4d,
      title={The single-trace BPS cohomology in 4d and 3d}, 
      author={Connor Behan and Davide Gaiotto},
      year={2026},
      eprint={2612.00271},
      archivePrefix={arXiv},
      primaryClass={hep-th},
      url={https://arxiv.org/abs/2612.00271}, 
}

@book{Mason:1991rf,
    author = "Mason, L. J. and Woodhouse, N. M. J.",
    title = "{Integrability, selfduality, and twistor theory}",
    year = "1991"
}

@article{Budzik:2026vqe,
    author = "Budzik, Kasia and Sharma, Atul",
    title = "{Thermal Giant Graviton Expansion}",
    eprint = "2610.18987",
    archivePrefix = "arXiv",
    primaryClass = "hep-th",
    month = "10",
    year = "2026"
}

@article{CATTANEO2007521,
title = {Relative formality theorem and quantisation of coisotropic submanifolds},
journal = {Advances in Mathematics},
volume = {208},
number = {2},
pages = {521-548},
year = {2007},
issn = {0001-8708},
doi = {https://doi.org/10.1016/j.aim.2006.03.010},
url = {https://www.sciencedirect.com/science/article/pii/S0001870806000910},
author = {Alberto S. Cattaneo and Giovanni Felder},
}

@article{Ooguri:1996ck,
    author = "Ooguri, Hirosi and Oz, Yaron and Yin, Zheng",
    title = "{D-branes on Calabi-Yau spaces and their mirrors}",
    eprint = "hep-th/9606112",
    archivePrefix = "arXiv",
    reportNumber = "LBL-38974, UCB-PTH-96-26, WIS-96-24-PH",
    doi = "10.1016/0550-3213(96)00379-3",
    journal = "Nucl. Phys. B",
    volume = "477",
    pages = "407--430",
    year = "1996"
}

@article{Bershadsky:1995qy,
    author = "Bershadsky, M. and Vafa, C. and Sadov, V.",
    title = "{D-branes and topological field theories}",
    eprint = "hep-th/9511222",
    archivePrefix = "arXiv",
    reportNumber = "HUTP-95-A047, IASSNS-HEP-95-105",
    doi = "10.1016/0550-3213(96)00026-0",
    journal = "Nucl. Phys. B",
    volume = "463",
    pages = "420--434",
    year = "1996"
}

@article{Witten:1985cc,
    author = "Witten, Edward",
    title = "{Noncommutative Geometry and String Field Theory}",
    reportNumber = "Print-86-0083 (PRINCETON)",
    doi = "10.1016/0550-3213(86)90155-0",
    journal = "Nucl. Phys. B",
    volume = "268",
    pages = "253--294",
    year = "1986"
}

@book{Hori:2003ic,
    author = "Hori, K. and Katz, S. and Klemm, A. and Pandharipande, R. and Thomas, R. and Vafa, C. and Vakil, R. and Zaslow, E.",
    title = "{Mirror symmetry}",
    publisher = "AMS",
    address = "Providence, USA",
    series = "Clay mathematics monographs",
    volume = "1",
    year = "2003"
}

@article{Costello:2012cy,
    author = "Costello, Kevin J. and Li, Si",
    title = "{Quantum BCOV theory on Calabi-Yau manifolds and the higher genus B-model}",
    eprint = "1201.4501",
    archivePrefix = "arXiv",
    primaryClass = "math.QA",
    month = "1",
    year = "2012"
}

@article{Bershadsky:1993cx,
    author = "Bershadsky, M. and Cecotti, S. and Ooguri, H. and Vafa, C.",
    title = "{Kodaira-Spencer theory of gravity and exact results for quantum string amplitudes}",
    eprint = "hep-th/9309140",
    archivePrefix = "arXiv",
    reportNumber = "HUTP-93-A025, RIMS-946, SISSA-142-93-EP",
    doi = "10.1007/BF02099774",
    journal = "Commun. Math. Phys.",
    volume = "165",
    pages = "311--428",
    year = "1994"
}

@article{Kulaxizi,
    author = "Kulaxizi, Manuela and Zoubos, Konstantinos",
    title = "{Marginal deformations of N=4 SYM from open/closed twistor strings}",
    eprint = "hep-th/0410122",
    archivePrefix = "arXiv",
    reportNumber = "YITP-SB-04-54",
    doi = "10.1016/j.nuclphysb.2006.01.018",
    journal = "Nucl. Phys. B",
    volume = "738",
    pages = "317--349",
    year = "2006"
}

@article{ChiralHolography,
    author = "Sharma, Atul and Skinner, David",
    title = "{Chiral holography}",
    eprint = "2512.04152",
    archivePrefix = "arXiv",
    primaryClass = "hep-th",
    month = "12",
    year = "2025"
}

@article{Costello,
    author = "Costello, Kevin and Gaiotto, Davide",
    title = "{Twisted holography}",
    eprint = "1812.09257",
    archivePrefix = "arXiv",
    primaryClass = "hep-th",
    doi = "10.1007/JHEP01(2025)087",
    journal = "JHEP",
    volume = "01",
    pages = "087",
    year = "2025"
}

@article{Meier,
    author = "Meier, Tim and Viana, Eggon",
    title = "{Twisting twistor space}",
    eprint = "2601.19983",
    archivePrefix = "arXiv",
    primaryClass = "hep-th",
    doi = "10.1007/JHEP10(2026)130",
    journal = "JHEP",
    volume = "10",
    pages = "130",
    year = "2026"
}

@article{Viana:2024jxy,
    author = "Viana, Eggon",
    title = "{Beta-deformation in twistor-string theory}",
    eprint = "2411.19452",
    archivePrefix = "arXiv",
    primaryClass = "hep-th",
    doi = "10.1007/JHEP06(2025)063",
    journal = "JHEP",
    volume = "06",
    pages = "063",
    year = "2025"
}

@article{Adamo,
    author = "Adamo, Tim and Jaitly, Sumer",
    title = "{Twistor fishnets}",
    eprint = "1908.11220",
    archivePrefix = "arXiv",
    primaryClass = "hep-th",
    reportNumber = "IMPERIAL-TP-TA-2019-03",
    doi = "10.1088/1751-8121/ab5f88",
    journal = "J. Phys. A",
    volume = "53",
    number = "5",
    pages = "055401",
    year = "2020"
}

@article{Lunin,
    author = "Lunin, Oleg and Maldacena, Juan Martin",
    title = "{Deforming field theories with U(1) x U(1) global symmetry and their gravity duals}",
    eprint = "hep-th/0502086",
    archivePrefix = "arXiv",
    doi = "10.1088/1126-6708/2005/05/033",
    journal = "JHEP",
    volume = "05",
    pages = "033",
    year = "2005"
}

@article{Leigh,
    author = "Leigh, Robert G. and Strassler, Matthew J.",
    title = "{Exactly marginal operators and duality in four-dimensional N=1 supersymmetric gauge theory}",
    eprint = "hep-th/9503121",
    archivePrefix = "arXiv",
    reportNumber = "RU-95-2",
    doi = "10.1016/0550-3213(95)00261-P",
    journal = "Nucl. Phys. B",
    volume = "447",
    pages = "95--136",
    year = "1995"
}

@article{Fokken,
    author = "Fokken, Jan and Sieg, Christoph and Wilhelm, Matthias",
    title = "{Non-conformality of ${{\gamma }_{i}}$-deformed N = 4 SYM theory}",
    eprint = "1308.4420",
    archivePrefix = "arXiv",
    primaryClass = "hep-th",
    reportNumber = "HU-MATH-2013-15, HU-EP-13-40",
    doi = "10.1088/1751-8113/47/45/455401",
    journal = "J. Phys. A",
    volume = "47",
    pages = "455401",
    year = "2014"
}

@article{Frolov:2005dj,
    author = "Frolov, Sergey",
    title = "{Lax pair for strings in Lunin-Maldacena background}",
    eprint = "hep-th/0503201",
    archivePrefix = "arXiv",
    doi = "10.1088/1126-6708/2005/05/069",
    journal = "JHEP",
    volume = "05",
    pages = "069",
    year = "2005"
}

@article{Matsumoto:2014gwa,
    author = "Matsumoto, Takuya and Yoshida, Kentaroh",
    title = "{Integrability of classical strings dual for noncommutative gauge theories}",
    eprint = "1404.3657",
    archivePrefix = "arXiv",
    primaryClass = "hep-th",
    reportNumber = "KUNS-2489, ITP-UU-14-13, SPIN-14-13",
    doi = "10.1007/JHEP06(2014)163",
    journal = "JHEP",
    volume = "06",
    pages = "163",
    year = "2014"
}

@article{Hashimoto:1999ut,
    author = "Hashimoto, Akikazu and Itzhaki, N.",
    title = "{Noncommutative Yang-Mills and the AdS / CFT correspondence}",
    eprint = "hep-th/9907166",
    archivePrefix = "arXiv",
    reportNumber = "NSF-ITP-99-085",
    doi = "10.1016/S0370-2693(99)01037-0",
    journal = "Phys. Lett. B",
    volume = "465",
    pages = "142--147",
    year = "1999"
}

@article{Maldacena:1999mh,
    author = "Maldacena, Juan Martin and Russo, Jorge G.",
    title = "{Large N limit of noncommutative gauge theories}",
    eprint = "hep-th/9908134",
    archivePrefix = "arXiv",
    reportNumber = "HUTP-99-A046",
    doi = "10.1088/1126-6708/1999/09/025",
    journal = "JHEP",
    volume = "09",
    pages = "025",
    year = "1999"
}

@article{Meier:2023lku,
    author = "Meier, Tim and van Tongeren, Stijn J.",
    title = "{Gauge theory on twist-noncommutative spaces}",
    eprint = "2305.15470",
    archivePrefix = "arXiv",
    primaryClass = "hep-th",
    reportNumber = "HU-EP-23/11-RTG",
    doi = "10.1007/JHEP12(2023)045",
    journal = "JHEP",
    volume = "12",
    pages = "045",
    year = "2023"
}

@article{Meier:2023kzt,
    author = "Meier, Tim and van Tongeren, Stijn J.",
    title = "{Quadratic Twist-Noncommutative Gauge Theory}",
    eprint = "2301.08757",
    archivePrefix = "arXiv",
    primaryClass = "hep-th",
    reportNumber = "HU-EP-23/03-RTG",
    doi = "10.1103/PhysRevLett.131.121603",
    journal = "Phys. Rev. Lett.",
    volume = "131",
    number = "12",
    pages = "121603",
    year = "2023"
}

@article{vanTongeren:2015uha,
    author = "van Tongeren, Stijn J.",
    title = "{Yang{\textendash}Baxter deformations, AdS/CFT, and twist-noncommutative gauge theory}",
    eprint = "1506.01023",
    archivePrefix = "arXiv",
    primaryClass = "hep-th",
    reportNumber = "HU-EP-15-27, HU-MATH-15-08",
    doi = "10.1016/j.nuclphysb.2016.01.012",
    journal = "Nucl. Phys. B",
    volume = "904",
    pages = "148--175",
    year = "2016"
}

@article{Hoare:2016hwh,
    author = "Hoare, Ben and van Tongeren, Stijn J.",
    title = "{On jordanian deformations of AdS$_5$ and supergravity}",
    eprint = "1605.03554",
    archivePrefix = "arXiv",
    primaryClass = "hep-th",
    reportNumber = "HU-EP-16-15, HU-MATH-16-10",
    doi = "10.1088/1751-8113/49/43/434006",
    journal = "J. Phys. A",
    volume = "49",
    number = "43",
    pages = "434006",
    year = "2016"
}

@article{Bergman:2001rw,
    author = "Bergman, Aaron and Dasgupta, Keshav and Ganor, Ori J. and Karczmarek, Joanna L. and Rajesh, Govindan",
    title = "{Nonlocal field theories and their gravity duals}",
    eprint = "hep-th/0103090",
    archivePrefix = "arXiv",
    reportNumber = "PUPT-1979",
    doi = "10.1103/PhysRevD.65.066005",
    journal = "Phys. Rev. D",
    volume = "65",
    pages = "066005",
    year = "2002"
}

@article{Imeroni:2008cr,
    author = "Imeroni, Emiliano",
    title = "{On deformed gauge theories and their string/M-theory duals}",
    eprint = "0808.1271",
    archivePrefix = "arXiv",
    primaryClass = "hep-th",
    doi = "10.1088/1126-6708/2008/10/026",
    journal = "JHEP",
    volume = "10",
    pages = "026",
    year = "2008"
}

@article{Matsumoto:2015uja,
    author = "Matsumoto, Takuya and Yoshida, Kentaroh",
    title = {{Schr{\"o}dinger geometries arising from Yang-Baxter deformations}},
    eprint = "1502.00740",
    archivePrefix = "arXiv",
    primaryClass = "hep-th",
    reportNumber = "KUNS-2543",
    doi = "10.1007/JHEP04(2015)180",
    journal = "JHEP",
    volume = "04",
    pages = "180",
    year = "2015"
}

@article{vanTongeren:2015soa,
    author = "van Tongeren, Stijn J.",
    title = "{On classical Yang-Baxter based deformations of the AdS$_{5}$ {\texttimes} S$^{5}$ superstring}",
    eprint = "1504.05516",
    archivePrefix = "arXiv",
    primaryClass = "hep-th",
    reportNumber = "HU-EP-15-18, HU-MATH-15-05",
    doi = "10.1007/JHEP06(2015)048",
    journal = "JHEP",
    volume = "06",
    pages = "048",
    year = "2015"
}

@article{Pestun:2006rj,
    author = "Pestun, Vasily",
    title = "{Topological strings in generalized complex space}",
    eprint = "hep-th/0603145",
    archivePrefix = "arXiv",
    reportNumber = "PUTP-2188, ITEP-TH-104-05",
    doi = "10.4310/ATMP.2007.v11.n3.a3",
    journal = "Adv. Theor. Math. Phys.",
    volume = "11",
    number = "3",
    pages = "399--450",
    year = "2007"
}

@article{Hofman:2002cw,
    author = "Hofman, Christiaan",
    title = "{On the open closed B model}",
    eprint = "hep-th/0204157",
    archivePrefix = "arXiv",
    reportNumber = "RUNHETC-2002-04",
    doi = "10.1088/1126-6708/2003/11/069",
    journal = "JHEP",
    volume = "11",
    pages = "069",
    year = "2003"
}

@article{Hofman:2000ce,
    author = "Hofman, Christiaan and Ma, Whee-Ky",
    title = "{Deformations of topological open strings}",
    eprint = "hep-th/0006120",
    archivePrefix = "arXiv",
    reportNumber = "SPIN-2000-15, ITP-UU-00-18, UG-00-07",
    doi = "10.1088/1126-6708/2001/01/035",
    journal = "JHEP",
    volume = "01",
    pages = "035",
    year = "2001"
}

@article{Witten:1991zz,
    author = "Witten, Edward",
    editor = "Yau, Shing-Tung",
    title = "{Mirror manifolds and topological field theory}",
    eprint = "hep-th/9112056",
    archivePrefix = "arXiv",
    reportNumber = "IASSNS-HEP-91-83",
    journal = "AMS/IP Stud. Adv. Math.",
    volume = "9",
    pages = "121--160",
    year = "1998"
}

@article{Witten:2003nn,
    author = "Witten, Edward",
    title = "{Perturbative gauge theory as a string theory in twistor space}",
    eprint = "hep-th/0312171",
    archivePrefix = "arXiv",
    doi = "10.1007/s00220-004-1187-3",
    journal = "Commun. Math. Phys.",
    volume = "252",
    pages = "189--258",
    year = "2004"
}

@article{Kontsevich:1997vb,
    author = "Kontsevich, Maxim",
    title = "{Deformation quantization of Poisson manifolds. 1.}",
    eprint = "q-alg/9709040",
    archivePrefix = "arXiv",
    doi = "10.1023/B:MATH.0000027508.00421.bf",
    journal = "Lett. Math. Phys.",
    volume = "66",
    pages = "157--216",
    year = "2003"
}

@article{Adamo:2017qyl,
  author = {Adamo, Tim},
  title = {{Lectures on twistor theory}},
  eprint = {1712.02196},
  archiveprefix = {arXiv},
  primaryclass = {hep-th},
  doi = {10.22323/1.323.0003},
  journal = {PoS},
  volume = {Modave2017},
  pages = {003},
  year = {2018},
}

@article{Bittleston2023,
  title = {Twistors, the ASD Yang-Mills equations and 4d Chern-Simons theory},
  volume = {2023},
  issn = {1029-8479},
  url = {http://dx.doi.org/10.1007/JHEP02(2023)227},
  doi = {10.1007/jhep02(2023)227},
  number = {2},
  journal = {Journal of High Energy Physics},
  publisher = {Springer Science and Business Media LLC},
  author = {Bittleston, Roland and Skinner, David},
  year = {2023},
  month = Feb,
}

@article{Boels2007,
  title = {Supersymmetric gauge theories in twistor space},
  volume = {2007},
  issn = {1029-8479},
  url = {http://dx.doi.org/10.1088/1126-6708/2007/02/014},
  doi = {10.1088/1126-6708/2007/02/014},
  number = {02},
  journal = {Journal of High Energy Physics},
  publisher = {Springer Science and Business Media LLC},
  author = {Boels, Rutger and Mason, Lionel and Skinner, David},
  year = {2007},
  month = Feb,
  pages = {014–014},
}

@article{Woodhouse,
  author = {N. M. J. Woodhouse},
  title = {{Real Methods in Twistor Theory}},
  primaryclass = {Class. Quant. Grav. 2 (1985) 257.},
}

@article{Szabo:2001kg,
  author = {Szabo, Richard J.},
  title = {{Quantum field theory on noncommutative spaces}},
  eprint = {hep-th/0109162},
  archiveprefix = {arXiv},
  reportnumber = {HWM-01-35, EMPG-01-14},
  doi = {10.1016/S0370-1573(03)00059-0},
  journal = {Phys. Rept.},
  volume = {378},
  pages = {207--299},
  year = {2003},
}

@article{Chalmers:1996rq,
    author = "Chalmers, G. and Siegel, W.",
    title = "{The Selfdual sector of QCD amplitudes}",
    eprint = "hep-th/9606061",
    archivePrefix = "arXiv",
    reportNumber = "ITP-SB-96-29",
    doi = "10.1103/PhysRevD.54.7628",
    journal = "Phys. Rev. D",
    volume = "54",
    pages = "7628--7633",
    year = "1996"
}

@article{Guica:2017mtd,
    author = "Guica, Monica and Levkovich-Maslyuk, Fedor and Zarembo, Konstantin",
    title = "{Integrability in dipole-deformed $\boldsymbol{\mathcal{N}=4}$ super Yang{\textendash}Mills}",
    eprint = "1706.07957",
    archivePrefix = "arXiv",
    primaryClass = "hep-th",
    reportNumber = "NORDITA-2017-061, UUITP-18-17, NORDITA-2017-061; UUITP-18/17",
    doi = "10.1088/1751-8121/aa8491",
    journal = "J. Phys. A",
    volume = "50",
    number = "39",
    pages = "39",
    year = "2017"
}

@article{Dasgupta:2001zu,
    author = "Dasgupta, K. and Sheikh-Jabbari, M. M.",
    title = "{Noncommutative dipole field theories}",
    eprint = "hep-th/0112064",
    archivePrefix = "arXiv",
    reportNumber = "SU-ITP-01-51",
    doi = "10.1088/1126-6708/2002/02/002",
    journal = "JHEP",
    volume = "02",
    pages = "002",
    year = "2002"
}

@article{Bergman:2000cw,
    author = "Bergman, Aaron and Ganor, Ori J.",
    title = "{Dipoles, twists and noncommutative gauge theory}",
    eprint = "hep-th/0008030",
    archivePrefix = "arXiv",
    reportNumber = "PUPT-1946",
    doi = "10.1088/1126-6708/2000/10/018",
    journal = "JHEP",
    volume = "10",
    pages = "018",
    year = "2000"
}

@article{Witten:1992fb,
  author = {Witten, Edward},
  title = {{Chern-Simons gauge theory as a string theory}},
  eprint = {hep-th/9207094},
  archiveprefix = {arXiv},
  reportnumber = {IASSNS-HEP-92-45},
  journal = {Prog. Math.},
  volume = {133},
  pages = {637--678},
  year = {1995},
}

@article{Alday_2006,
  title = {Green-Schwarz Strings in TsT-transformed backgrounds},
  volume = {2006},
  issn = {1029-8479},
  url = {http://dx.doi.org/10.1088/1126-6708/2006/06/018},
  doi = {10.1088/1126-6708/2006/06/018},
  number = {06},
  journal = {Journal of High Energy Physics},
  publisher = {Springer Science and Business Media LLC},
  author = {Alday, Luis F and Arutyunov, Gleb and Frolov, Sergey},
  year = {2006},
  month = June,
  pages = {018–018},
}

@article{Maldacena:1997re,
  author = {Maldacena, Juan Martin},
  title = {{The Large $N$ limit of superconformal field theories and supergravity}},
  eprint = {hep-th/9711200},
  archiveprefix = {arXiv},
  reportnumber = {HUTP-97-A097, HUTP-98-A097},
  doi = {10.4310/ATMP.1998.v2.n2.a1},
  journal = {Adv. Theor. Math. Phys.},
  volume = {2},
  pages = {231--252},
  year = {1998},
}

@article{Witten:1998qj,
  author = {Witten, Edward},
  title = {{Anti de Sitter space and holography}},
  eprint = {hep-th/9802150},
  archiveprefix = {arXiv},
  reportnumber = {IASSNS-HEP-98-15},
  doi = {10.4310/ATMP.1998.v2.n2.a2},
  journal = {Adv. Theor. Math. Phys.},
  volume = {2},
  pages = {253--291},
  year = {1998},
}

@article{Gubser:1998bc,
  author = {Gubser, S. S. and Klebanov, Igor R. and Polyakov, Alexander M.},
  title = {{Gauge theory correlators from noncritical string theory}},
  eprint = {hep-th/9802109},
  archiveprefix = {arXiv},
  reportnumber = {PUPT-1767},
  doi = {10.1016/S0370-2693(98)00377-3},
  journal = {Phys. Lett. B},
  volume = {428},
  pages = {105--114},
  year = {1998},
}

@misc{hooft2009dimensionalreductionquantumgravity,
  title = {Dimensional Reduction in Quantum Gravity},
  author = {G. 't Hooft},
  year = {2009},
  eprint = {gr-qc/9310026},
  archiveprefix = {arXiv},
  primaryclass = {gr-qc},
  url = {https://arxiv.org/abs/gr-qc/9310026},
}

@article{Susskind_1995,
  title = {The world as a hologram},
  volume = {36},
  issn = {1089-7658},
  url = {http://dx.doi.org/10.1063/1.531249},
  doi = {10.1063/1.531249},
  number = {11},
  journal = {Journal of Mathematical Physics},
  publisher = {AIP Publishing},
  author = {Susskind, Leonard},
  year = {1995},
  month = Nov,
  pages = {6377–6396},
}

@article{Costello_2021,
    author = "Costello, Kevin and Paquette, Natalie M.",
    title = "{Twisted Supergravity and Koszul Duality: A case study in AdS$_3$}",
    eprint = "2001.02177",
    archivePrefix = "arXiv",
    primaryClass = "hep-th",
    doi = "10.1007/s00220-021-04065-3",
    journal = "Commun. Math. Phys.",
    volume = "384",
    number = "1",
    pages = "279--339",
    year = "2021"
}

@article{Beisert:2010jr,
    author = "Beisert, Niklas and others",
    title = "{Review of AdS/CFT Integrability: An Overview}",
    eprint = "1012.3982",
    archivePrefix = "arXiv",
    primaryClass = "hep-th",
    doi = "10.1007/s11005-011-0529-2",
    journal = "Lett. Math. Phys.",
    volume = "99",
    pages = "3--32",
    year = "2012"
}

@article{Minahan:2002ve,
    author = "Minahan, J. A. and Zarembo, K.",
    title = "{The Bethe ansatz for N=4 superYang-Mills}",
    eprint = "hep-th/0212208",
    archivePrefix = "arXiv",
    doi = "10.1088/1126-6708/2003/03/013",
    journal = "JHEP",
    volume = "03",
    pages = "013",
    year = "2003"
}

@article{Beisert:2003tq,
    author = "Beisert, N. and Kristjansen, C. and Staudacher, M.",
    title = "{The Dilatation operator of conformal N=4 superYang-Mills theory}",
    eprint = "hep-th/0303060",
    archivePrefix = "arXiv",
    doi = "10.1016/S0550-3213(03)00406-1",
    journal = "Nucl. Phys. B",
    volume = "664",
    pages = "131--184",
    year = "2003"
}

@article{Bena:2003wd,
    author = "Bena, Iosif and Polchinski, Joseph and Roiban, Radu",
    title = "{Hidden symmetries of the AdS(5) x S**5 superstring}",
    eprint = "hep-th/0305116",
    archivePrefix = "arXiv",
    doi = "10.1103/PhysRevD.69.046002",
    journal = "Phys. Rev. D",
    volume = "69",
    pages = "046002",
    year = "2004"
}

@article{Vallilo:2003nx,
    author = "Vallilo, Brenno Carlini",
    title = "{Flat currents in the classical AdS(5) x S**5 pure spinor superstring}",
    eprint = "hep-th/0307018",
    archivePrefix = "arXiv",
    doi = "10.1088/1126-6708/2004/03/037",
    journal = "JHEP",
    volume = "03",
    pages = "037",
    year = "2004"
}

@article{Metsaev:1998it,
    author = "Metsaev, R. R. and Tseytlin, Arkady A.",
    title = "{Type IIB superstring action in AdS(5) x S**5 background}",
    eprint = "hep-th/9805028",
    archivePrefix = "arXiv",
    doi = "10.1016/S0550-3213(98)00570-7",
    journal = "Nucl. Phys. B",
    volume = "533",
    pages = "109--126",
    year = "1998"
}

@article{Hoare:2021dix,
  author = {Hoare, Ben},
  title = {{Integrable deformations of sigma models}},
  eprint = {2109.14284},
  archiveprefix = {arXiv},
  primaryclass = {hep-th},
  doi = {10.1088/1751-8121/ac4a1e},
  journal = {J. Phys. A},
  volume = {55},
  number = {9},
  pages = {093001},
  year = {2022},
}

@article{Matsumoto:2014ubv,
    author = "Matsumoto, Takuya and Yoshida, Kentaroh",
    title = "{Yang-Baxter deformations and string dualities}",
    eprint = "1412.3658",
    archivePrefix = "arXiv",
    primaryClass = "hep-th",
    reportNumber = "KUNS-2506",
    doi = "10.1007/JHEP03(2015)137",
    journal = "JHEP",
    volume = "03",
    pages = "137",
    year = "2015"
}

@misc{bittleston_one-loop_2025,
  title = {The {One}-{Loop} {QCD} $\beta$-{Function} as an {Index}},
  url = {http://arxiv.org/abs/2510.26764},
  doi = {10.48550/arXiv.2510.26764},
  language = {en},
  urldate = {2025-10-31},
  publisher = {arXiv},
  author = {Bittleston, Roland and Costello, Kevin},
  month = oct,
  year = {2025},
  note = {arXiv:2510.26764 [hep-th]},
}

@misc{costello_holography_2026,
  title = {Holography for integrable field theories},
  url = {http://arxiv.org/abs/2609.34909},
  doi = {10.48550/arXiv.2609.34909},
  language = {en},
  urldate = {2026-09-29},
  publisher = {arXiv},
  author = {Costello, Kevin and Liniado, Joaquin},
  month = sep,
  year = {2026},
  note = {arXiv:2609.34909 [hep-th]},
}

@misc{bittleston_non-commutative_2025,
  title = {Non-{Commutative} {Gauge} {Theory} at the {Beach}},
  url = {http://arxiv.org/abs/2509.20643},
  doi = {10.48550/arXiv.2509.20643},
  language = {en},
  urldate = {2025-09-26},
  publisher = {arXiv},
  author = {Bittleston, Roland and Heuveline, Simon and Raghavendran, Surya and Skinner, David},
  month = sep,
  year = {2025},
  note = {arXiv:2509.20643 [hep-th]},
}

@article{Zanon:2000gy,
    author = "Zanon, Daniela",
    title = "{Noncommutative perturbation in superspace}",
    eprint = "hep-th/0009196",
    archivePrefix = "arXiv",
    reportNumber = "IFUM-FT-662",
    doi = "10.1016/S0370-2693(01)00271-4",
    journal = "Phys. Lett. B",
    volume = "504",
    pages = "101--108",
    year = "2001"
}

@article{Santambrogio:2000rs,
    author = "Santambrogio, Alberto and Zanon, Daniela",
    title = "{One loop four point function in noncommutative N=4 Yang-Mills theory}",
    eprint = "hep-th/0010275",
    archivePrefix = "arXiv",
    reportNumber = "IFUM-FT-665",
    doi = "10.1088/1126-6708/2001/01/024",
    journal = "JHEP",
    volume = "01",
    pages = "024",
    year = "2001"
}

@book{Connes:1994yd,
    author = "Connes, Alain",
    title = "{Noncommutative geometry}",
    isbn = "978-0-12-185860-5",
    year = "1994"
}

\end{document}